%% file: onebit_exact_expression.tex
\documentclass[journal]{IEEEtran}

\usepackage[T1]{fontenc}
\usepackage{amsmath,amssymb}
\usepackage{booktabs}
\usepackage{array}
\usepackage{cite}
\usepackage{url}

\newcommand{\R}{\mathbb{R}}
\newcommand{\CC}{\mathbb{C}}
\newcommand{\T}{\mathsf{T}}
\newcommand{\jj}{\mathrm{j}}
\newcommand{\norm}[1]{\lVert #1\rVert}
\newcommand{\hb}{h_{\mathrm b}}
\newcommand{\eb}{\eta}
\newcommand{\Phibar}{\bar\Phi}
\newcommand{\pw}{\mathsf{pw}}
\newcommand{\gv}{\mathbf{g}}
\DeclareMathOperator{\sgn}{sign}
\DeclareMathOperator{\erf}{erf}
\DeclareMathOperator{\artanh}{artanh}
\DeclareMathOperator{\adj}{adj}
\DeclareMathOperator{\diag}{diag}

\newtheorem{theorem}{Theorem}
\newtheorem{lemma}[theorem]{Lemma}
\newtheorem{proposition}[theorem]{Proposition}
\newtheorem{corollary}[theorem]{Corollary}
\newtheorem{conjecture}[theorem]{Conjecture}
\newtheorem{definitionx}{Definition}
\newenvironment{definition}{\begin{definitionx}\upshape}{\end{definitionx}}
\newtheorem{remarkx}{Remark}
\makeatletter
\newenvironment{remark}[1][]{\def\rem@opt{#1}%
  \ifx\rem@opt\@empty\begin{remarkx}\else\begin{remarkx}[#1]\fi\upshape}{\end{remarkx}}
\makeatother

\begin{document}

\title{The Capacity of a One-Bit MIMO Channel\\
Almost Never Has an Exact Expression:\\
Non-Analyticity in the Power}

\author{Ahmad~Khan%
\thanks{The author is with Ericsson Canada, 349 Terry Fox Drive, Kanata,
ON K2K 2V6, Canada.}}

\markboth{Khan: The Capacity of a One-Bit MIMO Channel Almost Never Has an
Exact Expression}{Khan: The Capacity of a One-Bit MIMO Channel Almost Never
Has an Exact Expression}

\maketitle

\begin{abstract}
We study the capacity $C(H,P)$ of the MIMO channel with one-bit output
quantization, $Y=\operatorname{sign}(Hx+Z)$, with channel knowledge at the
transmitter, as a function of the power $P$. We call a function an exact
expression if it equals $C(H,\cdot)$ on $(0,\infty)$ and is real-analytic
there; every formula that composes analytic functions inside their domains
of analyticity, without case distinctions, is of this kind, and so are the
known closed forms. We prove
that for real channels that split into orthogonal blocks with simple
largest singular values, and for complex channels under one further
condition, an exact expression exists if and only if the rows of $H$ are
orthogonal with equal norms. This covers almost every channel matrix with
at least two rows. The proof determines the optimal input at low power,
continues it to all powers by a parity argument based on Sullivan's theorem
on the local Euler characteristic of real-analytic sets, and contradicts a
high-power bound. On the remaining set of measure zero we give a criterion
for single channels and settle five of them by validated numerics. We show
that an analytic capacity would force the optimal constellation to lose
mass points at some power, and for channels with three rows we exclude
this, under a uniqueness hypothesis, with a matrix inequality proved by
interval arithmetic. In the other direction we prove, for every channel
matrix, that the capacity is continuously differentiable and is
real-analytic outside finitely many powers, whose number is bounded in
terms of the numbers of antennas, and that it has convergent Puiseux
expansions on both sides of each of these powers at which it is still
below its supremum. Results proved by hand, proved with a computer, proved
conditionally, and merely tested are kept strictly apart.
\end{abstract}


\input{sec01_intro}
\input{sec02_model}
\input{sec03_prelim}
\input{sec04_parity}
\input{sec05_lowpower}
\input{sec06_proofs}
\input{sec07_exceptional}
\input{sec08_line}
\input{sec10_partial}
\input{sec09_computer}
\input{sec09b_computer}
\input{sec11_tested}
\input{sec11b_positive}
\input{sec12_open}

\section*{Acknowledgment}
As IEEE policy requires, the author discloses the use of content generated
by artificial intelligence (AI). The AI system Claude (Anthropic)
generated content in every section of this paper. \emph{Results:} the
statements, the proofs, the verification programs and the research notes,
including the notes on the literature, on which the paper rests were
produced in part by Claude, in interactive sessions that the author
guided. \emph{Text:} the abstract, all sections, the tables and the list
of references were written by Claude (model Claude Fable~5.2, in December
2026) from these notes and programs and from the logs of the programs.
The same model proposed the subtitle of the paper and did the work
described next. \emph{Proofs:} the
system checked every proof, and where it found a gap it wrote the text
that closes the gap. This concerns the proofs of
Propositions~\ref{prop:measure} and~\ref{prop:closedform};
Lemma~\ref{lem:basic}, which was assembled from the notes; the form of
Lemma~\ref{lem:sign} and of
inequality~\eqref{eq:supermod} for arbitrary symmetric inputs on a line;
steps~1 and~2 in the proof of Lemma~\ref{lem:parity};
Remark~\ref{rem:shrink}(a); and the arrangement of the proof of
Theorem~\ref{thm:continuation}, which uses the parity lemma alone.
\emph{Computations:} the system reran the programs of
Section~\ref{sec:computer}, measured the accuracy of the library
functions that they use, and wrote the script
\texttt{certify\_constants.py} of Section~\ref{subsec:certconst}.
\emph{Literature:} the system carried out the literature search for
Section~\ref{sec:intro} and checked the bibliographic data of the
references. \emph{Section~\ref{sec:positive}:} the statements, the proofs
and the text of that section are by the same system, which also checked
the theorems quoted there against their sources and made the
computations reported in the last subsection of
Section~\ref{sec:tested}. The author is responsible for the content of
the paper.

\bibliographystyle{IEEEtran}
\bibliography{refs}

\end{document}

%% file: sec01_intro.tex
\section{Introduction}\label{sec:intro}

\IEEEPARstart{O}{ne-bit} analog-to-digital converters make receivers with many
antennas and large bandwidths affordable, and the multiple-input
multiple-output (MIMO) channel whose outputs are quantized to one bit has
become a standard model. With channel knowledge at both ends it reads
$Y=\sgn(Hx+Z)$ with Gaussian noise $Z$ and a power constraint
$\mathbb E\norm X^2\le P$. Its capacity $C(H,P)$ is known in closed form in
a few cases. For one real receive antenna, antipodal signalling is
optimal~\cite{singh2009}, and for one receive antenna and several
transmit antennas the capacity is achieved by beamforming with
QPSK~\cite{mo2015}. When the rows of $H$ are orthogonal and have equal
norms, the upper bound that~\cite{mo2015} gives at finite signal-to-noise
ratio is attained by channel inversion, so the capacity is known in this
case as well. Apart from this
case, for several receive antennas only bounds and asymptotic
results are available: bounds at infinite and at finite
signal-to-noise ratio~\cite{mo2015,bernardo2022}, the power penalty of
$\pi/2$ at low signal-to-noise ratio~\cite{mezghani2007,mezghani2020},
and asymptotics for many antennas~\cite{yang2024,yang2025}. The exact
capacity is
described as unknown in~\cite{mo2015} and as elusive
in~\cite{bernardo2022}. Numerical computation is possible:
capacity-achieving inputs of channels with finitely many outputs can be
taken discrete~\cite{witsenhausen1980}, and algorithms with upper and
lower bounds are available~\cite{huang2005}.

This paper asks whether a closed formula can exist at all. To make the
question precise we call a function an \emph{exact expression} for the
capacity of $H$ if it equals $C(H,P)$ for all $P>0$ and is real-analytic
on $(0,\infty)$. Every formula built from the usual analytic functions,
without case distinctions and without branch points, is of this kind, and
so are the known closed forms (Section~\ref{sec:model} makes this precise).
The question becomes: for which $H$ is $C(H,\cdot)$ real-analytic?

\emph{Main results.} We answer the question for almost every channel
matrix.
\begin{itemize}
\item For a real $H$ that splits into orthogonal blocks, each with a simple
largest singular value, $C(H,\cdot)$ is real-analytic if and only if
$HH^{\T}=gI$ (Theorem~\ref{thm:real}). Then the capacity is
$mF(gP/m)$, where $F$ is the rate of antipodal signalling over one output;
this is the closed form that goes back to~\cite{mo2015}.
\item The same holds for complex channels under one more condition on the
top left singular vector (Theorem~\ref{thm:complex}), and non-analyticity
holds for planar channels with a rotation symmetry
(Theorem~\ref{thm:planar}).
\item The matrices not covered form a set of Lebesgue measure zero
(Proposition~\ref{prop:measure}). So almost every channel with at least two
receive antennas has no exact expression.
\end{itemize}

\emph{Method.} The proofs have three steps. At low power we determine the
capacity-achieving input exactly: an antipodal pair, a QPSK-like quadruple,
or a PSK constellation, depending on the case. This requires an expansion
of the optimality function to fourth order (to order $N$ in the symmetric
planar case) with uniform error bounds. Then, assuming that the capacity
is analytic, the constellations of that shape that achieve capacity form
the zero set of a real-analytic function, and we show that this set
contains a constellation of \emph{every} power. The tool is a parity lemma
(Lemma~\ref{lem:parity}), which combines the triangulation of semi-analytic
sets with Sullivan's theorem that links of points in real-analytic sets
have even Euler characteristic~\cite{sullivan1971}, and the handshake
lemma. Finally, a constellation of fixed size carries a bounded number of
bits, which the capacity exceeds at high power.

\emph{Related work.} Real-analyticity has long been used to show that
capacity-achieving inputs are discrete~\cite{smith1971}. That a capacity
can itself fail to be analytic where the optimal input changes its
structure is known for the Gaussian channel with a peak-amplitude
constraint. The amplitudes at which the support of its optimal input
changes were studied in~\cite{sharma2010,barletta2026}. Recent preprints
show that at these amplitudes the capacity is continuously differentiable
but not twice
differentiable~\cite{liu2026,fan2026,ugolini2026}, and that it is
real-analytic in between~\cite{fan2026,ugolini2026}; optimal inputs are
certified there with interval and ball
arithmetic~\cite{liu2026,ugolini2026}. In rate-distortion theory the
corresponding changes of the optimal reproduction distribution are known
as second-order phase transitions~\cite{rose1994}. These works study the
transitions of a scalar or quadrature channel one by one and locally. Here
the channel is a quantized MIMO channel under an average-power constraint,
and the argument is global: we do not locate a point where analyticity
fails, but show that one must exist for almost every channel matrix. The
topological step of this argument is, to our knowledge, new in this
context.

\emph{The exceptional set.} The channels that remain have a repeated
largest singular value in a block that cannot be split, or a degenerate
top singular vector in the complex case. We conjecture that they behave
like all others (Conjecture~\ref{conj:main}), and prove the following.
A criterion settles single channels by validated numerics, and we apply it
to three channels of the exceptional set (Theorem~\ref{thm:three}). If the
capacity were analytic, an optimal constellation that is unique in its
shape and too small for the high-power limit would have to lose mass
points at some higher power (Theorem~\ref{thm:shrink}). For real channels
with three rows this is impossible when the optimum is a unique two-pair
input (Theorem~\ref{thm:threerowsfinal}); the proof excludes the zero
symbol by a Perron--Frobenius argument and a single pair by a matrix
inequality that is proved by interval arithmetic
(Theorems~\ref{thm:T3} and~\ref{thm:T4}).

\emph{Status of the results.} The paper contains results of four kinds:
proved by hand; proved with the help of a computer, in interval arithmetic
with outward rounding; proved under hypotheses that are not established;
and supported by numerical evidence only. They are kept apart.
Table~\ref{tab:status} lists the kind of every result, the conditional
results are confined to Section~\ref{subsec:conditional}, and everything
that has only been tested is in Section~\ref{sec:tested}.

\emph{Organization.} Section~\ref{sec:model} defines the model and exact
expressions and states the main results. Section~\ref{sec:prelim} collects
the tools: the function $F$, duality, orthogonal blocks, a high-power
bound, and inputs carried by orbits of a symmetry group.
Section~\ref{sec:parity} proves the parity lemma and the continuation
theorem. Section~\ref{sec:lowpower} determines the optimal input at low
power, and Section~\ref{sec:proofs} proves the main theorems.
Sections~\ref{sec:exceptional}, \ref{sec:line} and~\ref{sec:partial} treat
the exceptional set, Section~\ref{sec:computer} describes the
computer-assisted proofs, and Section~\ref{sec:tested} collects the
statements that are supported by computation only.
Section~\ref{sec:positive} proves the positive counterpart of the main
theorems: for every channel matrix the capacity is continuously
differentiable, and real-analytic outside finitely many powers; it also
gives a condition under which the capacity has a formula with finitely
many cases.
Section~\ref{sec:open} lists open problems.

\emph{Notation.} $\norm x$ is the Euclidean norm and $x\cdot y$ the inner
product; $A^{\T}$ and $A^{*}$ are the transpose and the conjugate
transpose; $\jj$ is the imaginary unit. Rates are in nats unless bits are
mentioned. ``Analytic'' always means real-analytic.

%% file: sec02_model.tex
\section{Model, Exact Expressions, and Main Results}\label{sec:model}

\subsection{Channel Model}

The real one-bit MIMO channel with $n$ transmit and $m$ receive antennas is
\begin{equation}\label{eq:model}
  Y=\sgn(Hx+Z),\qquad Z\sim\mathcal N(0,I_m),
\end{equation}
where $H\in\R^{m\times n}$ is fixed and known to both ends, $x\in\R^n$ is the
channel input, the sign is taken componentwise, and $Y\in\{-1,+1\}^m$. The
rows of $H$ are $h_1^{\T},\dots,h_m^{\T}$, and $E\subseteq\R^n$ is their span,
the \emph{row space}. An \emph{input} is a probability measure $\mu$ on $\R^n$;
its \emph{power} is $\int\norm{x}^2\,d\mu$ and its \emph{rate} $I(\mu)$ is the
mutual information $I(X;Y)$ for $X\sim\mu$. The capacity at power $P$ is
\begin{equation}\label{eq:capacity}
  C(H,P)=\sup\Bigl\{I(\mu):\ \int\norm{x}^2\,d\mu\le P\Bigr\}.
\end{equation}
We write $C(P)$ when $H$ is fixed. Rates are in nats in all proofs; a few
statements are given in bits, and then we say so. A zero row of $H$ produces an
output bit that is independent of the input, so zero rows are dropped
throughout: every row of $H$ is non-zero.

The complex channel has $H_{\mathrm c}\in\CC^{m\times n}$, noise
$Z\sim\mathcal{CN}(0,s^2I_m)$, and one-bit quantization of the real and of the
imaginary part of each receive antenna. Scaling the received signal does not
change its signs, so this channel is the real channel~\eqref{eq:model} with $2m$
outputs, input $(\Re x,\Im x)\in\R^{2n}$, and matrix
\begin{equation}\label{eq:realmodel}
  H=\sqrt{\frac{2}{s^{2}}}
  \begin{bmatrix}\Re H_{\mathrm c}&-\Im H_{\mathrm c}\\ \Im H_{\mathrm c}&\Re H_{\mathrm c}\end{bmatrix}.
\end{equation}
We call~\eqref{eq:realmodel} the \emph{real model} of $H_{\mathrm c}$. Every
statement about a complex channel is a statement about its real model.

Let $\varphi$ and $\Phi$ be the standard normal density and distribution
function, $\Phibar=1-\Phi$, and $\hb(p)=-p\ln p-(1-p)\ln(1-p)$. The function
\begin{equation}\label{eq:Fdef}
  F(s)=\ln 2-\hb\bigl(\Phi(\sqrt s)\bigr),\qquad s\ge 0,
\end{equation}
is the rate of antipodal signalling over one real output at signal-to-noise
ratio $s$. It is real-analytic on a neighbourhood of $[0,\infty)$, and we write
$F(s)=\sum_{j\ge1}F_js^j$ for its Taylor series at $0$
(Section~\ref{sec:prelim}).

\subsection{Exact Expressions}

\begin{definition}\label{def:exact}
An \emph{exact expression} for the capacity of $H$ is a function
$\mathsf E\colon(0,\infty)\to\R$ that is real-analytic on $(0,\infty)$ and
satisfies $\mathsf E(P)=C(H,P)$ for every $P>0$.
\end{definition}

So $H$ has an exact expression if and only if $C(H,\cdot)$ is real-analytic on
$(0,\infty)$. Three remarks explain the choice.

\emph{What the definition contains.} Take any formula built by finitely many
compositions from arithmetic operations, roots, $\exp$, $\log$, $\Phi$, $\erf$,
the binary entropy, their inverses, and functions defined implicitly by such
equations along one smooth branch. If, for all $P>0$, every ingredient is
evaluated in the interior of the set where it is analytic, the formula is a
real-analytic function of $P$. The known closed forms are of this kind:
$F(\norm{h}^2P)$ for a single row~\cite{singh2009,mo2015}, and $mF(gP/m)$ when
$HH^{\T}=gI_m$ (Proposition~\ref{prop:closedform}; for complex channels this
is the case of equality in the upper bound of~\cite{mo2015}).

\emph{What a negative result means.} If $C(H,\cdot)$ is not real-analytic on
$(0,\infty)$, then no formula of the kind just described equals the capacity
for all $P$. This is the precise content of ``no exact expression'' in this
paper. It is a statement about one function on the whole half-line; it does
not say that the capacity is hard to compute. It also differs from two other
kinds of negative results: that a capacity cannot be computed by any
algorithm, as for finite-state channels~\cite{boche2020}, and that an
optimal configuration has no finite expression in elementary
functions~\cite{vidal2026}. The capacity considered here can be computed,
and the formulas admitted by Definition~\ref{def:exact} may contain
functions that are not elementary.

\emph{What the definition leaves out.} Formulas with case distinctions, with
$\max$, $\min$ or absolute values, or with pieces defined by an optimization
or by switching between branches of an implicit equation, need not be
analytic, and nothing here excludes them. A capacity formula with cases, in
which the optimal constellation changes with the signal-to-noise ratio, is
known for a channel with one receive antenna and one-bit converters at both
ends~\cite{nam2019}. One such description always exists for the channel
studied here:
by Lemmas~\ref{lem:basic} and~\ref{lem:duality} the capacity is the value of a
finite-dimensional optimization problem with a checkable optimality
certificate. Whether the capacity always has a formula with finitely many
cases, each built from the functions listed above, is open.
Theorem~\ref{thm:cases} in Section~\ref{sec:positive} gives one, with one
implicit equation in each case, under a non-degeneracy condition on the
capacity-achieving inputs that we can verify only at low power. We do not
ask whether a case can be written without an implicit equation.

\subsection{Main Results}

A \emph{block partition} of $H$ sorts its rows into blocks such that rows in
different blocks are orthogonal (for a complex matrix: $h_kh_l^{*}=0$). A
single block containing all rows is allowed. The singular values of a block
are those of the submatrix formed by its rows.

\begin{theorem}[Real channels]\label{thm:real}
Let $H$ be real and suppose that it has a block partition in which every block
has a simple $($not repeated$)$ largest singular value. Then $C(H,\cdot)$ is
real-analytic on $(0,\infty)$ if and only if $HH^{\T}=gI_m$ for some $g>0$.
\end{theorem}

\begin{theorem}[Complex channels]\label{thm:complex}
Let $H_{\mathrm c}$ be complex and suppose that it has a block partition in
which every block has a simple largest singular value and satisfies
$\sum_ku_k^4\neq0$, where $u$ is a unit left singular vector of the block for
that singular value. Then the capacity of $H_{\mathrm c}$ is real-analytic on
$(0,\infty)$ if and only if $H_{\mathrm c}H_{\mathrm c}^{*}=gI_m$ for some
$g>0$.
\end{theorem}

The number $\sum_ku_k^4$ changes by a factor of modulus one when $u$ is
multiplied by a phase, so the condition does not depend on the choice of $u$.

\begin{theorem}[Planar channels with a rotation symmetry]\label{thm:planar}
Let $H$ be real of rank $2$, and write its rows as
$h_i\cdot x=r_i\norm{x}\cos(\theta-\phi_i)$, where $\theta$ is the angle of
$x$ in the row space. Suppose that for some even $N\ge6$ the rotation of the
row space by $2\pi/N$ permutes the rows up to sign, and that
\begin{equation}\label{eq:planarcond}
  F_{N/2}\,Z_N\neq0,\qquad Z_N=\sum_{i=1}^{m}r_i^{N}e^{-\jj N\phi_i}.
\end{equation}
Then $C(H,\cdot)$ is not real-analytic on $(0,\infty)$.
\end{theorem}

By Lemma~\ref{lem:Fj}, $F_j\neq0$ for $1\le j\le8$, so for $N\le16$
condition~\eqref{eq:planarcond} reduces to $Z_N\neq0$.

\emph{What the theorems cover.}
\begin{itemize}
\item \emph{Typical channels} (one block): every real $H$ with at least two
rows and a simple largest singular value, and every complex $H_{\mathrm c}$
with at least two rows, a simple largest singular value and
$\sum_ku_k^4\neq0$. None of them has an exact expression, because
$HH^{\T}=gI_m$ with $m\ge2$ forces a repeated largest singular value.
\item \emph{Row-aligned channels}: real $H$ whose rows are pairwise parallel or
orthogonal. Each group of parallel rows is a block of rank one. This class
contains every real single-input channel and every channel with orthogonal
rows, with any ties between the groups. An exact expression exists if and only
if $HH^{\T}=gI_m$.
\item \emph{Blocks with ties}, for example $\diag(H_1,H_2)$ with equal largest
singular values, each simple in its block.
\item \emph{Symmetric planar channels}: three rows at $60^\circ$ ($N=6$), or
the complex single-input channel $(1,e^{\jj\pi/4})^{\T}$ ($N=8$), whose
low-power optimum is $8$-PSK.
\end{itemize}

\begin{corollary}[Complex channels of real type]\label{cor:realtype}
Let $H_{\mathrm c}=e^{\jj\theta}H_{\mathrm r}D$ with $H_{\mathrm r}$ real and
$D$ diagonal with unit-modulus entries, and let $C_{\mathrm r}$ be the
capacity of the real channel $\sqrt{2/s^2}\,H_{\mathrm r}$. Then the capacity
of $H_{\mathrm c}$ is $2C_{\mathrm r}(P/2)$. So $H_{\mathrm c}$ has an exact
expression if and only if $H_{\mathrm r}$ has one, and
Theorem~\ref{thm:real} can be applied to $H_{\mathrm r}$.
\end{corollary}

\begin{corollary}[The general problem]\label{cor:norule}
There is no assignment $H\mapsto\mathsf E_H$ of exact expressions that is
defined for all channel matrices: none exists for any matrix covered by
Theorems~\ref{thm:real}--\ref{thm:planar} other than those with
$HH^{\T}=gI_m$.
\end{corollary}

\begin{proposition}[Almost every channel]\label{prop:measure}
Let $m\ge2$. The set of $H\in\R^{m\times n}$ whose largest singular value is
repeated has Lebesgue measure zero. The set of
$H_{\mathrm c}\in\CC^{m\times n}$ whose largest singular value is repeated, or
is simple with $\sum_ku_k^4=0$, has Lebesgue measure zero in
$\CC^{m\times n}\cong\R^{2mn}$. Consequently, almost every real and almost
every complex channel matrix with at least two rows has no exact expression.
\end{proposition}

\emph{What is not covered.} Split $H$ into its smallest orthogonal blocks.
The singular values of $H$ are those of the blocks taken together, and a
block whose largest singular value is below that of $H$ can be merged with
one that attains it. So a real $H$ is not covered by Theorem~\ref{thm:real}
exactly when one of its smallest blocks attains the largest singular value of
$H$ as a \emph{repeated} singular value; an example is three rows in a plane
with $H^{\T}H=s^2I$ on that plane. A complex $H_{\mathrm c}$ is not covered by
Theorem~\ref{thm:complex} exactly when one of its smallest blocks attains the
largest singular value either as a repeated one or with $\sum_ku_k^4=0$. Such
a channel may still be covered by Theorem~\ref{thm:planar}, by
Corollary~\ref{cor:realtype}, or by Theorem~\ref{thm:real} applied to its real
model. We call the channels that remain the \emph{exceptional set}. By
Proposition~\ref{prop:measure} it has measure zero.

\begin{conjecture}\label{conj:main}
For every channel matrix $H$, $C(H,\cdot)$ is real-analytic on $(0,\infty)$ if
and only if $HH^{\T}=gI_m$.
\end{conjecture}

\subsection{Results on the Exceptional Set}\label{subsec:overview}

The conjecture is open on the exceptional set. Sections~\ref{sec:exceptional}
to~\ref{sec:partial} contain what we can prove there.
\begin{itemize}
\item A criterion that settles one channel at a time
(Theorem~\ref{thm:criterion}), and three explicit channels of the exceptional
set settled with it by validated numerics (Theorem~\ref{thm:three}).
\item A structural theorem: if the capacity were analytic, an optimal
constellation that is unique in its shape on an interval of powers, and too
small to reach the high-power limit, would have to \emph{lose} mass points at
some higher power (Theorem~\ref{thm:shrink}).
\item For real channels with three rows and a repeated largest singular value:
a capacity-achieving input carried by one line never contains the zero symbol
(Proposition~\ref{prop:zerosymbol}), and a single antipodal pair never
achieves capacity (Theorem~\ref{thm:nopair3}; the proof uses a
computer-assisted matrix inequality, Theorem~\ref{thm:T3}). Hence such a
channel has no exact expression as soon as its optimum is a unique two-pair
input on some interval of powers (Theorem~\ref{thm:threerowsfinal}).
\item For four rows the same matrix inequality holds
(Theorem~\ref{thm:T4}, computer-assisted), and a single pair never achieves
capacity (Theorem~\ref{thm:nopair4}).
\item Partial results towards the matrix inequality for every number of
outputs (Section~\ref{sec:partial}).
\end{itemize}
Table~\ref{tab:status} lists every result with the kind of proof it has.
Statements that are supported by computation only are collected in
Section~\ref{sec:tested} and are used nowhere else.

\input{tab_status}

\subsection{How the Proofs of Theorems~\ref{thm:real}--\ref{thm:planar} Work}

The three theorems are proved by contradiction in three steps.

\emph{Step 1: low power} (Section~\ref{sec:lowpower}). For all small $P$
every capacity-achieving input is carried by one symmetric constellation of
a known shape: an antipodal pair $\pm x$ (real case), a quadruple
$\{x,\jj x,-x,-\jj x\}$ (complex case), an $N$-PSK
(Theorem~\ref{thm:planar}), or a product of such constellations over the
blocks.

\emph{Step 2: continuation} (Section~\ref{sec:parity}). If the capacity were
analytic, the constellations of that shape that achieve capacity would form
the zero set of a real-analytic function. A parity argument, based on
Sullivan's theorem on the local Euler characteristic of analytic sets, shows
that this set cannot stop: it contains a constellation of every power.

\emph{Step 3: high power} (Lemma~\ref{lem:highpower}). A constellation of that
shape carries at most a fixed number of nats, and the capacity eventually
exceeds it. This is the contradiction.

%% file: tab_status.tex
\begin{table*}[t]
\caption{Status of the results. ``Outside theorems'' are
Theorems~\ref{thm:loja} ({\L}ojasiewicz) and~\ref{thm:sullivan}
(Sullivan), which are quoted from the literature. The results of
Section~\ref{sec:positive} rest on two other quoted theorems,
Theorems~\ref{thm:vdd} and~\ref{thm:pfaff}.}\label{tab:status}
\centering
\begin{tabular}{@{}p{0.36\textwidth}p{0.25\textwidth}p{0.33\textwidth}@{}}
\toprule
Results & Kind of proof & Rests on\\
\midrule
\multicolumn{3}{@{}l}{\emph{Main results}}\\
Theorems~\ref{thm:real}, \ref{thm:complex}, \ref{thm:planar};
Corollaries~\ref{cor:realtype}, \ref{cor:norule};
Proposition~\ref{prop:measure}
 & by hand & outside theorems; Lemma~\ref{lem:Fj} for $N\le16$ in
Theorem~\ref{thm:planar}\\
Lemmas~\ref{lem:Fconcave}, \ref{lem:basic}, \ref{lem:duality},
\ref{lem:blocks}, \ref{lem:highpower}, \ref{lem:orbit};
Proposition~\ref{prop:closedform}
 & by hand & Birnbaum's inequality (Lemma~\ref{lem:birnbaum}, quoted)\\
Lemma~\ref{lem:Fj}
 & by hand; signs of $F_5,\dots,F_8$ by exact rational arithmetic &
Section~\ref{sec:computer}\\
Lemma~\ref{lem:parity}; Theorem~\ref{thm:continuation}
 & by hand & outside theorems\\
Propositions~\ref{prop:lowreal}, \ref{prop:lowcomplex},
\ref{prop:lowplanar}; Lemma~\ref{lem:lowpower}
 & by hand & ---\\
\midrule
\multicolumn{3}{@{}l}{\emph{Exceptional set}}\\
Theorem~\ref{thm:criterion}; Lemma~\ref{lem:regular};
Proposition~\ref{prop:exchange}; Lemma~\ref{lem:multiplier}
 & by hand & ---\\
Theorem~\ref{thm:shrink}; Corollaries~\ref{cor:consequences},
\ref{cor:threerows}
 & by hand & outside theorems\\
Lemmas~\ref{lem:sign}, \ref{lem:hessorigin}, \ref{lem:largepairs};
Propositions~\ref{prop:zerosymbol}, \ref{prop:singlepairs}
 & by hand & constant~\eqref{eq:124} in Lemma~\ref{lem:largepairs}\\
Theorem~\ref{thm:three}; Proposition~\ref{prop:EF}
 & computer-assisted & interval arithmetic, Section~\ref{sec:computer};
Proposition~\ref{prop:EF} also on Theorem~\ref{thm:threerowsfinal}\\
Theorems~\ref{thm:T3}, \ref{thm:T4}
 & computer-assisted & interval arithmetic, Section~\ref{sec:computer}\\
Theorems~\ref{thm:nopair3}, \ref{thm:threerowsfinal}, \ref{thm:nopair4}
 & by hand, from computer-assisted results & Theorems~\ref{thm:T3},
\ref{thm:T4}; Theorem~\ref{thm:threerowsfinal} also on the outside
theorems\\
\midrule
\multicolumn{3}{@{}l}{\emph{Towards all numbers of outputs}}\\
Lemmas~\ref{lem:identities}, \ref{lem:vanishing};
Propositions~\ref{prop:diagonal}, \ref{prop:positivevector}
 & by hand & ---\\
Proposition~\ref{prop:row}
 & computer-assisted in one real variable & interval arithmetic,
Section~\ref{sec:computer}\\
Propositions~\ref{prop:sparse}, \ref{prop:firstfailure},
\ref{prop:conditional}
 & \textbf{conditional} & hypotheses that are tested and not proved\\
\midrule
\multicolumn{3}{@{}l}{\emph{Positive counterpart}}\\
Lemmas~\ref{lem:deriv}, \ref{lem:support}, \ref{lem:finitedim},
\ref{lem:ou}; Proposition~\ref{prop:strict}
 & by hand & ---\\
Theorem~\ref{thm:local}; Proposition~\ref{prop:lowpower2}
 & by hand & Theorem~\ref{thm:vdd} (van den Dries, after Gabrielov),
quoted\\
Theorem~\ref{thm:finite}; Proposition~\ref{prop:families}
 & by hand & Theorem~\ref{thm:pfaff} (Speissegger; Lion and
Speissegger), quoted\\
Lemmas~\ref{lem:kkt}, \ref{lem:vertex}; Proposition~\ref{prop:lowcases}
 & by hand & Proposition~\ref{prop:lowcases} on the proofs of
Propositions~\ref{prop:lowreal}--\ref{prop:lowplanar}\\
Theorem~\ref{thm:cases}
 & by hand; the formula itself is \textbf{conditional} on finiteness of
$\Sigma$ & Theorem~\ref{thm:pfaff}, quoted (Theorem~\ref{thm:vdd} below
$P_{\mathrm{sat}}$ on bounded ranges); the hypothesis is proved near
$P=0$ and tested in Section~\ref{subsec:breakpointnum}\\
\midrule
Statements of Section~\ref{sec:tested} & \textbf{not proved} & numerical
evidence only\\
\bottomrule
\end{tabular}
\end{table*}

%% file: sec03_prelim.tex
\section{Preliminaries}\label{sec:prelim}

Throughout, $M,M_1,M_2,\dots$ denote positive constants that depend only on
$H$; their values may change from line to line. The singular values of $H$ are
$s_1\ge s_2\ge\cdots$.

\subsection{Notation}

For $x\in\R^n$ and $1\le i\le m$ put
\begin{equation}\label{eq:ti}
  t_i(x)=\erf\!\Bigl(\frac{h_i\cdot x}{\sqrt2}\Bigr)=2\Phi(h_i\cdot x)-1 .
\end{equation}
Given $X=x$ the outputs are independent and $Y_i$ has mean $t_i(x)$, so the
law of $Y$ is
\begin{equation}\label{eq:Wx}
  W_x(y)=\prod_{i=1}^{m}\frac{1+y_it_i(x)}{2},\qquad y\in\{\pm1\}^m .
\end{equation}
For a set $B\subseteq\{1,\dots,m\}$ let $y_B=\prod_{i\in B}y_i$ and
$t_B(x)=\prod_{i\in B}t_i(x)$; then $t_B(x)$ is the mean of $y_B$ under $W_x$,
and $2^mW_x(y)=\sum_Bt_B(x)y_B$. The entropy of a $\pm1$ bit with mean $t$ is
$\eb(t)=\hb\bigl((1+t)/2\bigr)$; it is even and $\eb'(t)=-\artanh t$.
In this notation~\eqref{eq:Fdef} reads
\begin{equation}\label{eq:Ff}
  F(s)=\ln2-\eb\bigl(\erf\sqrt{s/2}\bigr),\qquad f(u)=F(u^2).
\end{equation}
Let $U$ be the uniform law on $\{\pm1\}^m$ and $D(\cdot\Vert\cdot)$ the
Kullback--Leibler divergence. Since the outputs are conditionally independent,
\begin{align}\label{eq:DWU}
  H(Y\mid X=x)&=\sum_{i}\eb(t_i(x)),\notag\\
  D(W_x\Vert U)&=\sum_{i}f(h_i\cdot x).
\end{align}
The output law of an input $\mu$ is $Q_\mu(y)=\int W_x(y)\,d\mu(x)$; it is
positive for every $y$. For every output law $Q>0$,
\begin{equation}\label{eq:golden}
  I(\mu)=\int D(W_x\Vert Q)\,d\mu(x)-D(Q_\mu\Vert Q),
\end{equation}
and for a mixture $\mu=\sum_ka_k\mu_k$ of inputs,
\begin{equation}\label{eq:mixture}
  I(\mu)=\sum_ka_k\bigl[I(\mu_k)+D(Q_{\mu_k}\Vert Q_\mu)\bigr].
\end{equation}
Both follow by expanding the logarithms.

\subsection{The Function $F$}

\begin{lemma}[Birnbaum~\cite{birnbaum1942}]\label{lem:birnbaum}
For $u\ge0$,
\[
  \frac{\varphi(u)}{\Phibar(u)}\le\frac{u+\sqrt{u^2+4}}{2}\le u+\frac1u .
\]
\end{lemma}

The first inequality is Birnbaum's bound on Mills' ratio. The second is
equivalent to $u^2+4\le(u+2/u)^2$.

\begin{lemma}[Strict concavity of $F$]\label{lem:Fconcave}
For $u>0$ put
\begin{equation}\label{eq:Ldef}
  L(u)=\ln\frac{\Phi(u)}{\Phibar(u)}-\frac{u}{1+u^2}\,\frac{\varphi(u)}{\Phi(u)\Phibar(u)} .
\end{equation}
Then $L(0^+)=0$ and $L'>0$ on $(0,\infty)$. Consequently $F''<0$ on
$[0,\infty)$.
\end{lemma}

\begin{IEEEproof}
Write $R=\varphi/(\Phi\Phibar)$ and $t=2\Phi-1=\Phi-\Phibar$. Then
$(\ln(\Phi/\Phibar))'=R$ and $R'=-uR+tR^2$, and a direct computation gives
\begin{equation}\label{eq:Lprime}
  L'(u)=R\,\frac{u}{1+u^2}\Bigl[\frac{2u(2+u^2)}{1+u^2}-tR\Bigr].
\end{equation}
We show that the bracket is positive. Write
$tR=(\varphi/\Phibar)(t/\Phi)$ and use Lemma~\ref{lem:birnbaum}.

\emph{Case $0<u\le1$.} Here $t=2\int_0^u\varphi\le2\varphi(0)u$ and
$\Phi\ge1/2$, so
\[
  tR\le2\varphi(0)\,u\,\bigl(u+\sqrt{u^2+4}\bigr)\le2\varphi(0)(1+\sqrt5)\,u<2.59\,u ,
\]
while $2u(2+u^2)/(1+u^2)=2u\bigl(1+1/(1+u^2)\bigr)\ge3u$.

\emph{Case $u\ge1$.} Here $t/\Phi<1$, so $tR<u+1/u$, while the first term of
the bracket equals $2u+2u/(1+u^2)$. The difference, multiplied by $u$, is at
least $u^2-1+2u^2/(1+u^2)\ge1$.

For $F$, put $u=\sqrt s$ and $t=\erf(u/\sqrt2)=2\Phi(u)-1$. Then
$dt/ds=\varphi(u)/u$ and $d^2t/ds^2=-\varphi(u)(1+u^2)/(2u^3)$, while
$\eb'(t)=-\tfrac12\ln(\Phi/\Phibar)$ and $\eb''(t)=-1/(4\Phi\Phibar)$. Hence,
for $s>0$,
\begin{equation}\label{eq:Fsecond}
  F''(s)=-\frac{\varphi(u)(1+u^2)}{4u^3}\,L(u)<0 .
\end{equation}
At $s=0$, $F''(0)=2F_2=-2c_4<0$ by Lemma~\ref{lem:Fj} below.
\end{IEEEproof}

\begin{lemma}[Taylor coefficients]\label{lem:Fj}
The function $F$ is real-analytic on a neighbourhood of $[0,\infty)$, and
$F(s)=\sum_{j\ge1}F_js^j$ near $0$, where $F_j$ is a polynomial of degree $j$
in $1/\pi$ with rational coefficients. In particular
\begin{align*}
  F_1&=\frac1\pi, \qquad F_2=-c_4,\qquad c_4=\frac{1}{3\pi}\Bigl(1-\frac1\pi\Bigr),\\
  F_3&=\frac{7\pi^2-20\pi+24}{90\pi^3},\\
  F_4&=-\frac{9\pi^3-56\pi^2+168\pi-180}{630\pi^4}.
\end{align*}
Moreover $F_j\neq0$ for $1\le j\le8$, with alternating signs; rounded values
are given in Table~\ref{tab:Fj}.
\end{lemma}

\begin{IEEEproof}
For $|t|<1$, $\eb(t)=\ln2-\sum_{k\ge1}t^{2k}/(2k(2k-1))$, so
$F=\sum_{k\ge1}t^{2k}/(2k(2k-1))$ with $t=\erf\sqrt{s/2}$. The function
$\erf(z)/z$ is entire and even, so $t^2=(2s/\pi)\,e(s)^2$ with
$e(s)=1-s/6+s^2/40-\cdots$ entire with rational coefficients. Hence $F$ is
analytic near every $s\ge0$ (where $0\le t<1$), and the coefficient of $s^j$
collects the terms $k\le j$, each a rational multiple of $\pi^{-k}$. The
closed forms follow by expanding. For $5\le j\le8$ the sign of the polynomial
$F_j$ in $1/\pi$ was certified by exact rational arithmetic with a rational
enclosure of $\pi$ (Section~\ref{sec:computer}).
\end{IEEEproof}

\begin{table}[t]
\caption{Taylor coefficients of $F$ at $0$ (rounded to five digits)}\label{tab:Fj}
\centering
\begin{tabular}{@{}cl@{\qquad}cl@{}}
\toprule
$j$ & $F_j$ & $j$ & $F_j$\\
\midrule
1 & $\phantom{-}3.1831\times10^{-1}$ & 5 & $\phantom{-}1.0733\times10^{-4}$\\
2 & $-7.2330\times10^{-2}$ & 6 & $-7.9959\times10^{-6}$\\
3 & $\phantom{-}1.0842\times10^{-2}$ & 7 & $\phantom{-}5.2105\times10^{-7}$\\
4 & $-1.2082\times10^{-3}$ & 8 & $-3.0637\times10^{-8}$\\
\bottomrule
\end{tabular}
\end{table}

We collect the consequences that are used throughout. $F(0)=0$,
$F'(0)=1/\pi$, $F'>0$, and $F$ is strictly concave. The function
\begin{equation}\label{eq:varrho}
  \varrho(s)=\frac s\pi-F(s)
\end{equation}
is convex and increasing on $[0,\infty)$ with $\varrho(0)=0$ and
$\varrho(s)>0$ for $s>0$; hence $\varrho(s)/s$ is non-decreasing. Since
$f''(u)=2F'(u^2)+4u^2F''(u^2)$,
\begin{equation}\label{eq:fsecond}
  f''(u)\le\frac2\pi\qquad\text{for all }u .
\end{equation}
Near $0$, $f(u)=u^2/\pi-c_4u^4+O(u^6)$. Finally, by~\eqref{eq:golden} with
$Q=U$ and~\eqref{eq:DWU}, every input $\mu$ satisfies
\begin{equation}\label{eq:lowsnr}
  I(\mu)\le\int\sum_if(h_i\cdot x)\,d\mu\le\frac1\pi\int\norm{Hx}^2\,d\mu ,
\end{equation}
and the second inequality is strict unless $Hx=0$ $\mu$-almost surely.

\subsection{Basic Properties of the Capacity}

\begin{lemma}\label{lem:basic}
Fix $H$.
\begin{enumerate}
\item[\textup{(i)}] For every $P\ge0$ the supremum in~\eqref{eq:capacity} is
attained, by an input supported in the row space $E$.
\item[\textup{(ii)}] $C$ is concave, non-decreasing and continuous on
$[0,\infty)$, $C(0)=0$, and $0<C(P)\le\min\{m\ln2,\ s_1^2P/\pi\}$ for $P>0$.
\item[\textup{(iii)}] All capacity-achieving inputs at power $P$ have the same
output law $Q_P$, and $Q_P(-y)=Q_P(y)$.
\item[\textup{(iv)}] If $C$ is affine on $[p_1,p_2]$, then $Q_p$ is the same
for all $p\in[p_1,p_2]$, and every mixture of a capacity-achieving input at
$p_1$ with one at $p_2$ achieves capacity at the corresponding intermediate
power.
\item[\textup{(v)}] If $C$ is real-analytic on $(0,\infty)$, then $C'(P)>0$
for every $P>0$.
\end{enumerate}
\end{lemma}

\begin{IEEEproof}
(i) Replacing $X$ by its orthogonal projection on $E$ does not change $HX$
and does not increase the power, so we may restrict to inputs on $E$. The set
of probability measures on $E$ with $\int\norm x^2d\mu\le P$ is tight by
Markov's inequality and closed under weak convergence, hence weakly compact
by Prokhorov's theorem. For each $y$ the function $x\mapsto W_x(y)$ is bounded
and continuous, and so is $x\mapsto\sum_i\eb(t_i(x))$. Therefore
$I(\mu)=H(Q_\mu)-\int\sum_i\eb(t_i)\,d\mu$ is weakly continuous and attains
its maximum.

(ii) Concavity follows from~\eqref{eq:mixture}: a mixture of optimal inputs
at $P_1$ and $P_2$ has at most the mixed power and at least the mixed rate.
Monotonicity and $C\le m\ln2$ are clear, and $C(P)\le s_1^2P/\pi$
is~\eqref{eq:lowsnr}. This gives continuity at $0$; a concave function is
continuous in the interior of its domain. For $P>0$ pick $x$ with
$\norm x^2=P$ and $Hx\neq0$. Then $W_x\neq W_{-x}$, so the pair $\pm x$ has
positive rate.

(iii) If two optimal inputs had different output laws,
by~\eqref{eq:mixture} their equal mixture would have rate above $C(P)$. If
$\mu$ is optimal, so is its reflection $x\mapsto-x$, because
$W_{-x}(y)=W_x(-y)$; its output law is $y\mapsto Q_\mu(-y)$.

(iv) Let $\mu_1,\mu_2$ be optimal at $p_1,p_2$ with output laws $Q_1,Q_2$,
let $0<a<1$, $\mu=(1-a)\mu_1+a\mu_2$ with output law $Q$, and
$p=(1-a)p_1+ap_2$. By~\eqref{eq:mixture},
\begin{align*}
  I(\mu)&=(1-a)\bigl[C(p_1)+D(Q_1\Vert Q)\bigr]\\
        &\quad+a\bigl[C(p_2)+D(Q_2\Vert Q)\bigr]\\
        &\ge(1-a)C(p_1)+aC(p_2)=C(p)\ge I(\mu).
\end{align*}
So $Q_1=Q_2=Q$ and $\mu$ is optimal at $p$.

(v) If $C'(p)=0$ for some $p$, then $C$ is constant on $[p,\infty)$ by
concavity and monotonicity, hence on $(0,\infty)$ by analyticity. This
contradicts $C>0$ and $C(P)\to0$ as $P\to0$.
\end{IEEEproof}

\subsection{Duality and the Optimality Certificate}

\begin{lemma}\label{lem:duality}
Let $P>0$.
\begin{enumerate}
\item[\textup{(i)}] \emph{Weak duality.} For every output law $Q>0$ and every
$\lambda\ge0$,
\begin{equation}\label{eq:dual}
  C(P)\le\lambda P+\sup_x\bigl[D(W_x\Vert Q)-\lambda\norm x^2\bigr].
\end{equation}
\item[\textup{(ii)}] \emph{Certificate.} Let $\mu_0$ be an input of power $P$
with output law $Q_0$, and suppose that for some $\lambda\ge0$ and
$c\in\R$
\begin{equation}\label{eq:kkt}
  D(W_x\Vert Q_0)-\lambda\norm x^2\le c\quad\text{for all }x,
\end{equation}
with equality on the support of $\mu_0$. Then $\mu_0$ achieves capacity at
power $P$, $C(P)=c+\lambda P$, and every capacity-achieving input at power $P$
is supported on the set where equality holds in~\eqref{eq:kkt}.
\item[\textup{(iii)}] \emph{Necessity.} Let $\mu$ achieve capacity at power
$P$, with output law $Q$, and let $\lambda\ge0$ satisfy
$C(p)\le C(P)+\lambda(p-P)$ for all $p>0$. Then~\eqref{eq:kkt} holds with
$Q_0=Q$ and $c=C(P)-\lambda P$, with equality on the support of $\mu$.
\end{enumerate}
\end{lemma}

Such a $\lambda$ exists because $C$ is concave and non-decreasing, and
$\lambda=C'(P)$ when $C$ is differentiable at $P$. By (i) and (iii),
$C(P)$ is the minimum of the right-hand side of~\eqref{eq:dual} over
$(Q,\lambda)$, a convex minimization in $2^m$ real variables. We call
$g(x)=D(W_x\Vert Q_0)-\lambda\norm x^2$ the \emph{optimality function} of the
input.

\begin{IEEEproof}
(i), (ii). Let $\mu$ be any input of power at most $P$.
By~\eqref{eq:golden},
\begin{align*}
  I(\mu)&=\int D(W_x\Vert Q)\,d\mu-D(Q_\mu\Vert Q)\\
        &\le\int\bigl[D(W_x\Vert Q)-\lambda\norm x^2\bigr]d\mu+\lambda P-D(Q_\mu\Vert Q).
\end{align*}
This gives (i). Under the hypothesis of (ii), with $Q=Q_0$, the right-hand
side is at most $c+\lambda P$, and $I(\mu_0)=c+\lambda P$. If $\mu$ achieves
capacity, both inequalities are equalities, so the continuous non-positive
function $D(W_x\Vert Q_0)-\lambda\norm x^2-c$ vanishes on the support of
$\mu$.

(iii) Fix $x$ and $\epsilon\in(0,1)$, and let
$\nu=(1-\epsilon)\mu+\epsilon\delta_x$, with output law $Q_\epsilon$. Its power
is at most $P+\epsilon(\norm x^2-P)$, so
$I(\nu)\le C(P)+\lambda\epsilon(\norm x^2-P)$. On the other hand,
by~\eqref{eq:mixture},
\[
  I(\nu)\ge(1-\epsilon)C(P)+\epsilon D(W_x\Vert Q_\epsilon).
\]
Hence $D(W_x\Vert Q_\epsilon)\le C(P)+\lambda(\norm x^2-P)$; let
$\epsilon\to0$. So the function
$C(P)-\lambda P-D(W_x\Vert Q)+\lambda\norm x^2$ is non-negative. Its integral
against $\mu$ equals $\lambda(\int\norm x^2d\mu-P)\le0$, so it vanishes on the
support of $\mu$.
\end{IEEEproof}

\subsection{Orthogonal Blocks and the Closed Form}

\begin{lemma}[Orthogonal blocks]\label{lem:blocks}
For a block partition with blocks $1,\dots,q$ let $C_k$ be the capacity of
block $k$ alone. Then
\begin{equation}\label{eq:blocks}
  C(H,P)=\max\Bigl\{\sum_{k=1}^qC_k(p_k):\ p_k\ge0,\ \sum_kp_k\le P\Bigr\}.
\end{equation}
\end{lemma}

\begin{IEEEproof}
Let $X_k$ be the orthogonal projection of $X$ on the row space $E_k$ of block
$k$, and $Y^{(k)}$ the outputs of that block. The spaces $E_k$ are mutually
orthogonal, so $\sum_k\mathbb E\norm{X_k}^2\le\mathbb E\norm X^2$. The outputs
$Y^{(k)}$ depend on $X$ only through $X_k$ and are conditionally independent
given $X$. Therefore
\[
  I(X;Y)\le\sum_k\bigl[H(Y^{(k)})-H(Y^{(k)}\mid X)\bigr]=\sum_kI(X_k;Y^{(k)}),
\]
which is at most $\sum_kC_k(\mathbb E\norm{X_k}^2)$. Independent $X_k$,
optimal for the blocks, achieve this bound. The maximum exists because the
$C_k$ are continuous.
\end{IEEEproof}

The next proposition is the closed form mentioned in the introduction. For
complex channels it is due to Mo and Heath: it is the case of equality in
their upper bound at finite signal-to-noise ratio, which channel inversion
attains~\cite{mo2015}. We include a short proof, which also covers real
channels.

\begin{proposition}[Closed form]\label{prop:closedform}
If $HH^{\T}=gI_m$, then $C(H,P)=mF(gP/m)$ for all $P\ge0$. In particular
$C(H,\cdot)$ is real-analytic on $(0,\infty)$. For a complex matrix with
$H_{\mathrm c}H_{\mathrm c}^{*}=gI_m$ and noise variance $s^2$ the capacity
is $2mF\bigl(gP/(ms^2)\bigr)$.
\end{proposition}

\begin{IEEEproof}
The rows are orthogonal with $\norm{h_i}^2=g$, so each row is a block. For a
single row $h$ and an input of power $p$, by~\eqref{eq:lowsnr} and Jensen's
inequality for the concave increasing function $F$,
\[
  I(\mu)\le\int F\bigl((h\cdot x)^2\bigr)d\mu\le F\Bigl(\int(h\cdot x)^2d\mu\Bigr)\le F(gp),
\]
and the pair $\pm\sqrt p\,h/\norm h$ has rate $f(\sqrt{gp})=F(gp)$, because
its output law is uniform. So $C_k(p)=F(gp)$, and by
Lemma~\ref{lem:blocks} and concavity
$C(P)=\max\sum_kF(gp_k)=mF(gP/m)$. If
$H_{\mathrm c}H_{\mathrm c}^{*}=gI_m$, the real model~\eqref{eq:realmodel}
satisfies $HH^{\T}=(2g/s^2)I_{2m}$.
\end{IEEEproof}

\subsection{High Power}

\begin{lemma}[High power]\label{lem:highpower}
Let $K$ be the number of sign patterns of $Hx$ over all $x$ with
$h_i\cdot x\neq0$ for every $i$. Then $\sup_PC(P)\ge\ln K$, with strict
inequality if $K<2^m$. In particular:
\begin{enumerate}
\item[\textup{(a)}] a real $H$ with at least two rows has $\sup C>\ln2$;
\item[\textup{(b)}] the real model of a complex $H_{\mathrm c}$ with at least
two rows has $\sup C>\ln4$;
\item[\textup{(c)}] a real $H$ of rank $2$ whose rows lie on $L\ge3$ distinct
lines has $\sup C>\ln(2L)$.
\end{enumerate}
\end{lemma}

\begin{IEEEproof}
Pick one point in each of the $K$ cells, scale all of them by $A>0$, give each
probability $(1-e)/K$, and give $x=0$ probability $e\in[0,1)$. As
$A\to\infty$ the law of $Y$ given a cell point tends to the point mass at
the pattern of that cell, while $W_0=U$. With $b=1-K/2^m$ the rate tends to
\[
  \ln K+\hb(eb)-eb\ln K+eb\ln(2^m-K)-e\,m\ln2 .
\]
If $K=2^m$ take $e=0$. If $K<2^m$ the limit exceeds $\ln K$ for small $e>0$,
because $\hb(eb)\ge eb\ln\bigl(1/(eb)\bigr)$ dominates the terms that are
linear in $e$.

(a) $K\ge2$. If $K<2^m$ then $\sup C>\ln K\ge\ln2$; if $K=2^m$ then
$\sup C\ge m\ln2\ge2\ln2$. (b) One complex row already gives four cells, so
$K\ge4$, and $K=2^{2m}$ forces $\sup C\ge2m\ln2\ge4\ln2$. (c) The $L$ lines
orthogonal to the rows cut the row space into $2L$ sectors, so $K=2L$, and
$2L<2^L\le2^m$ for $L\ge3$.
\end{IEEEproof}

\subsection{Orbit Inputs}\label{subsec:orbit}

Let $G$ be a finite group of orthogonal maps of the row space $E$ that
contains $-1$ and such that each $g\in G$ permutes the outputs up to sign:
there is a signed permutation $\pi_g$ of the coordinates of $y$ with
\begin{equation}\label{eq:equivariance}
  W_{gx}(y)=W_x(\pi_gy)\qquad\text{for all }x\in E,\ y .
\end{equation}
In this paper $G$ is $\{1,-1\}$, or $\{1,J,-1,-J\}$ with $J$ the
multiplication by $\jj$ in the real model, or the group of rotations of a
plane by multiples of $2\pi/N$.

For $x\in E$ let $\mu_x$ be the uniform input on the orbit $Gx$, $Q_x$ its
output law, and $\iota(x)=I(\mu_x)$. Write
\begin{equation}\label{eq:kappa}
  2^mQ_x(y)=1+\sum_{B\neq\emptyset}\kappa_B(x)\,y_B ,
\end{equation}
where $\kappa_B(x)$ is the average of $t_B$ over the orbit. Since $-1\in G$
and $t_B(-x)=(-1)^{|B|}t_B(x)$, $\kappa_B=0$ when $|B|$ is odd.

\begin{lemma}[Orbit inputs]\label{lem:orbit}
\begin{enumerate}
\item[\textup{(O1)}] $\iota(x)=\sum_if(h_i\cdot x)-D(Q_x\Vert U)$, and
\[
  0\le D(Q_x\Vert U)\le\sum_{B\neq\emptyset}\kappa_B(x)^2\le M\norm x^4\quad(\norm x\le1).
\]
The function $\iota$ is real-analytic, $G$-invariant, and $\iota\le\ln|G|$.
\item[\textup{(O2)}] Fix $x_0\in E$ and write
$\ln\bigl(2^mQ_{x_0}(y)\bigr)=\sum_Bl_By_B$. Then
\begin{equation}\label{eq:O2}
  D(W_x\Vert Q_{x_0})=\sum_if(h_i\cdot x)-l_\emptyset-\sum_{B\neq\emptyset}l_Bt_B(x).
\end{equation}
This function of $x$ is $G$-invariant, $l_B=0$ for $|B|$ odd, and
$|l_B|\le M\norm{x_0}^2$ for small $\norm{x_0}$.
\item[\textup{(O3)}] The gradient of $\iota$ at $x_0$ equals the gradient of
$x\mapsto D(W_x\Vert Q_{x_0})$ at $x=x_0$.
\item[\textup{(O4)}] \emph{The candidate.} For $a>0$ let $x_a$ maximize
$\iota$ on the sphere $\{x\in E:\norm x=a\}$, let $l_B$ be the coefficients of
\textup{(O2)} for $x_0=x_a$, let $\lambda_a$ be the Lagrange multiplier,
$\nabla\iota(x_a)=2\lambda_ax_a$, and
\begin{equation}\label{eq:Theta}
  \Theta(x)=\sum_if(h_i\cdot x)-\sum_{B\neq\emptyset}l_Bt_B(x)-\lambda_a\norm x^2 .
\end{equation}
Then $\Theta$ is real-analytic, even, $G$-invariant, $\Theta(0)=0$,
$\nabla\Theta(x_a)=0$, and
\begin{equation}\label{eq:lambdaa}
  \lambda_a=\frac{\norm{Hx_a}^2}{\pi a^2}+O(a^2)\qquad(a\to0).
\end{equation}
If $\lambda_a>0$ and $\Theta$ attains its maximum over $E$ exactly on the
orbit $Gx_a$, then $\mu_{x_a}$ achieves capacity at power $a^2$, and every
capacity-achieving input at power $a^2$ is supported on $Gx_a$.
\end{enumerate}
\end{lemma}

\begin{IEEEproof}
(O1) By~\eqref{eq:equivariance} the conditional entropy
$\sum_i\eb(t_i)$ is the same at all points of an orbit, so
$\iota(x)=H(Q_x)-\sum_i\eb(t_i(x))=\sum_if(h_i\cdot x)-D(Q_x\Vert U)$.
Next, $D(Q\Vert U)\le\ln(1+\chi^2)\le\chi^2$, and by~\eqref{eq:kappa} and the
orthogonality of the functions $y_B$ the chi-square distance of $Q_x$ from
$U$ is $\sum_{B\neq\emptyset}\kappa_B(x)^2$. Finally $|\kappa_B|\le M\norm x^2$
because $|B|\ge2$ and $|t_i(x)|\le M\norm x$. Analyticity holds because
$Q_x>0$; invariance and $\iota\le\ln|G|$ are clear.

(O2) Expand $-\sum_yW_x(y)\ln Q_{x_0}(y)$ and use that $t_B(x)$ is the mean
of $y_B$ under $W_x$; this gives~\eqref{eq:O2}. Invariance follows
from~\eqref{eq:equivariance}, since $Q_{x_0}$ is invariant under every
$\pi_g$. $Q_{x_0}$ is even in $y$, so $l_B=0$ for odd $|B|$. With
$S(y)=\sum_{B\neq\emptyset}\kappa_B(x_0)y_B$ we have $l_B=2^{-m}\sum_yy_B\ln(1+S(y))$,
and $|\ln(1+S)|\le2|S|$ for $|S|\le1/2$, so
$|l_B|\le2\sum_B|\kappa_B(x_0)|\le M\norm{x_0}^2$.

(O3) By~\eqref{eq:golden} and $G$-invariance,
$\iota(x)=D(W_x\Vert Q_{x_0})-D(Q_x\Vert Q_{x_0})$. The second term is
non-negative and vanishes at $x=x_0$, so its gradient vanishes there.

(O4) $\Theta(x)=D(W_x\Vert Q_{x_a})+l_\emptyset-\lambda_a\norm x^2$
by~\eqref{eq:O2}. Evenness holds because $f$ is even and $l_B=0$ for odd
$|B|$; $\Theta(0)=0$ because $f(0)=0$ and $t_B(0)=0$. The identity
$\nabla\Theta(x_a)=0$ is the Lagrange condition together with (O3). Taking
the scalar product with $x_a$,
\[
  2\lambda_aa^2=\sum_i(h_i\cdot x_a)f'(h_i\cdot x_a)-\sum_{B\ne\emptyset}l_B\,x_a\cdot\nabla t_B(x_a),
\]
and $uf'(u)=2u^2/\pi+O(u^4)$, $x\cdot\nabla t_B(x)=O(\norm x^2)$,
$l_B=O(a^2)$ give~\eqref{eq:lambdaa}. For the last claim apply
Lemma~\ref{lem:duality}(ii) to $\mu_0=\mu_{x_a}$, $Q_0=Q_{x_a}$,
$\lambda=\lambda_a$ and $c=\Theta(x_a)-l_\emptyset$; a point $x\notin E$ has
the same $W_x$ as its projection on $E$ and a larger norm, so it is enough
to consider $x\in E$.
\end{IEEEproof}

%% file: sec04_parity.tex
\section{A Parity Lemma and the Continuation Theorem}\label{sec:parity}

This section contains the one non-elementary ingredient of the paper. It uses
two theorems from real-analytic geometry, which we quote first.

\subsection{Two Theorems on Analytic Sets}

Let $M$ be a real-analytic manifold with a countable basis. A subset $S$ of
$M$ is \emph{semi-analytic} if every point of $M$ has a neighbourhood $V$ such
that $S\cap V$ is a finite union of sets of the form
$\{f_1=\dots=f_k=0,\ g_1>0,\dots,g_l>0\}$ with $f_i,g_j$ real-analytic on $V$.
Zero sets of analytic functions, sets of the form $\{\Delta=0,\ f\ge a\}$ with
$\Delta,f$ analytic, and single points are semi-analytic.

\begin{theorem}[{\L}ojasiewicz~{\cite[Th.~1, 2]{lojasiewicz1964}}]\label{thm:loja}
Let $S_1,\dots,S_r$ be semi-analytic subsets of $M$. There are a locally
finite simplicial complex $K$ and a homeomorphism $\tau$ of its polyhedron
$|K|$ onto $M$ such that, for every open simplex $\sigma$ of $K$ and every
$j$, the set $\tau(\sigma)$ is either contained in $S_j$ or disjoint from it.
\end{theorem}

Let $X$ be the polyhedron of a locally finite simplicial complex and $x$ a
vertex. The \emph{link} of $x$ is the subcomplex formed by the simplices that
do not contain $x$ but span a simplex together with $x$. Its Euler
characteristic equals $1-\sum_i(-1)^i\operatorname{rank}H_i(X,X\setminus\{x\})$,
so it depends only on the topology of $X$ near $x$ and not on the
triangulation. We may therefore speak of the Euler characteristic of the
link of any point $x$ of a triangulable space: triangulate with $x$ as a
vertex.

\begin{theorem}[Sullivan~{\cite[Cor.~2]{sullivan1971}}]\label{thm:sullivan}
Let $Z$ be the zero set of a real-analytic function on $M$, and $x\in Z$.
Then the link of $x$ in $Z$ has even Euler characteristic.
\end{theorem}

For a curve this says that an even number of half-branches meet at every
point: an arc of $Z$ cannot end. Sullivan's theorem says the same in every
dimension, so nothing has to be assumed about the dimension of $Z$.
Reference~\cite{sullivan1971} is a short announcement with a sketch of the
proof; complete proofs are in~\cite{burghelea1972}
and~\cite{hardt1974}. Of~\cite{lojasiewicz1964} we use only the
statement above.

\subsection{The Parity Lemma}

\begin{lemma}[Parity lemma]\label{lem:parity}
Let $\Delta$ and $f$ be real-analytic functions on $M$, $Z=\{\Delta=0\}$,
$p_0\in Z$ and $a=f(p_0)$. Assume:
\begin{enumerate}
\item[\textup{(i)}] $p_0$ is the only point of $Z$ with $f=a$;
\item[\textup{(ii)}] $p_0$ has a neighbourhood $V$ in which
$Z\cap\{f\ge a\}$ is an arc starting at $p_0$, that is, a set homeomorphic to
$[0,1)$ with $p_0$ corresponding to $0$.
\end{enumerate}
Then the connected component $X$ of $p_0$ in $Z\cap\{f\ge a\}$ is not compact.
\end{lemma}

\begin{IEEEproof}
Suppose that $X$ is compact. The set $S=Z\cap\{f\ge a\}$ is semi-analytic and
closed. Apply Theorem~\ref{thm:loja} to $S$ and $\{p_0\}$, and identify $M$
with $|K|$.

\emph{Step 1: $X$ is a finite complex.} $S$ is a union of open simplices and
is closed, so it is the polyhedron of a subcomplex. A closed simplex is
connected, so every connected component of $S$ is the polyhedron of a
subcomplex as well. Let $K_X$ be the subcomplex with $|K_X|=X$. It is finite,
because $X$ is compact and $K$ is locally finite. The point $p_0$ is a vertex
of $K_X$. By local finiteness the union of the simplices of $S$ that are not
in $K_X$ is closed; hence $X$ is open in $S$.

\emph{Step 2: the star of $p_0$.} The arc of (ii) is connected and contains
$p_0$, so $X\cap V=S\cap V$ is that arc. A vertex at which two or more edges
meet, or which lies on a simplex of dimension at least two, has no
neighbourhood homeomorphic to $[0,1)$ in which it corresponds to $0$. So
exactly one edge of $K_X$ contains $p_0$, and no simplex of higher dimension
does.

\emph{Step 3: a count.} For a simplex $s$ of $K_X$ let $c(s)$ be the number
of simplices of $K_X$ that properly contain $s$. By Step 2,
$c(\{p_0\})=1$. We claim that $c(s)$ is even for every other simplex.

Let $s\neq\{p_0\}$ and let $x$ be its barycentre. Then $x\in X$ and
$x\neq p_0$, so $f(x)>a$ by (i). Hence $S$ coincides with $Z$ near $x$, and by
Step 1 so does $X$. Therefore the link of $x$ in $Z$ can be computed in
$K_X$. Coning from $x$ subdivides $s$ and the simplices that contain it and
makes $x$ a vertex, whose link is the join $\partial s*L_s$; here $\partial s$
is the boundary of $s$, a sphere of dimension $\dim s-1$ (empty if $s$ is a
vertex), and $L_s$ is the link of $s$, formed by the simplices of $K_X$ that
are disjoint from $s$ and span a simplex together with $s$. The simplices of
$L_s$ correspond one-to-one to the simplices that properly contain $s$, so
$L_s$ has $c(s)$ simplices and $\chi(L_s)\equiv c(s)\pmod 2$. For finite
complexes $A$ and $B$,
\[
  \chi(A*B)=\chi(A)+\chi(B)-\chi(A)\chi(B),
\]
and $\chi(\partial s)\in\{0,2\}$. So the Euler characteristic of the link of
$x$ has the parity of $c(s)$. By Theorem~\ref{thm:sullivan} it is even.

\emph{Step 4: the handshake lemma.} Consider the graph whose vertices are
the simplices of $K_X$, two of them being joined when one is a proper face of
the other. The degree of $s$ is the number of its proper faces plus $c(s)$,
that is, $2^{\dim s+1}-2+c(s)$, which has the parity of $c(s)$. By Step 3
exactly one vertex of this finite graph has odd degree. This is impossible,
because the degrees of a finite graph add up to twice the number of edges.
\end{IEEEproof}

\subsection{The Continuation Theorem}

\begin{theorem}[Continuation]\label{thm:continuation}
Let $\pw\colon M\to(0,\infty)$ and $\Delta\colon M\to\R$ be real-analytic,
$Z=\{\Delta=0\}$, and $Z_P=Z\cap\{\pw=P\}$. Assume:
\begin{enumerate}
\item[\textup{(a)}] there is $\epsilon>0$ such that $Z_P$ consists of exactly
one point for every $P\in(0,\epsilon)$;
\item[\textup{(b)}] for all $0<P_1<P_2$ the set $Z\cap\{P_1\le\pw\le P_2\}$ is
compact.
\end{enumerate}
Then $Z_P$ is non-empty for every $P>0$.
\end{theorem}

\begin{IEEEproof}
For $P\in(0,\epsilon)$ let $z(P)$ be the point of $Z_P$. Fix
$a\in(0,\epsilon)$ and $P_2\in(a,\epsilon)$. By (b) the set
$Z\cap\{a\le\pw\le P_2\}$ is compact, and by (a) the continuous function
$\pw$ maps it bijectively onto $[a,P_2]$. A continuous bijection from a
compact space onto a Hausdorff space is a homeomorphism. Since $P_2$ is
arbitrary, $P\mapsto z(P)$ is a homeomorphism of $[a,\epsilon)$ onto
$Z\cap\{a\le\pw<\epsilon\}$.

Now apply Lemma~\ref{lem:parity} with $f=\pw$ and $p_0=z(a)$. Hypothesis (i)
is (a). For hypothesis (ii) take $V=\{\pw<\epsilon\}$: there
$Z\cap\{\pw\ge a\}$ is the arc $z([a,\epsilon))$. So the component $X$ of
$p_0$ in $Z\cap\{\pw\ge a\}$ is not compact. For every $R>a$ the set
$X\cap\{\pw\le R\}$ is closed in the compact set $Z\cap\{a\le\pw\le R\}$, hence
compact. Therefore $\pw$ is unbounded on $X$. As $X$ is connected, $\pw(X)$ is
an interval that contains $a$ and is unbounded: $\pw(X)=[a,\infty)$. Together
with (a) this shows $Z_P\neq\emptyset$ for all $P>0$.
\end{IEEEproof}

\begin{remark}[Quotients]\label{rem:quotient}
We apply Theorem~\ref{thm:continuation} in the following situation. $\Omega$
is an open subset of a Euclidean space, $G$ is a finite group of
real-analytic diffeomorphisms of $\Omega$ such that no $g\neq1$ has a fixed
point, and $\pw,\Delta$ are $G$-invariant real-analytic functions on
$\Omega$. Then the orbit space $M=\Omega/G$ is a real-analytic manifold with
a countable basis, the projection $\Omega\to M$ is a local analytic
diffeomorphism, and $\pw,\Delta$ descend to real-analytic functions on $M$.
Hypothesis (a) becomes: for $0<P<\epsilon$ the set
$\{\Delta=0,\ \pw=P\}\subset\Omega$ is exactly one orbit of $G$. Hypothesis
(b) holds on $M$ if it holds on $\Omega$.
\end{remark}

\begin{remark}
Passing to the quotient is what makes hypothesis (i) of the parity lemma
available: on $\Omega$ itself the level set $\{\Delta=0,\pw=a\}$ has $|G|$
points, and a compact component could join two of them. The freeness of the
action is essential. For the channels of the exceptional set that we
computed, the low-power optimum consists of two groups of points with a free
weight (Sections~\ref{sec:exceptional} and~\ref{sec:tested}). The
corresponding parameter space has a boundary, where a weight vanishes, and
hypothesis (b) can fail there. This is why the method of this section stops
at the exceptional set.
\end{remark}

%% file: sec05_lowpower.tex
\section{The Optimal Input at Low Power}\label{sec:lowpower}

In this section we determine the capacity-achieving inputs for all
sufficiently small powers, in the three situations of
Theorems~\ref{thm:real}--\ref{thm:planar}. In each case the candidate is the
orbit input $\mu_{x_a}$ of Lemma~\ref{lem:orbit}~(O4), and the task is to show
that the function $\Theta$ of~\eqref{eq:Theta} is maximal exactly on the orbit
$Gx_a$. The quadratic part of $\Theta$ only selects the top singular
direction. The decision between the points of that direction is made by the
quartic part, through the constant $c_4>0$ of Lemma~\ref{lem:Fj}, and in the
planar case by the part of degree $N$.

\subsection{Real Channels}

\begin{proposition}\label{prop:lowreal}
Let $H$ be real with singular values $s_1>s_2\ge\cdots$ $(s_1$ simple$)$, and
let $G=\{1,-1\}$. There is $a_1>0$ such that for every $0<a\le a_1$ the pair
$\pm x_a$ of Lemma~\ref{lem:orbit}~\textup{(O4)}, with equal weights, achieves
capacity at power $a^2$, and every capacity-achieving input at power $a^2$ is
supported on $\{x_a,-x_a\}$.
\end{proposition}

\begin{IEEEproof}
Let $v\in E$ be the unit right singular vector for $s_1$ and $\gv=Hv$, so
that $\norm\gv=s_1$ and $H^{\T}\gv=s_1^2v$. Write $x=\xi v+z$ with $z\in E$
orthogonal to $v$. Then
\begin{equation}\label{eq:split}
  Hx=\xi\gv+Hz,\qquad \gv\cdot Hz=0,\qquad \norm{Hz}\le s_2\norm z .
\end{equation}
Put $\kappa_0=(s_1^2-s_2^2)/\pi>0$ and $A_4=\sum_i\gv_i^4>0$. By
Lemma~\ref{lem:orbit}~(O4) it suffices to show that, for small $a$,
$\lambda_a>0$ and $\Theta$ is maximal exactly at $\pm x_a$.

\emph{Step 1: estimates as $a\to0$.}
(1a) By (O1) and~\eqref{eq:lowsnr},
$\iota(x_a)\ge\iota(av)\ge s_1^2a^2/\pi-Ma^4$ and
$\iota(x)\le\norm{Hx}^2/\pi$.
(1b) With $x_a=\xi_av+z_a$, \eqref{eq:split} gives
$\norm{Hx_a}^2\le s_1^2a^2-\pi\kappa_0\norm{z_a}^2$, hence with (1a)
$\norm{z_a}^2\le Ma^4$. Choose the sign of $x_a$ so that $\xi_a>0$; then
$a^2-Ma^4\le\xi_a^2\le a^2$.
(1c) By (O2), $|l_B|\le Ma^2$, and by~\eqref{eq:lambdaa} and (1b),
$\lambda_a=s_1^2/\pi+O(a^2)$. So $\lambda_a>0$.

\emph{Step 2: concavity across $v$.} Fix $\xi$. By~\eqref{eq:fsecond},
\eqref{eq:split} and the boundedness of the second derivatives of the
functions $t_B$, the Hessian of $z\mapsto\Theta(\xi v+z)$ is at most
\[
  \frac2\pi s_2^2+M\sum_B|l_B|-2\lambda_a=:-2\kappa_a ,
\]
and $\kappa_a\to\kappa_0$. So for small $a$ we have $\kappa_a\ge\kappa_0/2$:
for each $\xi$ the function $z\mapsto\Theta(\xi v+z)$ is strictly concave,
has a unique maximizer $z(\xi)$, and no other critical point.

\emph{Step 3: reduction to one variable.} Let
$\vartheta(\xi)=\max_z\Theta(\xi v+z)$. It is even, and
$\sup\Theta=\sup\vartheta$. Since $x_a$ is a critical point of $\Theta$,
$z_a=z(\xi_a)$ and $\vartheta'(\xi_a)=0$. It suffices to show
$\vartheta(\xi)<\vartheta(\xi_a)$ for all $\xi\neq\pm\xi_a$.

\emph{Step 4: the far region.} Fix $\rho_0\in(0,1]$, to be chosen in Step 5.
Writing $f(u)=u^2/\pi-\varrho(u^2)$ and using~\eqref{eq:split},
\begin{multline}\label{eq:far}
  \Theta(x)\le-\sum_i\varrho\bigl((h_i\cdot x)^2\bigr)-\kappa_0\norm z^2\\
  +\Bigl|\frac{s_1^2}{\pi}-\lambda_a\Bigr|\norm x^2+\sum_B|l_B| .
\end{multline}
Let $|\xi|\ge\rho_0$. Since $\norm{Hx}^2\ge s_1^2\xi^2$, some row has
$(h_i\cdot x)^2\ge s_1^2\xi^2/m$, and $\varrho(s)\ge(\varrho(s_0)/s_0)s$ for
$s\ge s_0=s_1^2\rho_0^2/m$. So $\sum_i\varrho\ge c_5\xi^2$ with $c_5>0$
depending on $\rho_0$, and by (1c)
\[
  \Theta(x)\le-\tfrac12c_5\rho_0^2+Ma^2<0
\]
for small $a$. Hence $\vartheta(\xi)<0$ for $|\xi|\ge\rho_0$.

\emph{Step 5: the near region.} For $w\ge0$ and $\zeta\perp v$ put
$\Lambda(w,\zeta)=\Theta\bigl(\sqrt w\,(v+\zeta)\bigr)$. Because $\Theta$ is
even and analytic, $\Lambda$ is analytic in $(w,\zeta)$, and
$\Lambda(0,\zeta)=0$, so $\Lambda=w\,\Xi(w,\zeta)$ with $\Xi$ analytic. $\Xi$
is affine in the bounded parameters $(l_B,\lambda_a)$, so on the compact set
$\{0\le w\le1,\ \norm\zeta\le1\}$ its second derivatives are bounded uniformly
in $a$: by $M_1$ for $\partial^2/\partial w^2$ and by $M_2$ for
$\partial^2/\partial w\,\partial\zeta$. We use four facts.

(5a) $\Xi(0,\zeta)$ is the quadratic part of $\Theta$ at $v+\zeta$, and
$\partial_w\Xi(0,\zeta)$ is its quartic part. Since
$f(u)=u^2/\pi-c_4u^4+\cdots$ and $h_i\cdot(v+\zeta)=\gv_i+h_i\cdot\zeta$,
\[
  \partial_w\Xi(0,\zeta)\le-c_4\sum_i(\gv_i+h_i\cdot\zeta)^4+M\sum_B|l_B|(1+\norm\zeta)^4 .
\]

(5b) By Step 2 the Hessian of $\Xi$ in $\zeta$ is at most $-2\kappa_a$. So
for each $w$ there is a unique maximizer $\zeta^*(w)$, analytic in $w$, and
$\Xi^*(w)=\Xi(w,\zeta^*(w))$ is analytic with
$(\Xi^*)'=\partial_w\Xi$ and
\[
  (\Xi^*)''\le\partial_w^2\Xi+\frac{\norm{\partial_w\partial_\zeta\Xi}^2}{2\kappa_a}
  \le M_1+\frac{M_2^2}{\kappa_0}=:M_3 .
\]

(5c) $\nabla_\zeta\Xi(0,0)=O(\sum_B|l_B|)$, because $H^{\T}Hv=s_1^2v$ is
orthogonal to $\zeta$. Hence
\[
  \norm{\zeta^*(w)}\le\frac{\norm{\nabla_\zeta\Xi(w,0)}}{2\kappa_a}\le\frac{Ma^2+M_2w}{\kappa_0}.
\]

(5d) For $\xi\neq0$, substituting $z=\xi\zeta$ gives
$\vartheta(\xi)=\Upsilon(\xi^2)$ with $\Upsilon(w)=w\,\Xi^*(w)$; also
$\vartheta(0)=0=\Upsilon(0)$, because $z\mapsto\Theta(z)$ is strictly concave
with a critical point at $z=0$.

Now choose $\rho_0$ so small, and then $a$ so small, that by (5c)
$\norm{\zeta^*(w)}\le1$ and
$\sum_i(\gv_i+h_i\cdot\zeta^*(w))^4\ge A_4/2$ on $[0,\rho_0^2]$, and that
$(2M_1+M_3)\rho_0^2$ and $Ma^2$ are each below $c_4A_4/4$. Then, on
$[0,\rho_0^2]$, by (5a) and (5b),
\begin{align*}
  \Upsilon''&=2(\Xi^*)'+w(\Xi^*)''\\
            &\le-c_4A_4+2Ma^2+(2M_1+M_3)\rho_0^2<0 .
\end{align*}
So $\Upsilon$ is strictly concave on $[0,\rho_0^2]$. Its derivative vanishes
at $\xi_a^2$, which lies in $(0,\rho_0^2)$ for small $a$. Hence $\xi_a^2$ is
its unique maximizer there, and $\Upsilon(\xi_a^2)>\Upsilon(0)=0$.

\emph{Conclusion.} $\vartheta<0<\vartheta(\xi_a)$ for $|\xi|\ge\rho_0$, and
$\vartheta(\xi)<\vartheta(\xi_a)$ for $|\xi|\le\rho_0$, $\xi\neq\pm\xi_a$. So
$\Theta$ is maximal exactly at $\pm x_a$.
\end{IEEEproof}

\begin{remark}\label{rem:uniquepair}
In Proposition~\ref{prop:lowreal} the capacity-achieving input is unique: an
input supported on $\{x_a,-x_a\}$ whose output law is that of the equal-weight
pair (Lemma~\ref{lem:basic}(iii)) has equal weights, because
$W_{x_a}\neq W_{-x_a}$.
\end{remark}

\subsection{Complex Channels}

Let $H$ be the real model~\eqref{eq:realmodel} of a complex matrix. Its rows
come in pairs $(k,\Re)$, $(k,\Im)$, and the multiplication by $\jj$ is an
orthogonal map $J$ of $E$ with $J^2=-1$ that permutes the outputs up to sign.
Suppose that the complex largest singular value is simple. Then the real
model has largest singular value $s_1$ of multiplicity exactly two, with
singular space $V_1=\operatorname{span}\{v,Jv\}$, and the next singular value
satisfies $s_2<s_1$. For the unit vectors
$\omega_\theta=\cos\theta\,v+\sin\theta\,Jv$ of $V_1$, the entries of
$H\omega_\theta$ are the real and imaginary parts of $e^{\jj\theta}c_k$,
where $c=s_1u$ and $u$ is the unit left singular vector of the complex
matrix. Since $(\Re w)^4+(\Im w)^4=\tfrac34|w|^4+\tfrac14\Re(w^4)$,
\begin{align}\label{eq:A4theta}
  A_4(\theta)&:=\sum_i(h_i\cdot\omega_\theta)^4\notag\\
  &=\frac34\sum_k|c_k|^4+\frac{s_1^4}{4}\,\Re\bigl(e^{4\jj\theta}Z\bigr),
  \quad Z=\sum_ku_k^4 ,
\end{align}
and $A_4\ge\tfrac12\sum_k|c_k|^4>0$. If $Z\neq0$, $A_4$ has exactly four
minimizers modulo $2\pi$. They form one orbit of $\theta\mapsto\theta+\pi/2$,
and each is non-degenerate.

\begin{proposition}\label{prop:lowcomplex}
Assume that the complex largest singular value is simple and $Z\neq0$, and
let $G=\{1,J,-1,-J\}$. There is $a_1>0$ such that for every $0<a\le a_1$ the
quadruple $\mu_{x_a}$ of Lemma~\ref{lem:orbit}~\textup{(O4)} achieves capacity
at power $a^2$, and every capacity-achieving input at power $a^2$ is
supported on $Gx_a$.
\end{proposition}

\begin{IEEEproof}
Write $x=\xi+z$ with $\xi\in V_1$ and $z\in E$ orthogonal to $V_1$; then
$\norm{Hx}^2=s_1^2\norm\xi^2+\norm{Hz}^2$ and $\norm{Hz}\le s_2\norm z$.
Steps 1 to 4 of the proof of Proposition~\ref{prop:lowreal} go through with
two changes: in (1a) compare with $a\omega$ for a unit vector
$\omega\in V_1$, and in Step 2 let $z$ range over the orthogonal complement
of $V_1$ in $E$. They give: $\norm{z_a}^2\le Ma^4$; $|l_B|\le Ma^2$;
$\lambda_a=s_1^2/\pi+O(a^2)>0$; a unique maximizer $z(\xi)$ for every
$\xi\in V_1$; and the reduced function
$\vartheta(\xi)=\max_z\Theta(\xi+z)$ on $V_1$, which is analytic, invariant
under $J$, has a critical point at $\xi_a$, and satisfies $\vartheta<0$ for
$\norm\xi\ge\rho_0$.

\emph{Step $5'$: the near region.} For a unit vector $\omega\in V_1$,
$w\ge0$ and $\zeta\perp V_1$ put
$\Theta\bigl(\sqrt w(\omega+\zeta)\bigr)=w\,\Xi(w,\omega,\zeta)$,
$\Xi^*(w,\omega)=\max_\zeta\Xi$, and
$\Upsilon(w,\omega)=w\,\Xi^*(w,\omega)=\vartheta(\sqrt w\,\omega)$. As in
Proposition~\ref{prop:lowreal}, $\Xi^*$ is analytic, and on
$\{0\le w\le\rho_0^2\}$ its derivatives of each order are bounded uniformly
in $a$.

(i) $\Xi^*(0,\omega)=\max_\zeta\Theta_2(\omega+\zeta)$, where $\Theta_2$ is
the quadratic part of $\Theta$. This is a quadratic form in $\omega$ on the
plane $V_1$, invariant under the quarter turn $J$. Such a form is a multiple
of $\norm\omega^2$. So $\Xi^*(0,\omega)=\alpha_a$ is a constant.

(ii) The maximizer at $w=0$ is linear in $\omega$ with norm
$O(\sum_B|l_B|)$, because $H^{\T}H\omega\in V_1$. So
\[
  \partial_w\Xi^*(0,\omega_\theta)=-c_4A_4(\theta)+E_a(\theta),
\]
with $E_a=O(a^2)$ in $C^2$.

(iii) As in Step 5 of Proposition~\ref{prop:lowreal}, for a suitable
$\rho_0$ and all small $a$,
\[
  -M\le\partial_w^2\Upsilon\le-\tfrac14c_4\min A_4\quad\text{on }[0,\rho_0^2],
\]
for every $\omega$.

(iv) $\xi_a$ is a critical point of $\vartheta$ with
$0<\norm{\xi_a}^2<\rho_0^2$, so $\partial_w\Upsilon$ vanishes at
$(\norm{\xi_a}^2,\xi_a/\norm{\xi_a})$. Since
$\partial_w\Upsilon(0,\omega)=\alpha_a$, (iii) gives
$ca^2\le\alpha_a\le Ma^2$ with $c>0$.

\emph{Step $6'$: the angle.} Put
$\psi_a(\sigma,\theta)=\Upsilon(\alpha_a\sigma,\omega_\theta)/\alpha_a^2$. By
(i) and (ii),
\[
  \psi_a=\sigma+\sigma^2\,\partial_w\Xi^*(0,\omega_\theta)+\alpha_a\sigma^3R_a ,
\]
with $R_a$ bounded in $C^2$. So $\psi_a\to\psi_0=\sigma-c_4A_4(\theta)\sigma^2$
in $C^2$ on compact sets. By (iii) each $\psi_a(\cdot,\theta)$ is strictly
concave, so $m_a(\theta):=\max_\sigma\psi_a(\sigma,\theta)$ is attained at
one point, and $m_a$ converges in $C^2$ to
\[
  m_0(\theta)=\frac{1}{4c_4A_4(\theta)},
\]
whose maximizers are the four minimizers $\theta_j$ of $A_4$, all
non-degenerate. Take disjoint intervals $U_j$ around them, permuted by
$\theta\mapsto\theta+\pi/2$, on which $m_0''<0$. For small $a$, $m_a''<0$ on
each $U_j$, and outside their union $m_a$ is below its maximum. The function
$m_a$ is invariant under $\theta\mapsto\theta+\pi/2$. So each $U_j$ contains
exactly one critical point of $m_a$, the four of them form one orbit, and
they are exactly the global maximizers of $m_a$.

\emph{Step $7'$: the candidate is one of them.} Let $\theta_a$ be the angle
of $\xi_a$. It is a critical point of $m_a$. For the complex row $k$ put
$\tau_k=t_{k,\Re}+\jj t_{k,\Im}$, so that $\tau_k(Jx)=\jj\tau_k(x)$.
Averaging over the orbit one finds $\kappa_B=0$ for the two outputs of one
complex row, and $\sum\kappa_B^2=\tfrac12|\tau_k|^2|\tau_l|^2$ over the four
sets $B$ with one output in row $k$ and one in row $l\neq k$. Since
$D(Q\Vert U)=\tfrac12\sum_B\kappa_B^2+O(\norm x^6)$ and
$f(u)=u^2/\pi-c_4u^4+O(u^6)$, (O1) gives for a unit vector $\omega_\theta$
\begin{align}\label{eq:iotaexp}
  \iota(a\omega_\theta)&=\frac{s_1^2a^2}{\pi}-\bigl(c_4A_4(\theta)+c'\bigr)a^4+O(a^6),\notag\\
  c'&=\frac1{\pi^2}\sum_{k<l}|c_k|^2|c_l|^2 ,
\end{align}
and $c'$ does not depend on $\theta$. For $x_a=\xi_a+z_a$ the same expansions,
with $\norm{Hx_a}^2\le s_1^2a^2$ and $\norm{z_a}\le Ma^2$, give
\[
  \iota(x_a)\le\frac{s_1^2a^2}{\pi}-\bigl(c_4A_4(\theta_a)+c'\bigr)a^4+Ma^5 .
\]
Since $\iota(x_a)\ge\iota(a\omega_\theta)$ for every $\theta$, we get
$A_4(\theta_a)\le\min A_4+Ma$. So $\theta_a$ lies in some $U_j$ for small
$a$, and is therefore a global maximizer of $m_a$.

\emph{Conclusion.} $\vartheta<0$ for $\norm\xi\ge\rho_0$, and for
$\norm\xi\le\rho_0$ the maximum of $\vartheta$ is positive and is attained
exactly on the orbit of $\xi_a$. So the maximum of $\Theta$ is attained
exactly on $Gx_a$.
\end{IEEEproof}

\subsection{Planar Channels With a Rotation Symmetry}

In the setting of Theorem~\ref{thm:planar}, $E$ is a plane and $G$ is the
group of rotations of $E$ by multiples of $2\pi/N$, with $N$ even and
$N\ge6$; each of them permutes the rows up to sign. Then $H^{\T}H$ commutes
with these rotations, so $H^{\T}H=s^2I$ on $E$ and $\norm{Hx}=s\norm x$. Unit
vectors are $\omega_\theta$, and
$h_i\cdot\omega_\theta=r_i\cos(\theta-\phi_i)$.

A $G$-invariant homogeneous polynomial of degree $2i$ on the plane,
restricted to the unit circle, is a trigonometric polynomial whose
frequencies lie in $\{-2i,\dots,2i\}$ and are multiples of $N$. Hence
\begin{equation}\label{eq:harmonics}
  \parbox{0.82\columnwidth}{it is constant if $2i<N$, and of the form
  $\mathrm{const}+\Re(\gamma e^{\jj N\theta})$ if $2i=N$.}
\end{equation}

\begin{proposition}\label{prop:lowplanar}
Assume $F_{N/2}Z_N\neq0$. There is $a_1>0$ such that for every $0<a\le a_1$
the $N$-point input $\mu_{x_a}$ of Lemma~\ref{lem:orbit}~\textup{(O4)}, an
$N$-PSK constellation, achieves capacity at power $a^2$, and every
capacity-achieving input at power $a^2$ is supported on $Gx_a$.
\end{proposition}

\begin{IEEEproof}
Now $x_a=a\,\omega_{\theta_a}$ and there is no variable $z$.

\emph{Estimates.} As in Proposition~\ref{prop:lowreal},
$|l_B|\le Ma^2$ and $\lambda_a=s^2/\pi+O(a^2)>0$.

\emph{Far region.} As in~\eqref{eq:far},
$\Theta(x)\le-\sum_i\varrho((h_i\cdot x)^2)+|s^2/\pi-\lambda_a|\norm x^2+\sum_B|l_B|$,
and $\sum_i\varrho\ge c_5\norm x^2$ for $\norm x\ge\rho_0$. So $\Theta<0$
there for small $a$.

\emph{Near region.} Put
$\Upsilon(w,\theta)=\Theta(\sqrt w\,\omega_\theta)$. It is analytic, with
derivatives bounded uniformly in $a$. Expand $\Theta$ at $0$ into
homogeneous parts and use~\eqref{eq:harmonics}:
\begin{multline}\label{eq:Yexp}
  \Upsilon(w,\theta)=\alpha_aw+b_2w^2+\dots+b_{N/2}w^{N/2}\\
  +w^{N/2}\,\Re\bigl(\gamma_ae^{\jj N\theta}\bigr)+w^{N/2+1}R_a(w,\theta),
\end{multline}
with constants $b_i$ and $R_a$ bounded in $C^2$. Here
$b_2=-c_4A_4+O(a^2)$, where
$A_4=\sum_i(h_i\cdot\omega)^4=\tfrac38\sum_ir_i^4>0$ is constant
by~\eqref{eq:harmonics}. The coefficient $\gamma_a$ is the $N$th harmonic of
the part of $\Theta$ of degree $N$. The contribution of
$\sum_if(h_i\cdot x)$ to that part is
$F_{N/2}\sum_ir_i^N\cos^N(\theta-\phi_i)$, whose $N$th harmonic is
\[
  \gamma_0=2^{1-N}F_{N/2}Z_N ;
\]
the contribution of the terms with $l_B$ is $O(a^2)$. So
$\gamma_a=\gamma_0+O(a^2)$, and $\gamma_0\neq0$ by hypothesis.

As in Proposition~\ref{prop:lowreal}, for a suitable $\rho_0$ and small
$a$, $-M\le\partial_w^2\Upsilon\le-c_4A_4$ on $[0,\rho_0^2]$. Since
$\partial_w\Upsilon$ vanishes at $(a^2,\theta_a)$ and equals $\alpha_a$ at
$w=0$, we get $ca^2\le\alpha_a\le Ma^2$. So for each $\theta$ the function
$\Upsilon(\cdot,\theta)$ has a unique maximizer $w^*(\theta)$ on
$[0,\rho_0^2]$, and $ca^2\le w^*(\theta)\le Ma^2$.

\emph{The angle.} Let $m_a(\theta)=\Upsilon(w^*(\theta),\theta)$. Then
$m_a'=\partial_\theta\Upsilon$ and
$m_a''=\partial_\theta^2\Upsilon-(\partial_w\partial_\theta\Upsilon)^2/\partial_w^2\Upsilon$
at $w=w^*(\theta)$, so by~\eqref{eq:Yexp}
\begin{align*}
  m_a'&=(w^*)^{N/2}\bigl[-N\,\Im(\gamma_ae^{\jj N\theta})+O(a^2)\bigr],\\
  m_a''&=(w^*)^{N/2}\bigl[-N^2\Re(\gamma_ae^{\jj N\theta})+O(a^2)\bigr].
\end{align*}
The mixed term is $O((w^*)^{N-2})=O((w^*)^{N/2+1})$; this is where $N\ge6$ is
used. Let $\psi=N\theta+\arg\gamma_a$. A critical point of $m_a$ has
$|\sin\psi|=O(a^2)$. Where $\cos\psi\ge1/2$ we have $m_a''<0$, and where
$\cos\psi\le-1/2$ we have $m_a''>0$. So $m_a$ has at most one critical point
in each of the $N$ intervals where $\cos\psi\ge1/2$, these intervals are
permuted by $G$, and the global maximizers of $m_a$ are exactly one point in
each of them: one orbit.

\emph{The candidate.} $\theta_a$ is a critical point of $m_a$. By (O1),
$\iota(a\omega_\theta)=\sum_if(a\,h_i\cdot\omega_\theta)-D(Q\Vert U)$. In the
first term, by~\eqref{eq:harmonics}, the only dependence on $\theta$ up to
order $a^N$ is $a^N\Re(\gamma_0e^{\jj N\theta})$. The second term is a
convergent series of products of at least two coefficients $\kappa_B$. Each
$\kappa_B$ is $G$-invariant and vanishes to order two at $x=0$, so
by~\eqref{eq:harmonics} its dependence on $\theta$ starts at order $N$, and
that of a product of two or more starts at order $N+2$. Hence
\[
  \iota(a\omega_\theta)=\beta(a)+a^N\Re(\gamma_0e^{\jj N\theta})+O(a^{N+2}),
\]
with $\beta$ independent of $\theta$. Since $x_a$ maximizes $\iota$ on the
circle, $\Re(\gamma_0e^{\jj N\theta_a})\ge|\gamma_0|-Ma^2$, so
$\cos\psi\ge1/2$ at $\theta_a$: $\theta_a$ is a global maximizer of $m_a$.

\emph{Conclusion.} $\Theta<0$ for $\norm x\ge\rho_0$, and for
$\norm x\le\rho_0$,
$\Theta(\sqrt w\,\omega_\theta)\le m_a(\theta)\le m_a(\theta_a)=\Theta(x_a)$,
with equality only on $Gx_a$; and $\Theta(x_a)>0$.
\end{IEEEproof}

%% file: sec06_proofs.tex
\section{Proofs of the Main Theorems}\label{sec:proofs}

\subsection{Blocks at Low Power}

We fix the block partition of Theorem~\ref{thm:real} or~\ref{thm:complex}; in
the complex case we work with the real model, in which every complex block
becomes a block made of the pairs of its rows. For block $k$ let $E_k$ be its
row space, $C_k$ its capacity, $s_k$ its largest singular value, $G_k$ its
group ($\{1,-1\}$ in the real case, $\{1,J,-1,-J\}$ in the complex case),
$n_G=|G_k|\in\{2,4\}$, and $\iota_k$ the rate of an orbit input of block $k$.
Proposition~\ref{prop:lowreal} or~\ref{prop:lowcomplex} applies to each
block as a channel of its own: there is $a_k>0$ such that for
$0<p\le a_k^2$ every capacity-achieving input of block $k$ at power $p$ is
supported on one orbit of $G_k$, on the sphere of radius $\sqrt p$ in $E_k$.
Let $s_{\max}=\max_ks_k$ and $T=\{k:s_k=s_{\max}\}$.

\begin{lemma}[Low power]\label{lem:lowpower}
\begin{enumerate}
\item[\textup{(S1)}] $C_k(p)\le s_k^2p/\pi$, with strict inequality for
$p>0$, and $C_k(p)\ge s_k^2p/\pi-Mp^2$ for $0\le p\le1$.
\item[\textup{(S2)}] $C_k$ is strictly concave on $[0,a_k^2]$.
\item[\textup{(S3)}] There is $P_0\in(0,\min_ka_k^2]$ such that for
$0<P\le P_0$ the maximum of $\sum_kC_k(p_k)$ over
$\{p_k\ge0,\ \sum_kp_k=P\}$ is attained at exactly one point $p^*(P)$, and
$p^*_k(P)>0$ exactly for $k\in T$.
\end{enumerate}
\end{lemma}

\begin{IEEEproof}
(S1) The upper bound is~\eqref{eq:lowsnr}; it is strict because equality
would force $HX=0$ almost surely, hence rate zero. The lower bound is (O1)
for the orbit of $\sqrt p$ times a unit top singular vector of the block.

(S2) $C_k$ is concave. If it were affine on $[p_1,p_2]\subseteq[0,a_k^2]$
with $p_1<p_2$, then by Lemma~\ref{lem:basic}(iv) a mixture of optimal inputs
at $p_1$ and $p_2$ would be optimal at an intermediate power $p$. But its
support meets two different spheres, so it is not contained in one orbit of
radius $\sqrt p$.

(S3) Let $p$ be a maximizer. \emph{First exchange.} Suppose $p_k>0$ for some
$k\notin T$, and move $\epsilon$ from block $k$ to a block $l\in T$. By
concavity and (S1) the gain is at least
\[
  \epsilon\,\frac{C_l(2P)-C_l(P)}{P}\ge\epsilon\Bigl(\frac{s_{\max}^2}{\pi}-4MP\Bigr),
\]
and the loss is at most $\epsilon s_k^2/\pi$: a net gain for small $P$.
\emph{Second exchange.} Suppose $p_k=0$ for some $k\in T$; take $l$ with
$p_l>0$ and move $\epsilon$ from $l$ to $k$. The gain is at least
$\epsilon s_{\max}^2/\pi-M\epsilon^2$, and by concavity the loss is at most
$\epsilon\,C_l(p_l-\epsilon)/(p_l-\epsilon)$. Since
$C_l(p)/p<s_{\max}^2/\pi$ by (S1), this is a net gain for small $\epsilon$.
Note that the second exchange uses no smallness of $P$. Uniqueness of the
maximizer follows from (S2).
\end{IEEEproof}

\subsection{Proof of Theorems~\ref{thm:real} and~\ref{thm:complex}}

In the complex case $H$ denotes the real model, and $HH^{\T}=gI$ for the real
model is equivalent to $H_{\mathrm c}H_{\mathrm c}^{*}=g'I$ for the complex
matrix. If $HH^{\T}=gI$, the capacity is real-analytic by
Proposition~\ref{prop:closedform}. For the converse, assume that $C$ is
real-analytic on $(0,\infty)$ and that $HH^{\T}\neq gI$ for every $g$. We
derive a contradiction.

\emph{The family.} Let $\Omega=\prod_{k\in T}(E_k\setminus\{0\})$ and
$G=\prod_{k\in T}G_k$, acting componentwise. No $g\neq1$ in $G$ has a fixed
point in $\Omega$, because $-1$ and $\pm J$ fix no non-zero vector. For
$x=(x_k)_{k\in T}\in\Omega$ let $\mu_x$ be the law of $\sum_{k\in T}X_k$,
where the $X_k$ are independent and $X_k$ is uniform on the orbit
$G_kx_k$. Its power is $\pw(x)=\sum_k\norm{x_k}^2$, and since the blocks are
orthogonal its rate is
\[
  R(x)=\sum_{k\in T}\iota_k(x_k)\le|T|\ln n_G .
\]
The function $\Delta(x)=C(\pw(x))-R(x)\ge0$ is $G$-invariant, and it is
real-analytic on $\Omega$ because $C$ is assumed analytic. Let
$S=\{\Delta=0\}$ and $S_P=S\cap\{\pw=P\}$. For $x\in S_P$, by
Lemma~\ref{lem:blocks},
\begin{equation}\label{eq:sandwich}
  C(P)=\sum_{k\in T}\iota_k(x_k)\le\sum_{k\in T}C_k(\norm{x_k}^2)\le C(P).
\end{equation}
So the vector $p$ with $p_k=\norm{x_k}^2$ for $k\in T$ and $p_k=0$ otherwise
maximizes $\sum_kC_k$ over the simplex $\{\sum_kp_k=P\}$, and each
$\mu_{x_k}$ achieves the capacity of block $k$ at power $p_k$.

\emph{Hypothesis} (a) \emph{of Theorem~\ref{thm:continuation}.} Let
$0<P\le P_0$ with $P_0$ from (S3). By (S3) and Lemma~\ref{lem:blocks} the
product of capacity-achieving orbit inputs of the blocks $k\in T$ at powers
$p^*_k(P)$ achieves $C(P)$, so $S_P$ is not empty. Conversely, if
$x\in S_P$, then~\eqref{eq:sandwich} and (S3) give
$\norm{x_k}^2=p^*_k(P)\le a_k^2$, and by
Proposition~\ref{prop:lowreal} or~\ref{prop:lowcomplex} the orbit $G_kx_k$ is
the unique orbit that carries the capacity-achieving inputs of block $k$ at
that power. So $S_P$ is exactly one orbit of $G$.

\emph{Hypothesis} (b). Let $x^{(j)}\in S$ with
$\pw(x^{(j)})\in[P_1,P_2]$ converge to some $x\in\prod_{k\in T}E_k$. The
functions $R$ and $C\circ\pw$ extend continuously to the limit, so
\eqref{eq:sandwich} holds for $x$ with $P=\pw(x)\ge P_1>0$. If some
$x_k=0$, then $p=(\norm{x_l}^2)$ is a maximizer with $p_k=0$ for a block
$k\in T$, which the second exchange in the proof of (S3) excludes. So
$x\in\Omega$, and $S\cap\{P_1\le\pw\le P_2\}$ is compact.

\emph{Conclusion.} By Theorem~\ref{thm:continuation} and
Remark~\ref{rem:quotient}, $S_P$ is non-empty for every $P>0$. Hence
$C(P)\le|T|\ln n_G$ for all $P$. On the other hand, by
Lemma~\ref{lem:blocks}, $\sup C\ge\sum_k\sup C_k$, the sum being over all
blocks, and by Lemma~\ref{lem:highpower} $\sup C_k\ge\ln n_G$, with strict
inequality when block $k$ has at least two (real, respectively complex)
rows. So $\sup C>|T|\ln n_G$ unless every block is a single row and every
block belongs to $T$, that is, unless the rows are orthogonal with equal
norms: $HH^{\T}=gI$. This contradiction proves both theorems. \hfill\IEEEQED

\subsection{Proof of Theorem~\ref{thm:planar}}

Assume that $C$ is real-analytic on $(0,\infty)$. Take
$\Omega=E\setminus\{0\}$, $G$ the rotation group of order $N$, which acts
without fixed points, $\pw(x)=\norm x^2$ and
$\Delta(x)=C(\norm x^2)-\iota(x)\ge0$. Hypothesis (a) of
Theorem~\ref{thm:continuation} is Proposition~\ref{prop:lowplanar}: for
$0<a\le a_1$ the orbit input $\mu_x$ with $\norm x=a$ achieves capacity
exactly when $x\in Gx_a$. Hypothesis (b) holds because a closed shell
$\{P_1\le\norm x^2\le P_2\}$ is compact. So for every $P>0$ some orbit input
achieves capacity, and $C\le\ln N$ everywhere.

On the other hand, $G$ permutes the lines spanned by the rows. The rotation
by $\pi$ fixes every line and no other non-trivial element of $G$ fixes a
line, so the orbit of a line has $N/2$ elements. Hence the rows lie on
$L\ge N/2\ge3$ distinct lines, and by
Lemma~\ref{lem:highpower}(c), $\sup C>\ln(2L)\ge\ln N$. Contradiction.
\hfill\IEEEQED

\subsection{Proofs of the Corollaries}

\emph{Corollary~\ref{cor:realtype}.} Since $e^{\jj\theta}$ is a scalar,
$H_{\mathrm c}x=H_{\mathrm r}x'$ with $x'=e^{\jj\theta}Dx$, and
$x\mapsto x'$ preserves the power. With $H_{\mathrm r}$ real, the real part
of the received signal depends only on $\Re x'$ and the imaginary part only
on $\Im x'$, and the two noise parts are independent with variance $s^2/2$.
So the real model is the direct sum of two copies of
$\sqrt{2/s^2}\,H_{\mathrm r}$, and by Lemma~\ref{lem:blocks} and concavity
the capacity is $\max_{P_1+P_2=P}[C_{\mathrm r}(P_1)+C_{\mathrm r}(P_2)]
=2C_{\mathrm r}(P/2)$. This function is analytic exactly when $C_{\mathrm r}$
is.

\emph{Corollary~\ref{cor:norule}} is immediate from the theorems.

\subsection{Proof of Proposition~\ref{prop:measure}}

We use that a subset of $\R^d$ contained in the zero set of a non-zero
polynomial has Lebesgue measure zero.

\emph{Repeated largest singular value.} Let $k=\min(m,n)$ and let
$\mathcal G$ be the smaller Gram matrix of $H$, of size $k\times k$
($H^{\T}H$ or $HH^{\T}$; $H^{*}H$ or $HH^{*}$ in the complex case). The
singular values of $H$ are the square roots of the eigenvalues of
$\mathcal G$. If $k=1$ there is nothing to prove. For $k\ge2$ the
discriminant of the characteristic polynomial of $\mathcal G$ is a
polynomial in the real coordinates of $H$. It vanishes whenever the largest
singular value is repeated, and it does not vanish for a matrix with $k$
different singular values.

\emph{Simple largest singular value with $\sum_ku_k^4=0$.} Let
$H\in\CC^{m\times n}$ with $n\le m$; for $n>m$ replace $H^{*}H$ by $HH^{*}$
below and omit the outer factors $H$ and $H^{*}$. For real $\lambda$ put
\begin{align*}
  N(\lambda)&=H\,\adj\bigl(\lambda I_n-H^{*}H\bigr)\,H^{*}\in\CC^{m\times m},\\
  \mathcal T(\lambda)&=\sum_{k,l=1}^{m}N(\lambda)_{kl}^{4}.
\end{align*}
$N(\lambda)$ is Hermitian, so $\mathcal T(\lambda)$ is real. Let
$\lambda_1\ge\dots\ge\lambda_n$ be the eigenvalues of $H^{*}H$. If
$\lambda_1=s_1^2$ is simple, with unit eigenvector $v$, then
$\adj(\lambda_1I_n-H^{*}H)=c\,vv^{*}$ with
$c=\prod_{j\ge2}(\lambda_1-\lambda_j)\neq0$, and $Hv=s_1u$. Hence
\[
  N(\lambda_1)=c\lambda_1\,uu^{*},\qquad
  \mathcal T(\lambda_1)=(c\lambda_1)^4\Bigl|\sum_ku_k^4\Bigr|^2 .
\]
So $\mathcal T(\lambda_1)=0$ whenever $\sum_ku_k^4=0$. Now let
$\mathcal P(H)=\prod_{i=1}^{n}\mathcal T(\lambda_i)$. It is a symmetric
polynomial in the eigenvalues of $H^{*}H$ whose coefficients are polynomials
in the entries of $H$ and $\overline H$; so it is a polynomial in the real
and imaginary parts of the entries of $H$, and it is real-valued. It
vanishes on the set in question. It is not the zero polynomial: for the
matrix with $H_{ii}=i$, $1\le i\le n$, and zeros elsewhere, the eigenvalues
are $i^2$, each $u$ is a coordinate vector, and every factor
$\mathcal T(\lambda_i)$ is positive.

\emph{Consequence.} Almost every real $H$ with $m\ge2$ rows has no zero row
and a simple largest singular value. Theorem~\ref{thm:real} with a single
block then says that $C(H,\cdot)$ is analytic only if $HH^{\T}=gI_m$, which
is impossible because it would make the largest singular value repeated.
The complex case is the same with Theorem~\ref{thm:complex}.
\hfill\IEEEQED

%% file: sec07_exceptional.tex
\section{The Exceptional Set: Single Channels and a Structural Theorem}\label{sec:exceptional}

From here on $H$ is a channel of the exceptional set of
Section~\ref{sec:model}, or any channel; nothing in this section uses a
hypothesis on the singular values. We first give a criterion that can be
checked for one channel at a time and apply it to three channels. Then we
describe what an analytic capacity would force, locally
(Proposition~\ref{prop:exchange}) and globally
(Theorem~\ref{thm:shrink}).

\subsection{A Criterion for One Channel}

\begin{theorem}[Criterion]\label{thm:criterion}
Let $\mathcal J$ be an open interval of powers and $\mu(P)$, $P\in\mathcal J$,
a family of inputs with a fixed number of mass points, whose positions and
weights are real-analytic in $P$, with positive weights and power $P$. If
$\mu(P)$ achieves capacity for all $P$ in some open subinterval of
$\mathcal J$, but not for some $P_1\in\mathcal J$, then $C(H,\cdot)$ is not
real-analytic on $\mathcal J$.
\end{theorem}

\begin{IEEEproof}
$I(\mu(P))$ is real-analytic on $\mathcal J$, because the positions and
weights are analytic and all output probabilities are positive. If $C$ were
real-analytic on $\mathcal J$, then $C(P)-I(\mu(P))$ would be analytic on
$\mathcal J$ and zero on a subinterval, hence zero on $\mathcal J$. This
contradicts $I(\mu(P_1))<C(P_1)$.
\end{IEEEproof}

\emph{How the hypotheses are verified.} Take a family made of $n$ symmetric
groups of mass points, pairs $\pm x_j$ in the real case or quadruples
$\{x_j,\jj x_j,-x_j,-\jj x_j\}$ for a complex single-input channel, with
weights $w_j$, and the Lagrangian
\[
  \mathcal L(x,w,\lambda;P)=I-\lambda(\text{power}-P).
\]
With $g(y)=D(W_y\Vert Q)-\lambda\norm y^2$ the optimality function of the
input,
\begin{align*}
  \nabla_{x_j}\mathcal L&=w_j\nabla g(x_j),\qquad
  \partial_{w_j}\mathcal L=g(x_j)-g(x_1),\\
  \partial_\lambda\mathcal L&=P-\text{power}.
\end{align*}
(The weights are subject to $\sum_jw_j=1$, so only differences of the
$g(x_j)$ enter.) Thus $\nabla\mathcal L=0$ says that every mass point is a
critical point of $g$, all at the same level $c$, and that the power is $P$.
The verification has three parts.

(V1) \emph{Optimality near $P_0$.} For all $P$ in a short interval
$[P_0,P_0+d]$: a Krawczyk test~\cite{krawczyk1969,moore1977} shows that
$\nabla\mathcal L=0$ has exactly one solution $\theta(P)$ in a small box,
which gives enclosures of $Q$, $\lambda$ and $c$; outside small squares
$\mathcal N_j$ around the mass points, $g<c$ (branch and bound with a
second-order Taylor bound; far away
$g\le\max_y\ln(1/Q(y))-\lambda\norm x^2<c$); on each $\mathcal N_j$ the
Hessian of $g$ is negative definite, so $g\le c$ on $\mathcal N_j$ because
$\nabla g(x_j)=0$ and $g(x_j)=c$. By Lemma~\ref{lem:duality}(ii),
$\theta(P)$ achieves capacity for these $P$.

(V2) \emph{Analytic continuation to $P_1$.} The interval $[P_0,P_1]$ is cut
into short intervals. On each one a Krawczyk test shows that, for every $P$
in it, $\nabla\mathcal L=0$ has exactly one solution in a box $\mathcal B_k$
and the Hessian of $\mathcal L$ is non-singular on $\mathcal B_k$.
Consecutive boxes are tied together by a small verified box at the common
endpoint, contained in both. By the analytic implicit function theorem the
solutions form one analytic family $\theta(P)$ on a neighbourhood of
$[P_0,P_1]$, equal to the family of (V1) near $P_0$. The boxes also show
that the weights stay in $(0,1)$ and that the mass points stay distinct and
non-zero.

(V3) \emph{Not optimal at $P_1$.} An upper bound for the rate of
$\theta(P_1)$ is smaller than a lower bound for the rate of an explicit
input of power at most $P_1$.

\subsection{Three Channels of the Exceptional Set}

\begin{theorem}[Computer-assisted]\label{thm:three}
$C(H,\cdot)$ is not real-analytic for each of the following channels:
\begin{enumerate}
\item[\textup{(A)}] real, three rows in the plane at angles $0^\circ$,
$50^\circ$, $110^\circ$ with squared norms
$\sin120^\circ/\sin80^\circ$, $\sin40^\circ/\sin80^\circ$, $1$;
\item[\textup{(B)}] $H=\frac1{11}\begin{bmatrix}2&-6\\-9&-6\\-6&7\end{bmatrix}$;
\item[\textup{(C)}] complex, single input, three receive antennas, noise
$\mathcal{CN}(0,1)$, $h=(1,\,0.9e^{\jj50^\circ},\,c_3)^{\T}$, where $c_3$ is
the principal fourth root of $-(1+h_2^4)$.
\end{enumerate}
More precisely, $C$ is not real-analytic on any open interval that contains
$[1.5,6]$ for \textup{(A)}, $[4,12]$ for \textup{(B)}, and $[1.38,1.5]$ for
\textup{(C)}.
\end{theorem}

None of the three is covered by Theorems~\ref{thm:real}--\ref{thm:planar} or
Corollary~\ref{cor:realtype}. For (A) and (B), $H^{\T}H$ is a multiple of
the identity, so the largest singular value is repeated; no two rows are
orthogonal, so the channel does not split into blocks; and the three rows
have different norms, so no rotation other than $\pm1$ permutes them up to
sign. For (C), $\sum_kh_k^4=0$ by construction; the three antennas have
different gains ($1$, $0.9$, $0.816$), so only the rotations by multiples of
$90^\circ$ permute the rows of the real model; the $h_k$ have no common
phase, so the channel is not of real type; and the real model does not
split and has a repeated largest singular value.

\begin{IEEEproof}
The hypotheses of Theorem~\ref{thm:criterion} are verified in the form
(V1)--(V3) by interval arithmetic with outward rounding; the programs are
described in Section~\ref{sec:computer}. Table~\ref{tab:three} lists the
verified numbers. In each case the family $\theta(P)$ consists of two
symmetric groups with a free weight, it is optimal on $[P_0,P_0+d]$ (with
$d=10^{-5}$ for (A) and (B), and $d=10^{-8}$ for (C)), it continues
analytically to a neighbourhood of $[P_0,P_1]$, and at $P_1$ its rate is
strictly below the rate of the competitor.
\end{IEEEproof}

\begin{table}[t]
\caption{Verified numbers for Theorem~\ref{thm:three} (rates in bits)}\label{tab:three}
\centering
\setlength{\tabcolsep}{4pt}
\begin{tabular}{@{}lccc@{}}
\toprule
 & (A) & (B) & (C)\\
\midrule
groups of $\theta(P)$ & 2 pairs & 2 pairs & 2 quadruples\\
$P_0$, $P_1$ & $1.5$, $6$ & $4$, $12$ & $1.38$, $1.5$\\
(V1) half-width of $\mathcal N_j$ & $0.06$ & $0.15$ & $0.01$\\
(V1) boxes & $1156$ & $956$ & $4991$\\
(V2) Krawczyk steps & $2826$ & $3247$ & $3474$\\
(V2) weight of group 2, min & $0.42870$ & $0.51913$ & $0.50960$\\
(V2) weight of group 2, max & $0.44665$ & $0.53193$ & $0.51175$\\
(V2) min.\ sing.\ value & $0.067$ & $0.055$ & $0.015$\\
(V3) rate of $\theta(P_1)\le$ & $1.52870204$ & $1.84000821$ & $1.52144564$\\
(V3) competitor $\ge$ & $1.53131726$ & $1.84024008$ & $1.52157165$\\
gap $\ge$ & $2.6\times10^{-3}$ & $2.3\times10^{-4}$ & $1.2\times10^{-4}$\\
\bottomrule
\end{tabular}
\end{table}

What happens between $P_0$ and $P_1$, according to a floating-point solver
with a posteriori bounds: in (A) one of the two pairs splits in two; in (B) a
third pair appears; in (C) a zero symbol appears near $P=1.43$. The
competitors of (V3) are, accordingly, three pairs for (A) and (B) and two
quadruples with a zero symbol for (C). Every check in (V1)--(V3) is a strict
inequality between quantities that depend continuously on $H$, so each
statement also holds for all channels close enough to the given one.

\subsection{What an Analytic Capacity Would Force Locally}

Let $\mu_1=\sum_iw_i\delta_{z_i}$ have power $P_1$ and satisfy the
conditions of Lemma~\ref{lem:duality}(ii) with some $\lambda_1>0$ and level
$c_1$: its optimality function
$g(x)=D(W_x\Vert Q_{\mu_1})-\lambda_1\norm x^2$ is at most $c_1$, with
equality at the $z_i$. We call $\mu_1$ \emph{non-degenerate} if
\begin{enumerate}
\item[(r1)] all $w_i>0$;
\item[(r2)] the Hessian of $g$ on $E$ is negative definite at every $z_i$;
\item[(r3)] the laws $W_{z_i}$ are affinely independent;
\end{enumerate}
and \emph{regular} if in addition
\begin{enumerate}
\item[(r4)] $g<c_1$ on $E$ away from the $z_i$.
\end{enumerate}

\begin{lemma}[Nothing changes at a regular input]\label{lem:regular}
If $\mu_1$ is regular, there are real-analytic functions $z_i(P)$, $w_i(P)$,
$\lambda(P)$ near $P_1$, equal to the data of $\mu_1$ at $P_1$, such that
$\sum_iw_i(P)\delta_{z_i(P)}$ is the only capacity-achieving input at power
$P$, for all $P$ near $P_1$. In particular $C$ is real-analytic near $P_1$.
\end{lemma}

\begin{IEEEproof}
The unknowns are $(z,w,\lambda,c)$ and the equations are
\[
  \nabla g(z_i)=0,\quad g(z_i)=c,\quad \sum_iw_i=1,\quad\text{power}=P,
\]
where $g$ is the optimality function of the input $(z,w)$ with multiplier
$\lambda$. There are as many equations as unknowns. Let
$(\dot z,\dot w,\dot\lambda,\dot c)$ be in the kernel of the linearization at
$\mu_1$, and
$\dot Q=\sum_i[\dot w_iW_{z_i}+w_i\,\nabla W_{z_i}\cdot\dot z_i]$. The
linearized equations are
\begin{align}
  \operatorname{Hess}g(z_i)\dot z_i-\sum_y\nabla W_{z_i}(y)\frac{\dot Q(y)}{Q(y)}-2\dot\lambda z_i&=0,\label{eq:lin1}\\
  -\sum_yW_{z_i}(y)\frac{\dot Q(y)}{Q(y)}-\dot\lambda\norm{z_i}^2-\dot c&=0,\label{eq:lin2}
\end{align}
together with $\sum_i\dot w_i=0$ and
$\sum_i[\dot w_i\norm{z_i}^2+2w_iz_i\cdot\dot z_i]=0$. Take the scalar
product of~\eqref{eq:lin1} with $w_i\dot z_i$,
multiply~\eqref{eq:lin2} by $\dot w_i$, and add over $i$:
\[
  \sum_iw_i\,\dot z_i^{\T}\operatorname{Hess}g(z_i)\,\dot z_i=\sum_y\frac{\dot Q(y)^2}{Q(y)} .
\]
The left side is $\le0$ by (r1) and (r2), and the right side is $\ge0$. So
$\dot z=0$ and $\dot Q=0$; then $\dot w=0$ by (r3); then $\dot\lambda=0$
by~\eqref{eq:lin1} and $\dot c=0$ by~\eqref{eq:lin2}. By the analytic
implicit function theorem there is a unique analytic solution near $\mu_1$.
For $P$ near $P_1$ it still satisfies the conditions of
Lemma~\ref{lem:duality}(ii): $g<c$ persists on the compact set where it
held with a margin, far away $g\le\max_y\ln(1/Q(y))-\lambda\norm x^2$, and
near each $z_i$ the function $g$ stays strictly concave with a critical
point at $z_i(P)$. By Lemma~\ref{lem:duality}(ii) every capacity-achieving
input at power $P$ is supported on the $z_i(P)$; it has the same output law,
so its weights are the $w_i(P)$ by (r3).
\end{IEEEproof}

\begin{proposition}[Exact exchange]\label{prop:exchange}
Suppose that $C(H,\cdot)$ is real-analytic near $P_1$ and that $\mu_1$ is a
non-degenerate capacity-achieving input at $P_1$. Let $\mathcal U$ be a
neighbourhood of its mass points whose closure contains no other maximizer
of $g$. If capacity is achieved by inputs supported in $\mathcal U$ for all
$P$ just below $P_1$, then the same holds for all $P$ just above $P_1$, and
conversely.
\end{proposition}

\begin{IEEEproof}
Consider the same channel with inputs restricted to the closure of
$\mathcal U$, and let $C_{\mathcal U}\le C$ be its capacity.
Lemma~\ref{lem:duality}(ii) holds for any input alphabet, so the proof of
Lemma~\ref{lem:regular} applies to the restricted problem, for which $\mu_1$
is regular: for $P$ near $P_1$, $C_{\mathcal U}(P)$ is the rate of the
analytic family through $\mu_1$, and it is analytic. Suppose that capacity is
achieved inside $\mathcal U$ for all $P$ on one side of $P_1$. Then
$C=C_{\mathcal U}$ on that side. As $C$ is analytic near $P_1$, the function
$C-C_{\mathcal U}$ is analytic and vanishes on a one-sided interval, hence
identically. So on the other side the family through $\mu_1$, which is
supported in $\mathcal U$, achieves capacity as well.
\end{IEEEproof}

In words: if the capacity is analytic and the support of the optimal input
changes at a non-degenerate input $\mu_1$, then a mass point cannot be born
alone and cannot die alone. On both sides of $P_1$ there must be mass away
from $\mu_1$: some point disappears as $P$ increases to $P_1$, and another
one appears as $P$ leaves $P_1$, at exactly the same power. We call this an
\emph{exact exchange}. The only other possibility is a degenerate $\mu_1$,
for instance a mass point that splits, as in channel (A).
Section~\ref{sec:open} explains why exact exchanges cannot be excluded by
convexity and duality alone.

\subsection{An Analytic Capacity Forces the Constellation to Shrink}

\begin{lemma}[Multipliers and bounded supports]\label{lem:multiplier}
Let $P>0$, let $\mu$ achieve capacity at power $P$ with output law $Q$, and
let $\lambda\ge0$ be as in Lemma~\ref{lem:duality}(iii).
\begin{enumerate}
\item[\textup{(i)}] $C(P)-\lambda P\ge0$, and if $\lambda>0$ every mass point
$x$ of $\mu$ satisfies $\lambda\norm x^2\le\max_y\ln(1/Q(y))$.
\item[\textup{(ii)}] The capacity-achieving output law $Q_P$ depends
continuously on $P$.
\item[\textup{(iii)}] If $C$ is real-analytic on $(0,\infty)$ and
$0<P_a<P_b$, then all capacity-achieving inputs with power in $[P_a,P_b]$
have their mass points in one ball.
\end{enumerate}
\end{lemma}

\begin{IEEEproof}
(i) Let $p\to0$ in $C(p)\le C(P)+\lambda(p-P)$. At a mass point,
by Lemma~\ref{lem:duality}(iii),
$\lambda\norm x^2=D(W_x\Vert Q)-(C(P)-\lambda P)\le D(W_x\Vert Q)\le\max_y\ln(1/Q(y))$.

(ii) Let $\mu'$ achieve capacity at $P'$, with output law $Q'$. Integrating
the inequality of Lemma~\ref{lem:duality}(iii) against $\mu'$ and
using~\eqref{eq:golden},
\[
  C(P')+D(Q'\Vert Q)=\int D(W_x\Vert Q)\,d\mu'\le C(P)+\lambda(P'-P).
\]
So $D(Q'\Vert Q)\le C(P)-C(P')+\lambda(P'-P)$, which tends to $0$ as
$P'\to P$.

(iii) By Lemma~\ref{lem:basic}(v), $C'>0$. Use (i) with
$\lambda=C'(P)\ge C'(P_b)>0$, and note that $\min_yQ_P(y)$ is positive and
continuous on $[P_a,P_b]$ by (ii).
\end{IEEEproof}

\emph{Shapes.} A \emph{symmetric} input consists of $N$ pairs $\pm x_j$,
with weight $w_j/2$ on each of the two points, and possibly a mass $w_0$ at
$0$. Its \emph{shape} is $(N,z)$, with $z=1$ or $0$ according to whether $0$
carries mass; it has $n=2N+z$ mass points. A \emph{degeneration} of a shape
is a limit of inputs of that shape, with mass points in a bounded set, that
no longer has that shape: a weight has gone to zero, or two pairs have
merged, or a pair has shrunk to the origin. A degeneration has fewer than
$n$ mass points.

\begin{theorem}[The constellation must shrink]\label{thm:shrink}
Suppose that $C(H,\cdot)$ is real-analytic on $(0,\infty)$. Let $(N,z)$ be a
shape with $n=2N+z$ mass points and $\ln n<\sup_PC(H,P)$. Suppose that for
every power $P$ in some interval $[P_0,P_0+\epsilon)$ exactly one input of
shape $(N,z)$ achieves capacity. Then there are a power $P_1>P_0$ and a
capacity-achieving input at power $P_1$ that is a degeneration of the shape
$(N,z)$ and a limit of capacity-achieving inputs of that shape.
\end{theorem}

Nothing is assumed about second derivatives, about other maximum points of
the optimality function, about how new mass points are born, or about the
dimension of the set of optimal inputs.

\begin{IEEEproof}
Replace $P_0$ by a point of $(P_0,P_0+\epsilon)$. The hypothesis still
holds, and it is now enough to find $P_1\ge P_0$.

\emph{Parameter space.} Let $\Omega$ be the set of
$(x_1,\dots,x_N;w)$ with every $x_j\in E\setminus\{0\}$, $x_j\neq\pm x_k$
for $j\neq k$, and all weights positive ($w_1,\dots,w_N$, and $w_0$ if
$z=1$) with sum $1$. The finite group generated by the sign changes of the
individual $x_j$ and by the permutations of the indices acts on $\Omega$
without fixed points, and two points of $\Omega$ give the same input exactly
when they lie in one orbit. Let $M$ be the quotient. It is a real-analytic
manifold with a countable basis (Remark~\ref{rem:quotient}); its points are
the inputs of shape $(N,z)$. The power $\pw$ and the rate $I$ are
real-analytic on $M$, because all output probabilities are positive.

\emph{The zero set.} $\Delta=C(\pw)-I$ is real-analytic on $M$ because $C$
is, and $\Delta\ge0$. Its zero set $Z$ is the set of capacity-achieving
inputs of shape $(N,z)$. Choose $R$ with $C(R)>\ln n$. An input with $n$
mass points has rate at most $\ln n$, so $Z\subseteq\{\pw<R\}$. Let
$Z_0=Z\cap\{\pw\ge P_0\}$.

\emph{Limits.} Let $(\theta_k)$ be a sequence in $Z_0$. By
Lemma~\ref{lem:multiplier}(iii) all mass points of all $\theta_k$ lie in
one ball. Choose representatives in $\Omega$ and pass to a subsequence
along which positions and weights converge. The limit is an input $\mu_1$
whose power $P_1\in[P_0,R]$ is the limit of the powers and whose rate is
$\lim C(\pw(\theta_k))=C(P_1)$: it achieves capacity. If the limit of the
parameters lies in $\Omega$, then $\mu_1\in Z_0$. Otherwise some weight
tends to $0$, or some $x_j$ tends to $0$, or $x_j\mp x_k$ tends to $0$ for
some $j\neq k$; then $\mu_1$ is a degeneration of the shape, and the
theorem is proved.

\emph{Contradiction.} Suppose therefore that the second case never occurs.
Then $Z_0$ is compact. For $P\in[P_0,P_0+\epsilon')$, with $\epsilon'>0$
the length of the remaining interval of uniqueness, let $\mu_P$ be the only
point of $Z$ with power $P$. The map $P\mapsto\mu_P$ is continuous: if
$P_k\to P$, every limit point of $\mu_{P_k}$ in the compact set $Z_0$ is a
point of $Z$ with power $P$, hence equals $\mu_P$. Its inverse is $\pw$. So
the part of $Z_0$ with $\pw<P_0+\epsilon'$ is an arc starting at
$p_0=\mu_{P_0}$, and $p_0$ is the only point of $Z$ with $\pw=P_0$. By
Lemma~\ref{lem:parity}, with $f=\pw$ and $a=P_0$, the connected component of
$p_0$ in $Z_0$ is not compact. But it is a closed subset of the compact set
$Z_0$. This contradiction proves the theorem.
\end{IEEEproof}

\begin{remark}\label{rem:shrink}
(a) The proof uses the analyticity of $C$ only on an open interval
$\mathcal J\supseteq[P_0,\infty)$. Indeed $\Delta$ is then analytic on the
open subset $\{\pw\in\mathcal J\}$ of $M$, which contains $Z_0$; and
$C'>0$ on $\mathcal J$, because otherwise $C$ would be constant on
$\mathcal J$, so that $C(P_0)=\sup C>\ln n$, while the capacity-achieving
input of shape $(N,z)$ at $P_0$ has rate at most $\ln n$.

(b) The same proof works without symmetry, on the manifold of all inputs
with exactly $n$ mass points: if $C$ is analytic, $\ln n<\sup C$, and for
every power in $[P_0,P_0+\epsilon)$ exactly one input with $n$ mass points
achieves capacity, then at some higher power capacity is achieved by an
input with fewer than $n$ mass points.

(c) The theorem does not exclude that the smaller constellation occurs at
one isolated power. That is the exact exchange of
Proposition~\ref{prop:exchange}.
\end{remark}

\begin{corollary}\label{cor:consequences}
Suppose that for every power in some interval $[P_0,P_0+\epsilon)$ exactly
one input of shape $(N,z)$ achieves capacity, and that
$\ln(2N+z)<\sup C$. The first condition holds in particular if some
capacity-achieving input is regular and has that shape.
\begin{enumerate}
\item[\textup{(i)}] \emph{Criterion.} If no degeneration of the shape
achieves capacity at any power above $P_0$, then $C(H,\cdot)$ is not
real-analytic on $(0,\infty)$.
\item[\textup{(ii)}] \emph{Smallest constellation.} If $n=2N+z$ is the
smallest number of mass points of a capacity-achieving input of $H$ over
all $P>0$, then $C(H,\cdot)$ is not real-analytic.
\item[\textup{(iii)}] \emph{Two pairs.} Let $H$ be real with
$\sup C>\ln4$ and $(N,z)=(2,0)$. If $C(H,\cdot)$ is real-analytic, then at
some power above $P_0$ capacity is achieved by an input carried by one line
through the origin: a single pair, or a single pair and the zero symbol.
\item[\textup{(iv)}] \emph{One pair.} If $(N,z)=(1,0)$ and $\sup C>\ln2$,
then $C(H,\cdot)$ is not real-analytic.
\end{enumerate}
\end{corollary}

\begin{IEEEproof}
A regular input is the only capacity-achieving input at its power, hence
symmetric, and by Lemma~\ref{lem:regular} the hypothesis holds for its
shape. (i) and (ii) are immediate from Theorem~\ref{thm:shrink}. (iii) A
degeneration of two pairs with positive power is a single pair (a weight
went to zero, or the two pairs merged), or a single pair together with a
mass at $0$ (one pair shrank to the origin). (iv) A degeneration of a single
pair is the unit mass at $0$, which has power $0$; but $P_1>P_0>0$.
\end{IEEEproof}

\emph{Example: channels} (A) \emph{and} (B). The two-pair inputs proved
optimal in step (V1) of Theorem~\ref{thm:three} are regular. Indeed (r1),
(r2) and (r4) are what (V1) verifies. For (r3), suppose
$c_1W_{x_1}+c_2W_{-x_1}+c_3W_{x_2}+c_4W_{-x_2}=0$ with $\sum_ic_i=0$.
Comparing the means of the $y_i$ and of the products $y_iy_j$ gives
$(c_1-c_2)t(x_1)+(c_3-c_4)t(x_2)=0$ and
$(c_1+c_2)[t_it_j(x_1)-t_it_j(x_2)]=0$. The sign patterns of $Hx_1$ and
$Hx_2$ are $(-,-,+)$ and $(+,+,+)$ for (A), and $(-,-,+)$ and $(-,+,+)$ for
(B); they were certified from the verified enclosures of the mass points.
They are neither equal nor opposite, so $t(x_1)$ and $t(x_2)$ are linearly
independent and some product $t_it_j$ differs in sign; hence all $c_i=0$.
Also $\sup C>\ln6$ by Lemma~\ref{lem:highpower}(c). So
Corollary~\ref{cor:consequences}(iii) applies: if $C$ were analytic for (A)
or (B), then at some power above $P_0$ an input carried by one line would
achieve capacity. Theorem~\ref{thm:three} already shows that $C$ is not
analytic for these two channels. The point of the corollary is that the same
conclusion holds for every channel with a regular two-pair input, and that
the hypothetical event is a concrete one. The next section excludes it for
channels with three rows.

%% file: sec08_line.tex
\section{One-Line Inputs: Channels With Three and Four Rows}\label{sec:line}

By Corollary~\ref{cor:consequences}(iii), for a real channel whose optimum is
a unique two-pair input on some interval of powers, an analytic capacity
requires that at some higher power an input carried by \emph{one line}
through the origin achieves capacity: a single pair, or a single pair and
the zero symbol. This section excludes both events for real channels with
three rows and a repeated largest singular value, and the single pair for
four rows.

Throughout this section, for $u\in\R^m$, $\mathsf W_u$ is the law of $m$
independent bits with $\Pr(y_i=1)=\Phi(u_i)$; so the law of the output
given the input $x$ is $W_x=\mathsf W_{Hx}$. Further
$\Pi_v=\tfrac12(\mathsf W_v+\mathsf W_{-v})$ is the output law of the pair of
points $x$ with $Hx=\pm v$, and $U=\mathsf W_0$. Let $V$ be the space spanned
by the right singular vectors of $H$ for its largest singular value $s_1$,
and $d=\dim V$. $H$ maps $V$ onto a $d$-dimensional subspace $HV$ of
$\R^m$, and $\norm{H\beta}=s_1\norm\beta$ for $\beta\in V$. Finally
\[
  L(u)=\ln\frac{\Phi(u)}{\Phibar(u)},
\]
an odd increasing function. (This $L$ is not the function
of~\eqref{eq:Ldef}, which is not used any more.)

\subsection{The Zero Symbol}

\begin{lemma}[Sign pattern]\label{lem:sign}
Let $\alpha\in\R^m$, let $\nu$ be a probability measure on $[0,\infty)$ that
is not the point mass at $0$, and
\[
  Q=\int\Pi_{r\alpha}\,d\nu(r),
\]
the output law of a symmetric input on the line through $\alpha$ in the
channel with $m$ independent bits. For $i\neq j$ put
$q_{ij}=\mathbb E[y_iy_j\ln Q(y)]$, the expectation being over uniform $y$.
Then $q_{ij}=0$ if $\alpha_i\alpha_j=0$, and $q_{ij}$ has the sign of
$\alpha_i\alpha_j$ otherwise. Moreover, if all $\alpha_i\ge0$, then for all
$i\neq j$ and every value of the other coordinates,
\begin{equation}\label{eq:supermod}
  Q(+,+)\,Q(-,-)\ge Q(+,-)\,Q(-,+),
\end{equation}
where $Q(e,e')$ denotes the value of $Q$ at $y_i=e$, $y_j=e'$.
\end{lemma}

\begin{IEEEproof}
If $\alpha_i=0$, then $Q$ does not depend on $y_i$, and $q_{ij}=0$. Changing
the signs of $y_i$ and of $\alpha_i$ together changes neither the hypothesis
nor the claim, so let all $\alpha_i\ge0$. For $y=\pm1$,
$\Phi(yu)=\sqrt{\Phi(u)\Phibar(u)}\,e^{yL(u)/2}$, hence
$\Pi_v(y)=c(v)\cosh\bigl(\tfrac12\sum_iy_iL(v_i)\bigr)$ with $c(v)>0$. So
\[
  Q(y)=\int A(r)\cosh\Bigl(\sum_ia_i(r)y_i\Bigr)d\nu(r),
\]
with $A(r)>0$ and $a_i(r)=\tfrac12L(r\alpha_i)\ge0$, non-decreasing in $r$.
Fix $i\neq j$ and the values of the other coordinates, and write
$a=a_i(r)$, $b=a_j(r)$, $c=\sum_{k\neq i,j}a_k(r)y_k$, with primes for the
same quantities at $r'$. Expanding the products of hyperbolic cosines and
symmetrizing in $(r,r')$,
\begin{multline*}
  Q(+,+)\,Q(-,-)-Q(+,-)\,Q(-,+)\\
  =\iint AA'\bigl[\cosh(c+c')\sinh(a-a')\sinh(b-b')\\
  +\cosh(c-c')\sinh(a+a')\sinh(b+b')\bigr]d\nu(r)\,d\nu(r').
\end{multline*}
Both terms of the integrand are non-negative, because $a$ and $b$ are
non-negative and non-decreasing in $r$; this is~\eqref{eq:supermod}. If
$\alpha_i\alpha_j>0$, the second term is positive for $r,r'>0$, a set of
positive measure. So
$\ln Q(+,+)+\ln Q(-,-)-\ln Q(+,-)-\ln Q(-,+)\ge0$, with strict inequality
if $\alpha_i\alpha_j>0$, and $q_{ij}$ is one quarter of the average of this
quantity over the other coordinates.
\end{IEEEproof}

\begin{lemma}[Curvature at the origin]\label{lem:hessorigin}
For every output law $Q>0$ the Hessian of $u\mapsto D(\mathsf W_u\Vert Q)$
at $u=0$ is $(2/\pi)(I-\widehat Q)$, where $\widehat Q$ is the symmetric
matrix with zero diagonal and entries
$q_{ij}=\mathbb E[y_iy_j\ln Q(y)]$ $($uniform $y)$.
\end{lemma}

\begin{IEEEproof}
$D(\mathsf W_u\Vert Q)=\sum_i[F(u_i^2)-\ln2]-\mathbb E_u[\ln Q]$, and
$\mathbb E_u[\ln Q]=\sum_Sc_S\prod_{i\in S}t(u_i)$ with $t(u)=2\Phi(u)-1$
and $c_S=\mathbb E[\ln Q(y)\,y_S]$. Now use $F(u^2)=u^2/\pi+O(u^4)$,
$t(0)=0$, $t'(0)=\sqrt{2/\pi}$ and $t''(0)=0$.
\end{IEEEproof}

\begin{proposition}[The zero symbol]\label{prop:zerosymbol}
Let $H$ be real with $m\ge3$ rows, and suppose that its largest singular
value has multiplicity at least $m-1$ $($for three rows: it is
repeated$)$. Then a capacity-achieving input carried by one line through the
origin never has a mass point at the origin.
\end{proposition}

\begin{IEEEproof}
Let $\mu$ achieve capacity at power $P>0$, be carried by the line through
the unit vector $e$, and have a mass point at $0$. Its mirror image under
$x\mapsto-x$ also achieves capacity, and so does the average of the two,
which is symmetric, lies on the same line, has a mass point at $0$, and has
the same output law $Q$ (Lemma~\ref{lem:basic}(iii)). Moreover $He\neq0$,
otherwise the rate would be $0$. So $Q$ is as in Lemma~\ref{lem:sign} with
$\alpha=He/\norm{He}$.

Let $\lambda$ be as in Lemma~\ref{lem:duality}(iii). Then
$\lambda<s_1^2/\pi$: indeed $\lambda P\le C(P)$ by
Lemma~\ref{lem:multiplier}(i), and $C(P)<s_1^2P/\pi$ by~\eqref{eq:lowsnr}.

By Lemma~\ref{lem:duality}(iii) the function
$g(x)=D(\mathsf W_{Hx}\Vert Q)-\lambda\norm x^2$ is maximal at the mass
point $0$, so its Hessian there is negative semidefinite. By
Lemma~\ref{lem:hessorigin}, for every unit vector $\beta\in V$, with
$b=H\beta/s_1$ a unit vector of $HV$,
\[
  \frac2\pi s_1^2\bigl(1-b^{\T}\widehat Qb\bigr)-2\lambda\le0,
  \quad\text{hence}\quad b^{\T}\widehat Qb\ge1-\frac{\pi\lambda}{s_1^2}>0 .
\]
So $\widehat Q$ is positive definite on $HV$, which has dimension
$d\ge m-1$. Then $\widehat Q$ has at least $m-1$ positive eigenvalues
$l_1\ge\dots\ge l_{m-1}>0$, and since its trace is $0$ the last eigenvalue
is $l_m=-(l_1+\dots+l_{m-1})<-l_1$; here $m-1\ge2$ is used. But by
Lemma~\ref{lem:sign}, after changing the signs of some coordinates,
$\widehat Q$ has non-negative entries, and for such a matrix no eigenvalue
exceeds the largest one in absolute value (Perron--Frobenius). This is a
contradiction.
\end{IEEEproof}

\begin{remark}
The argument stops at multiplicity $m-1$. For $m\ge4$ and $d=2$ it would need
$\widehat Q$ to have only one positive eigenvalue, and numerical search
finds counterexamples to that (Section~\ref{sec:tested}). So for four or
more rows and $d<m-1$ the zero symbol is not excluded here.
\end{remark}

\begin{corollary}[Three rows]\label{cor:threerows}
Let $H$ be real with three rows, no two of them parallel, and a repeated
largest singular value. Suppose that for every power in some interval
$[P_0,P_0+\epsilon)$ exactly one input consisting of two pairs achieves
capacity. If $C(H,\cdot)$ is real-analytic on $(0,\infty)$, then at some
power $P_1>P_0$ a single pair achieves capacity.
\end{corollary}

\begin{IEEEproof}
Three pairwise non-parallel rows give at least six sign patterns, so
$\sup C>\ln4$ by Lemma~\ref{lem:highpower}. By
Corollary~\ref{cor:consequences}(iii) some degeneration of the shape
$(2,0)$ achieves capacity at a power $P_1>P_0$: a single pair, or a single
pair together with a mass at $0$. The second is carried by one line and has
a mass point at the origin, which Proposition~\ref{prop:zerosymbol}
excludes ($m=3$, $d\ge2=m-1$).
\end{IEEEproof}

\subsection{Single Pairs: the Matrix $A(v)$}

For $v\in\R^m$, $v\neq0$, let $\mathbb E$ be the expectation over $y$ with
law $\mathsf W_v$, and put
\begin{align}\label{eq:Adef}
  L_i&=L(v_i),\qquad \mathsf s(y)=\ln\Bigl(1+\exp\Bigl(-\sum_iy_iL_i\Bigr)\Bigr),\notag\\
  \xi_i(y)&=\frac{y_i\varphi(v_i)}{\Phi(y_iv_i)},\qquad
  J_i=\frac{\varphi(v_i)^2}{\Phi(v_i)\Phibar(v_i)},\notag\\
  a_i&=-\mathbb E[\mathsf s\,\xi_i],\notag\\
  B_{ii}&=J_i-v_ia_i,\qquad B_{ij}=-\mathbb E[\mathsf s\,\xi_i\xi_j]\quad(i\neq j),\notag\\
  2\lambda_u&=\frac{v\cdot\mathbf a}{\norm v^2},\qquad A(v)=B-2\lambda_uI .
\end{align}
The vector $\mathbf a=(a_i)$ and the matrix $B$ are the gradient and the
Hessian at $u=v$ of
\[
  \psi(u)=D(\mathsf W_u\Vert\Pi_v).
\]
Indeed $\ln\Pi_v=\ln\mathsf W_v-\ln2+\mathsf s$, so
$\psi(u)=D(\mathsf W_u\Vert\mathsf W_v)+\ln2-\mathbb E_u[\mathsf s]$. The
first term has gradient $0$ and Hessian $\diag(J_i)$ at $u=v$; and for any
function $\varpi$ of $y$, with $\xi$ taken at $u$,
$\partial_{u_i}\mathbb E_u[\varpi]=\mathbb E_u[\varpi\xi_i]$,
$\partial_{u_i}\partial_{u_j}\mathbb E_u[\varpi]=\mathbb E_u[\varpi\xi_i\xi_j]$
for $i\neq j$, and
$\partial_{u_i}^2\mathbb E_u[\varpi]=-u_i\mathbb E_u[\varpi\xi_i]$.

We write $(\mathrm T_m)$ for the following \emph{statement}; for $m=3$ and
$m=4$ it is proved below on the balls that matter, and for general $m$ it is
open (Sections~\ref{sec:partial} and~\ref{sec:tested}).
\begin{quote}
$(\mathrm T_m)$: for every $v\neq0$ in $\R^m$, $A(v)$ is positive definite on
the orthogonal complement of $v$.
\end{quote}
In words: for a pair in the channel with $m$ independent bits, moving a
little power to an independent $\pm1$ symbol in any direction perpendicular
to the pair gains more rate than using that power to lengthen the pair.

\begin{proposition}[Single pairs]\label{prop:singlepairs}
Let $H$ be real with $m$ rows and let $d\ge2$ be the multiplicity of its
largest singular value. If a pair $\pm x_0$ achieves capacity for $H$ at
some power, then $v=Hx_0\neq0$ and $A(v)$ is negative semidefinite on the
$d$-dimensional space $HV$. Consequently, if $A(v)$ has at least $m-d+1$
positive eigenvalues, the pair with $Hx_0=v$ does not achieve capacity. In
particular, under $(\mathrm T_m)$ no single pair achieves capacity for $H$
at any power.
\end{proposition}

\begin{IEEEproof}
Let the pair achieve capacity at power $P=\norm{x_0}^2$, with $\lambda$ as in
Lemma~\ref{lem:duality}(iii). Then $v\neq0$, otherwise the rate is $0$. The
output law is $\Pi_v$, and $g(x)=\psi(Hx)-\lambda\norm x^2$ is maximal at
$x=x_0$. First order: $H^{\T}\mathbf a=2\lambda x_0$; taking the scalar
product with $x_0$ gives $v\cdot\mathbf a=2\lambda\norm{x_0}^2$, so
$\lambda_u=\lambda\norm{x_0}^2/\norm v^2\ge\lambda/s_1^2$. Second order:
$H^{\T}BH-2\lambda I$ is negative semidefinite. For a unit vector
$\beta\in V$ and $b=H\beta/s_1$ this gives
$b^{\T}Bb\le2\lambda/s_1^2\le2\lambda_u$. So $A(v)$ is negative semidefinite
on $HV$. If $A(v)$ has at least $m-d+1$ positive eigenvalues, it is positive
definite on a space of that dimension, which meets $HV$ in a non-zero
vector: a contradiction. Under $(\mathrm T_m)$, $A(v)$ has $m-1$ positive
eigenvalues, which is enough for every $d\ge2$.
\end{IEEEproof}

\subsection{Large Pairs}

\begin{lemma}[Large pairs]\label{lem:largepairs}
Let $H$ be real with $m\ge3$ rows and let its largest singular value $s_1$
have multiplicity at least $2$. Then, for every $P>0$,
\begin{equation}\label{eq:largepairs}
  C(H,P)\ge2F\Bigl(\frac{s_1^2P}{m(m-1)}\Bigr).
\end{equation}
Consequently, if a single pair $\pm x_0$ achieves capacity, then
$v=Hx_0$ satisfies $\norm v<1.24\sqrt{m(m-1)}$: $\norm v<3.0374$ for $m=3$
and $\norm v<4.2955$ for $m=4$.
\end{lemma}

\begin{IEEEproof}
Take two orthonormal vectors in $V$ and let $H_2$ be the $m\times2$ matrix
of $H$ on their span, so $H_2^{\T}H_2=s_1^2I_2$. By the Cauchy--Binet
formula the squared determinants of the $m(m-1)/2$ submatrices of $H_2$ of
size $2\times2$ add up to $\det(H_2^{\T}H_2)=s_1^4$. So some pair of rows
$i,j$ gives a submatrix $M_2$ with $(\det M_2)^2\ge2s_1^4/(m(m-1))$. Since
$M_2^{\T}M_2\le H_2^{\T}H_2$, the largest singular value of $M_2$ is at
most $s_1$, so the smallest is at least $s_1\sqrt{2/(m(m-1))}$. For signs
$e,e'$ let $z=M_2^{-1}(ec,e'c)^{\T}$; then
$\norm z^2\le c^2m(m-1)/s_1^2$. Use the four points $z$ with equal
probabilities. Outputs $i$ and $j$ are then two independent one-bit
channels with inputs $\pm c$, so the rate is at least $2F(c^2)$, and the
power is at most $c^2m(m-1)/s_1^2$. With $c^2=s_1^2P/(m(m-1))$ this
gives~\eqref{eq:largepairs}.

A single pair carries at most $\ln2$ nats. $F$ is increasing and
\begin{equation}\label{eq:124}
  2F(1.24^2)>\ln2
\end{equation}
(the difference is $0.010686\ldots$; it was certified by interval
arithmetic, Section~\ref{sec:computer}). So a pair cannot achieve capacity
when $s_1^2P/(m(m-1))\ge1.24^2$. Finally
$\norm{Hx_0}\le s_1\norm{x_0}=s_1\sqrt P$.
\end{IEEEproof}

\subsection{The Inequality for Three and Four Outputs}

\begin{theorem}[Computer-assisted]\label{thm:T3}
For every $v\in\R^3$ with $0<\norm v\le3.04$, the matrix $A(v)$ is positive
definite on the orthogonal complement of $v$.
\end{theorem}

\begin{theorem}[Computer-assisted]\label{thm:T4}
For every $v\in\R^4$ with $0<\norm v\le4.30$, the matrix $A(v)$ is positive
definite on the orthogonal complement of $v$.
\end{theorem}

Both theorems are proved by interval arithmetic on a subdivision of the
ball into boxes; the proofs are in Section~\ref{sec:computer}. The radii
exceed those of Lemma~\ref{lem:largepairs}.

\begin{theorem}[No single pair, three rows]\label{thm:nopair3}
Let $H$ be real with three rows and a repeated largest singular value. Then
no input consisting of a single pair achieves capacity for $H$, at any
power.
\end{theorem}

\begin{IEEEproof}
Suppose $\pm x_0$ does, and let $v=Hx_0$. By Lemma~\ref{lem:largepairs},
$0<\norm v<3.0374$. By Theorem~\ref{thm:T3}, $A(v)$ is positive definite on
the complement of $v$, so it has two positive eigenvalues. Since
$m-d+1\le2$, this contradicts Proposition~\ref{prop:singlepairs}.
\end{IEEEproof}

\begin{theorem}[Three rows]\label{thm:threerowsfinal}
Let $H$ be real with three rows, no two of them parallel, and a repeated
largest singular value. Suppose that for every power in some interval
$[P_0,P_0+\epsilon)$ exactly one input consisting of two pairs achieves
capacity. Then $C(H,\cdot)$ is not real-analytic on $(0,\infty)$. The
hypothesis holds in particular when some capacity-achieving input is regular
and consists of two pairs.
\end{theorem}

\begin{IEEEproof}
If $C$ were analytic, Corollary~\ref{cor:threerows} would give a power at
which a single pair achieves capacity, contradicting
Theorem~\ref{thm:nopair3}. A regular input is the only capacity-achieving
input for all nearby powers (Lemma~\ref{lem:regular}).
\end{IEEEproof}

\begin{theorem}[No single pair, four rows]\label{thm:nopair4}
Let $H$ be real with four rows and a repeated largest singular value. Then
no single pair achieves capacity for $H$, at any power.
\end{theorem}

\begin{IEEEproof}
By Lemma~\ref{lem:largepairs} a capacity-achieving pair has
$\norm{Hx_0}<4.2955$. By Theorem~\ref{thm:T4}, $A(Hx_0)$ has three positive
eigenvalues, which is at least $m-d+1$ for every $d\ge2$. This contradicts
Proposition~\ref{prop:singlepairs}.
\end{IEEEproof}

\begin{proposition}[Two further channels; computer-assisted]\label{prop:EF}
The channels
\[
  \textup{(E)}\ \ H=\frac17\begin{bmatrix}2&3\\3&-6\\6&2\end{bmatrix},
  \qquad
  \textup{(F)}\ \ H=\frac19\begin{bmatrix}1&4\\4&7\\8&-4\end{bmatrix}
\]
have no exact expression.
\end{proposition}

\begin{IEEEproof}
Both have $H^{\T}H=I$ and three pairwise non-parallel rows. For each, step
(V1) of Section~\ref{sec:exceptional} at $P_0=3$ shows that for every power
in $[3,3.00001]$ one explicit two-pair input satisfies the certificate of
Lemma~\ref{lem:duality}(ii), with nothing else in the plane reaching the
level of its optimality function. The sign patterns of $Hx_1$ and $Hx_2$
are $(+,+,+)$, $(+,-,+)$ for (E) and $(+,+,+)$, $(+,+,-)$ for (F), so the
four laws are affinely independent, as in the example at the end of
Section~\ref{sec:exceptional}, and the two-pair input is the only
capacity-achieving input. Now apply Theorem~\ref{thm:threerowsfinal}.
\end{IEEEproof}

Unlike in Theorem~\ref{thm:three}, no transition had to be located: the
verification is a finite computation at a single power.

\emph{What is missing for three rows.} Theorem~\ref{thm:threerowsfinal}
has a hypothesis: on some interval of powers the optimum is a unique
two-pair input. For one given channel one can try to verify this as in
Proposition~\ref{prop:EF}; the computation ends in a proof only if the
channel has a regular two-pair optimum at the chosen power and the
certificate has enough margin. As a statement about all three-row channels of
the exceptional set it is open; computations and a fourth-order heuristic
support it at low power except for isolated channels
(Section~\ref{sec:tested}).

\emph{What is missing for four rows.} Theorem~\ref{thm:nopair4} removes the
single pair. Proposition~\ref{prop:zerosymbol} excludes the zero symbol only
when the largest singular value has multiplicity three; then the proof of
Theorem~\ref{thm:threerowsfinal} applies as it stands, provided
$\sup C>\ln4$. For
multiplicity two, for example four rows in a plane with $H^{\T}H=s^2I$, a
pair together with the zero symbol is not excluded.

%% file: sec10_partial.tex
\section{Towards the Matrix Inequality for Every Number of Outputs}\label{sec:partial}

Statement $(\mathrm T_m)$ of Section~\ref{sec:line} is proved for $m=3$ and
$m=4$ on the balls that matter, by computation. A proof for all $m$ would
extend Theorems~\ref{thm:nopair3} and~\ref{thm:nopair4} to any number of
rows. We do not have one. This section records what is proved on the way:
exact identities, a base case, a reduction to scalar inequalities, and one
of these inequalities for every number of outputs. None of it closes a case
that was open. Results that depend on unproved hypotheses are stated
separately in Section~\ref{subsec:conditional} and are labelled conditional.

\subsection{Weighted Pairs}

An induction over the outputs conditions on one output, which turns the
pair with equal weights into a pair with unequal weights. So consider $m$
independent one-bit outputs and the input that is $+v$ with probability $w$
and $-v$ with probability $1-w$. Let $S=\pm1$ be the sign of the input and
$Y$ the output, and write
\begin{align*}
  \mathsf s&=-\ln\Pr(S\mid Y),\qquad
  \xi_i=\frac{SY_i\,\varphi(v_i)}{\Phi(SY_iv_i)},\\
  a_i&=\frac{\partial I(S;Y)}{\partial v_i}=-\mathbb E[\mathsf s\,\xi_i],\qquad
  \epsilon_i=\frac{a_i}{v_i},\\
  \bar\epsilon&=\sum_i\frac{v_i^2}{\norm v^2}\,\epsilon_i,\qquad
  \epsilon_{\mathrm{fr}}=\frac2\pi\,\mathbb E[\operatorname{Var}(S\mid Y)] .
\end{align*}
Here $\mathbb E[\mathsf s]=H(S\mid Y)$, $\xi_i$ is the score of output $i$,
$\epsilon_i$ is the \emph{efficiency} of output $i$, and
$\epsilon_{\mathrm{fr}}$ is the efficiency of one more output of vanishing
amplitude (Lemma~\ref{lem:vanishing}). With $Q=w\mathsf W_v+(1-w)\mathsf W_{-v}$
let
\begin{align*}
  B_w&=w\operatorname{Hess}_uD(\mathsf W_u\Vert Q)\big|_{u=v}\\
     &\quad+(1-w)\operatorname{Hess}_uD(\mathsf W_u\Vert Q)\big|_{u=-v}.
\end{align*}
For $w=1/2$ these are the quantities of~\eqref{eq:Adef}: $B_{1/2}=B$ and
$\bar\epsilon=2\lambda_u$. We also put
\begin{equation}\label{eq:Mdef}
  \mathcal M=B_w+\tfrac12\bigl(\mathbf a v^{\T}+v\,\mathbf a^{\T}\bigr),
\end{equation}
so that $b^{\T}\mathcal Mb=b^{\T}B_wb$ for $b\perp v$. For the Gaussian
channel without quantization, $\mathcal M=I$.

The following \emph{statements} are referred to below. For two or more
outputs none of them is proved; the numerical evidence is in
Section~\ref{sec:tested}.
\begin{enumerate}
\item[$(\mathrm T_m^w)$] $b^{\T}B_wb>\bar\epsilon$ for unit $b\perp v$. For
$w=1/2$ this is $(\mathrm T_m)$.
\item[(C3)] $b^{\T}B_wb\ge\epsilon_{\mathrm{fr}}$ for unit $b\perp v$.
\item[(C2)] $b^{\T}B_wb\ge\max\{\epsilon_{\mathrm{fr}},\max_i\epsilon_i\}$
for unit $b\perp v$.
\item[(W)] $\mathcal M\ge cI$ on all of $\R^m$, for
$c=\epsilon_{\mathrm{fr}}$ and for $c=\max_i\epsilon_i$.
\item[(R)] $(J_i-c)x_i\ge\sum_{j\neq i}|\mathcal M_{ij}|x_j$ for every $i$,
for $c$ as in (W) and the vector $x_i=t_i/\sqrt{1-t_i^2}$,
$t_i=\erf(v_i/\sqrt2)$.
\end{enumerate}
(C2) implies $(\mathrm T_m^w)$ with $\ge$, because $\bar\epsilon$ is an
average of the $\epsilon_i$. On the complement of $v$, (W) with
$c=\epsilon_{\mathrm{fr}}$ is (C3), and (W) with $c=\max_i\epsilon_i$ gives
$b^{\T}B_wb\ge\bar\epsilon$. By Proposition~\ref{prop:positivevector}, (R)
implies (W).

\subsection{Exact Identities}

\begin{lemma}\label{lem:identities}
\begin{enumerate}
\item[\textup{(i)}] $(B_w)_{ii}=J_i-v_ia_i$ and
$(B_w)_{ij}=-\mathbb E[\mathsf s\,\xi_i\xi_j]$ for $i\neq j$. Hence
$\mathcal M_{ii}=J_i$, and for $i\neq j$
\[
  \mathcal M_{ij}=\tfrac12(a_iv_j+a_jv_i)-\mathbb E[\mathsf s\,\xi_i\xi_j].
\]
\item[\textup{(ii)}] If all $v_i\ge0$, then for $i\neq j$
\[
  \mathbb E[\mathsf s\,\xi_i\xi_j]=\varphi_i\varphi_j\,
  \mathbb E\!\int_{-L_i}^{L_i}\!\!\int_{-L_j}^{L_j}\varsigma'(\Lambda_{ij}+r+r')\,dr\,dr'\ \ge0,
\]
where $\varsigma(z)=1/(1+e^{-z})$, $L_i=L(v_i)$, and $\Lambda_{ij}$ is the
posterior log-odds of $S$ given the outputs other than $i$ and $j$.
\item[\textup{(iii)}] \emph{Conditioning.} Let $\mathcal A$ be a set of
outputs. The block of $\mathcal M$ with rows and columns in $\mathcal A$ is
the average, over the values of the outputs outside $\mathcal A$, of the
matrix $\mathcal M$ of the system formed by the outputs in $\mathcal A$
with the posterior weight. The same holds for $B_w$, for
$\epsilon_{\mathrm{fr}}$, and for $a_i$ and $\epsilon_i$ with
$i\in\mathcal A$.
\end{enumerate}
\end{lemma}

\begin{IEEEproof}
(i) $\ln Q(y)=\ln\Pr(y\mid S)+\ln\Pr(S)+\mathsf s$, so
$D(\mathsf W_u\Vert Q)=D(\mathsf W_u\Vert\mathsf W_{Sv})-\ln\Pr(S)-\mathbb E_u[\mathsf s]$.
Differentiate twice at $u=Sv$ with the rules stated
after~\eqref{eq:Adef}, and average over $S$. The formula for $a_i$ follows
from $I(S;Y)=H(S)-\mathbb E[\mathsf s]$, since the score of the posterior
has mean zero.

(ii) Given $S$ and the other outputs, the mean of $\mathsf s\,\xi_i\xi_j$
over $(Y_i,Y_j)$ is $\varphi_i\varphi_j$ times the mixed second difference
of $\mathsf s$ in $(y_i,y_j)$. Now
$\mathsf s=\ln\bigl(1+e^{-S\Lambda}\bigr)$ with
$\Lambda=\Lambda_{ij}+y_iL_i+y_jL_j$, and the mixed second difference of
$z\mapsto\ln(1+e^{z})$ is the double integral of its second derivative
$\varsigma'$, which is even.

(iii) It suffices to remove one output, say the last. Let $v=(v',v_m)$,
$q(y)=\Pr(Y_m=y)$, $w(y)=\Pr(S=+1\mid Y_m=y)$, and let a prime denote the
quantities of the first $m-1$ outputs. Then
$Q(y',y_m)=q(y_m)\,Q'_{w(y_m)}(y')$, so by the chain rule for relative
entropy
\[
  D(\mathsf W_u\Vert Q)=D\bigl(\mathsf W_{u_m}\Vert q\bigr)
  +\sum_y\Phi(yu_m)\,D\bigl(\mathsf W_{u'}\Vert Q'_{w(y)}\bigr).
\]
Differentiate in $u'$ at $u=Sv$ and average over $S$, using
$\Pr(S)\Phi(ySv_m)=q(y)\Pr(S\mid y)$. The statement for
$\epsilon_{\mathrm{fr}}$ is the tower property of the conditional variance.
\end{IEEEproof}

\subsection{What Is Proved}

\begin{proposition}[The diagonal]\label{prop:diagonal}
In every system, for every weight and every output $i$ with $v_i\neq0$,
\[
  J_i>\epsilon_i\qquad\text{and}\qquad J_i>\epsilon_{\mathrm{fr}} .
\]
So the diagonal entries of $\mathcal M-cI$ are positive for
$c=\max\{\epsilon_{\mathrm{fr}},\max_i\epsilon_i\}$.
\end{proposition}

\begin{IEEEproof}
By Lemma~\ref{lem:identities}(iii) with $\mathcal A=\{i\}$, $J_i$,
$\epsilon_i$ and $\epsilon_{\mathrm{fr}}$ are averages of the same
quantities for the single output $i$ with posterior weights, and $J_i$ does
not depend on the weight. So let $m=1$, $v>0$, $t=\erf(v/\sqrt2)$,
$\varphi=\varphi(v)$, and let $T_0=2w-1$ be the prior mean of $S$.

\emph{$J>\epsilon_1$.} Here
$I=\eb(tT_0)-\eb(t)$, so
$a=2\varphi\bigl(\artanh t-T_0\artanh(tT_0)\bigr)\le2\varphi\artanh t$,
and $J=4\varphi^2/(1-t^2)$. It is enough to show
$\varpi(v):=2v\varphi/(1-t^2)-\artanh t>0$. Now $\varpi(0)=0$ and
$\varpi'=2v\varphi\,\varpi_1/(1-t^2)^2$ with
$\varpi_1=4\varphi t-v(1-t^2)$. Further $\varpi_1(0)=0$,
$\varpi_1(\infty)=0$, and $\varpi_1'=\varpi_2:=8\varphi^2-(1-t^2)$, with
$\varpi_2(0)=4/\pi-1>0$, $\varpi_2(\infty)=0$ and
$\varpi_2'=4\varphi\,(t-4v\varphi)$. The function $t-4v\varphi$ vanishes at
$0$ and has derivative $2\varphi(2v^2-1)$, so it is negative and then
positive. Hence $\varpi_2$ decreases and then increases to $0$, so it is
positive and then negative; $\varpi_1$ increases and then decreases to
$0$, so $\varpi_1>0$ on $(0,\infty)$; and $\varpi>0$.

\emph{$J>\epsilon_{\mathrm{fr}}$.} A direct computation gives
\[
  \mathbb E[\operatorname{Var}(S\mid Y)]=\frac{(1-T_0^2)(1-t^2)}{1-t^2T_0^2}\le1-t^2 ,
\]
and $J>(2/\pi)(1-t^2)$ is equivalent to $\erf(x)^2>1-e^{-x^2}$ for
$x=v/\sqrt2$. This holds because the square $[0,x]^2$ contains the quarter
disc of radius $x$:
$\erf(x)^2=\frac4\pi\iint_{[0,x]^2}e^{-r^2-r'^2}>\frac4\pi\cdot\frac\pi4(1-e^{-x^2})$.
\end{IEEEproof}

\begin{proposition}[A positive vector is enough]\label{prop:positivevector}
Let $c\in\R$ and let $x$ have positive coordinates. If
\begin{equation}\label{eq:R}
  (J_i-c)\,x_i\ge\sum_{j\neq i}|\mathcal M_{ij}|\,x_j\qquad\text{for every }i,
\end{equation}
then $\mathcal M\ge cI$. If~\eqref{eq:R} is strict in every row, then
$\mathcal M>cI$.
\end{proposition}

\begin{IEEEproof}
Since $|b_ib_j|\le\tfrac12(b_i^2x_j/x_i+b_j^2x_i/x_j)$ and $\mathcal M$ is
symmetric,
\[
  \sum_{i\neq j}|\mathcal M_{ij}||b_ib_j|\le\sum_i\frac{b_i^2}{x_i}\sum_{j\neq i}|\mathcal M_{ij}|x_j\le\sum_ib_i^2(J_i-c),
\]
and $\mathcal M_{ii}=J_i$.
\end{IEEEproof}

\begin{lemma}[The row of a vanishing output]\label{lem:vanishing}
Take any system with amplitudes $v_l>0$ and weight $w$, and add one output
of amplitude $\delta$. As $\delta\to0$, its diagonal entry of $\mathcal M$
tends to $2/\pi$, its efficiency tends to the $\epsilon_{\mathrm{fr}}$ of
the system, and for every output $l$ of the system
\begin{equation}\label{eq:mul}
  \frac{\mathcal M_{\delta,l}}{\delta}\to\mu_l:=\tfrac12\bigl(\epsilon_{\mathrm{fr}}v_l+a_l\bigr)-\epsilon_{\mathrm{fr}}\hat x_l,
  \quad\hat x_l=\frac{2\varphi_lt_l}{1-t_l^2}.
\end{equation}
\end{lemma}

\begin{IEEEproof}
Put $k=\sqrt{2/\pi}$, so $t_\delta=k\delta+O(\delta^3)$ and
$\varphi(\delta)\to k/2$. By Lemma~\ref{lem:identities}(iii) and the formula
for one output in the proof of Proposition~\ref{prop:diagonal},
$a_\delta=2\varphi(\delta)\,\mathbb E[\artanh t_\delta-T\artanh(t_\delta T)]$,
where $T$ is the posterior mean of $S$ given the system; hence
$a_\delta/\delta\to k^2\,\mathbb E[1-T^2]=\epsilon_{\mathrm{fr}}$. Next, by
the proof of Lemma~\ref{lem:identities}(ii),
$\mathbb E[\mathsf s\,\xi_i\xi_j]=\varphi_i\varphi_j\,\mathbb E[\ln(1+x_{ij})]$,
where $1+x_{ij}$ is the odds ratio of $(Y_i,Y_j)$ given the other outputs.
With $T$ now the posterior mean of $S$ given those,
$4\Pr(y_i,y_j\mid\text{rest})=1+y_iy_jt_it_j+T(y_it_i+y_jt_j)$, hence
\[
  x_{ij}=\frac{4(1-T^2)\,t_it_j}{(1-t_it_j)^2-T^2(t_i-t_j)^2}.
\]
For $i=\delta$ this gives
\[
  \frac{\mathbb E[\mathsf s\,\xi_\delta\xi_l]}{\delta}\to2k^2\varphi_lt_l\,\mathbb E\Bigl[\frac{1-T^2}{1-t_l^2T^2}\Bigr]
  =k^2\hat x_l\,\mathbb E[G_l(T)],
\]
where $G_l(T)=(1-T^2)(1-t_l^2)/(1-t_l^2T^2)$ is the expected posterior
variance of $S$ after output $l$ is added to a prior with mean $T$. Its
mean is $\mathbb E[\operatorname{Var}(S\mid Y)]$. Now
use Lemma~\ref{lem:identities}(i).
\end{IEEEproof}

So the row of a weak added output contains no two-output quantity. The
next proposition says that this row of (R) holds, with room to spare, in
every system.

\begin{proposition}[One row, every number of outputs; computer-assisted]\label{prop:row}
For every system, with $x_l=t_l/\sqrt{1-t_l^2}$, $k=\sqrt{2/\pi}$ and
$c=\max\{\epsilon_{\mathrm{fr}},\max_l\epsilon_l\}$,
\begin{equation}\label{eq:row}
  \sum_l|\mu_l|\,x_l\le0.85\,k\Bigl(\frac2\pi-c\Bigr).
\end{equation}
Consequently, when an output of amplitude $\delta$ is added to any system,
its row of~\eqref{eq:R} holds strictly for all sufficiently small $\delta$.
\end{proposition}

\begin{IEEEproof}
Fix $l$ and let $T$ be the posterior mean of $S$ given the other outputs of
the system. Write $t,\varphi,v,x,\hat x$ for output $l$, $G=G_l$, and
$\gamma(T)=\artanh t-T\artanh(tT)$. Then
$\mathbb E[G(T)]=\mathsf g:=\mathbb E[\operatorname{Var}(S\mid Y)]$,
$\epsilon_{\mathrm{fr}}=k^2\mathsf g$, $a_l=2\varphi\,\mathbb E[\gamma(T)]$,
and by~\eqref{eq:mul}
\[
  \mu_lx_l=\mathbb E[\Psi(T)],\qquad
  \Psi=x\bigl[\varphi\gamma-k^2(\hat x-v/2)\,G\bigr].
\]

\emph{Step 1: no prior is the worst case.} For all $T$,
\begin{equation}\label{eq:noprior}
  \gamma(T)\le\frac{\artanh t}{1-t^2}\,G(T).
\end{equation}
Indeed, with $r=t|T|\le t$ this is
$(1-t^2)\artanh(t)/t\le(1-r^2)\artanh(r)/r$, and
$(1-r^2)\artanh(r)/r=1-\sum_{n\ge1}2r^{2n}/((2n-1)(2n+1))$ is decreasing.
Also $\gamma\ge0$, and $\hat x>v/2$ because $4\varphi t-v(1-t^2)>0$ (proof
of Proposition~\ref{prop:diagonal}). Hence
$-\Lambda_{\mathrm m}G\le\Psi\le\Lambda_0G$ with
\begin{align*}
  \Lambda_0(v)&=x\Bigl[\frac{\varphi\artanh t}{1-t^2}-k^2\Bigl(\hat x-\frac v2\Bigr)\Bigr],\\
  \Lambda_{\mathrm m}(v)&=k^2x\Bigl(\hat x-\frac v2\Bigr),
\end{align*}
so $|\mu_l|x_l\le\mathsf g\max(\Lambda_0,\Lambda_{\mathrm m})(v_l)$. In the
same way $\epsilon_l\le\mathsf g\,\mathcal C(v_l)$ with
$\mathcal C(v)=2\varphi\artanh t/(v(1-t^2))$, so
$c\le\mathsf g\bigl[k^2+\sum_l(\mathcal C(v_l)-k^2)_+\bigr]$.

\emph{Step 2: the linear estimate.} Given $S$, the signs $Y_l$ are
independent with mean $St_l$ and variance $1-t_l^2$. So the best linear
estimate of $S$ from $Y$ has mean square error at most
$1/(1+\sum_l\tau_l)$, with $\tau_l=t_l^2/(1-t_l^2)=x_l^2$. Hence
$\mathsf g\,(1+\sum_l\tau_l)\le1$, for every weight.

\emph{Step 3: an inequality in one variable.} For $\theta=0.85$ and every
$v>0$,
\begin{equation}\label{eq:P}
  \max(\Lambda_0,\Lambda_{\mathrm m})(v)+\theta k\,(\mathcal C(v)-k^2)_+\le\theta k^3\tau(v),
\end{equation}
with $\tau(v)=t^2/(1-t^2)$. For $0<v\le9$ this is proved by interval
arithmetic (Section~\ref{sec:computer}). For $v\ge9$ multiply~\eqref{eq:P}
by $1-t^2=4\Phi(v)\Phi(-v)$ and use
$\varphi v/(1+v^2)<\Phi(-v)<\varphi/v$. Then
$2\varphi v/(1+v^2)<1-t^2<4\varphi/v$,
$\artanh t<v^2/4+v^2/40$ and $x<\sqrt{(1+v^2)/(2\varphi v)}$. Hence
\begin{align*}
  \Lambda_0(1-t^2)&=x\bigl[\varphi\artanh t-2k^2\varphi t+\tfrac12k^2v(1-t^2)\bigr]\\
  &<0.3\,x\varphi v^2\le0.3\sqrt{\varphi v^3(1+v^2)/2},
\end{align*}
$\Lambda_{\mathrm m}(1-t^2)<2k^2x\varphi$, which is smaller, and
$(\mathcal C-k^2)(1-t^2)<2\varphi\artanh(t)/v<0.55\,\varphi v$. So the left
side of~\eqref{eq:P} times $1-t^2$ is below $10^{-7}$ for $v\ge9$, while
the right side times $1-t^2$, which is $\theta k^3t^2$, is above $0.42$.

\emph{Step 4: the sum.} By Steps 1 to 3,
\begin{align*}
  \sum_l|\mu_l|x_l+\theta kc
  &\le\mathsf g\Bigl[\theta k^3+\sum_l\bigl(\max(\Lambda_0,\Lambda_{\mathrm m})\\
  &\qquad\qquad+\theta k(\mathcal C-k^2)_+\bigr)(v_l)\Bigr]\\
  &\le\mathsf g\,\theta k^3\Bigl(1+\sum_l\tau_l\Bigr)\le\theta k^3 ,
\end{align*}
which is~\eqref{eq:row}, because $k^2=2/\pi$. The last claim follows from
Lemma~\ref{lem:vanishing}.
\end{IEEEproof}

This is the only estimate here that sums over all outputs. The sum closes
because each partner is charged to its own share $\tau_l$ of the bound of
the linear estimate.

\begin{remark}[Directions supported on silent outputs]
If $b$ is supported on coordinates with $v_i=0$, then
$b^{\T}A(v)b=(2/\pi-2\lambda_u)\norm b^2>0$. Indeed, for such $i$,
$J_i=2/\pi$ and $\mathsf s$ does not depend on $y_i$, so $B_{ij}=0$ for
$j\neq i$; and $a_k\le\varphi_kL_k=2v_kF'(v_k^2)<2v_k/\pi$ for $v_k>0$, so
$2\lambda_u<2/\pi$. This is the situation of orthogonal blocks, already
covered by Theorem~\ref{thm:real}.
\end{remark}

\subsection{Conditional Results}\label{subsec:conditional}

The results of this subsection are implications. Their hypotheses are
statements about systems with few outputs that hold in every numerical test
but are \emph{not proved}.

\begin{proposition}[Conditional: sparse directions]\label{prop:sparse}
Let $k\ge2$.
\begin{enumerate}
\item[\textup{(a)}] If \textup{(C3)} holds for all systems with at most
$k$ outputs $($all $v$ and $w)$, then for every $m$, every $v\in\R^m$, every
$w$, and every $b\perp v$ with at most $k$ non-zero coordinates,
$b^{\T}B_wb\ge\epsilon_{\mathrm{fr}}\norm b^2$.
\item[\textup{(b)}] If \textup{(C2)} holds for all systems with at most
$k$ outputs, then for every $m$ and every $b\perp v$ with at most $k-1$
non-zero coordinates,
$b^{\T}B_wb\ge\max_i\epsilon_i\norm b^2\ge\bar\epsilon\norm b^2$.
\item[\textup{(c)}] The same two statements hold with $B_w$ replaced by
$\mathcal M$, \textup{(C3)} and \textup{(C2)} replaced by \textup{(W)} with
the corresponding constant, and without the condition $b\perp v$.
\end{enumerate}
\end{proposition}

\begin{IEEEproof}
(a) Let $\mathcal A$ be the set of non-zero coordinates of $b$. By
Lemma~\ref{lem:identities}(iii), $b^{\T}B_wb$ is the average, over the
values of the outputs outside $\mathcal A$, of the same form for the system
of the outputs in $\mathcal A$ with the posterior weight, and
$\epsilon_{\mathrm{fr}}$ is the same average of the
$\epsilon_{\mathrm{fr}}$ of those systems. The restriction of $b$ to
$\mathcal A$ is orthogonal to that of $v$. (b) For $i\in\mathcal A$ argue as
in (a). For $j\notin\mathcal A$ condition on the outputs outside
$\mathcal A\cup\{j\}$: in the remaining system of at most $k$ outputs, $b$
is orthogonal to the restriction of $v$ and has a zero in place $j$, and
(C2) gives the bound by its $\epsilon_j$, which averages. (c) is the same
argument.
\end{IEEEproof}

\begin{proposition}[Conditional: shape of a first failure]\label{prop:firstfailure}
Suppose that \textup{(C3)} holds for $m-1$ outputs $($all weights$)$ and
fails for some $v,w$ with $m$ outputs. Then every $b\perp v$ with
$b^{\T}B_wb<\epsilon_{\mathrm{fr}}\norm b^2$ has all coordinates non-zero,
and all such $b$ have the same pattern of signs up to a common sign.
\end{proposition}

\begin{IEEEproof}
By Proposition~\ref{prop:sparse}(a) the form
$B_w-\epsilon_{\mathrm{fr}}I$ is non-negative on the hyperplanes
$\{b_k=0\}$ of the space orthogonal to $v$. A quadratic form that is
non-negative on a hyperplane has at most one negative eigenvalue, so its
negative set is an open convex cone together with its opposite. The cone
meets none of the hyperplanes, so every coordinate has a constant sign on
it.
\end{IEEEproof}

\begin{proposition}[Conditional: amplitudes at most $1$]\label{prop:conditional}
For a system of two outputs with amplitudes $v_j,v_l$ and prior mean $T$
let $m_2(T)$ be its entry $\mathcal M_{12}$ and $G_2(T)$ its
$\mathbb E[\operatorname{Var}(S\mid Y)]$, and let
$\Lambda(v_j,v_l)=m_2(0)/G_2(0)$. Suppose that for all
$v_j,v_l\in(0,1]$:
\begin{enumerate}
\item[\textup{(H1)}] $|m_2(T)|\le\Lambda(v_j,v_l)\,G_2(T)$ for all $T$;
\item[\textup{(H2)}]
$\Lambda(v_j,v_l)\,x_l+x_j\bigl(\mathcal C(v_l)-J_j/(1-t_j^2)\bigr)_+<x_jJ_j\tau_l$.
\end{enumerate}
Then~\eqref{eq:R} with $c=\max_i\epsilon_i$ holds strictly for every number
of outputs, every weight and every $v$ with $0<v_i\le1$. Hence
$\mathcal M>cI$ and $(\mathrm T_m^w)$ hold for those $v$.
\end{proposition}

\begin{IEEEproof}
For $j\neq l$, $\mathcal M_{jl}$ and $\mathsf g$ are the averages of $m_2$
and $G_2$ over the other $m-2$ outputs (Lemma~\ref{lem:identities}(iii)),
so $|\mathcal M_{jl}|\le\Lambda_{jl}\mathsf g$ by (H1). As in
Proposition~\ref{prop:row}, $c\le\mathsf g\,\mathcal C^*$ with
$\mathcal C^*=\max_i\mathcal C(v_i)$, and
$\mathsf g(1+\sum_i\tau_i)\le1$. So row $j$ of~\eqref{eq:R} follows from
\[
  \sum_{l\neq j}\Lambda_{jl}x_l+\mathcal C^*x_j<J_jx_j(1+\tau_j)+J_jx_j\sum_{l\neq j}\tau_l .
\]
Now $J_j(1+\tau_j)=J_j/(1-t_j^2)\ge\mathcal C(v_j)$ by the proof of
Proposition~\ref{prop:diagonal}. If $\mathcal C^*=\mathcal C(v_j)$, sum
(H2) over $l$. If $\mathcal C^*=\mathcal C(v_i)$ with $i\neq j$, then
$\mathcal C^*x_j\le J_jx_j(1+\tau_j)+x_j(\mathcal C(v_i)-J_j/(1-t_j^2))_+$;
use (H2) with its second term for $l=i$ and without it for the other $l$.
\end{IEEEproof}

\subsection{Where the Argument Stops}

Missing is~\eqref{eq:R}, or (W), for every number of outputs. Row $i$
of~\eqref{eq:R} is a sum over the partners $j$ of output $i$, and each
$\mathcal M_{ij}$ is the average of a two-output quantity over what the
other outputs say about $S$. Removing one output expresses the row through
the row of the smaller system and one new term, and we have no bound for
the new term by what the smaller system has to spare. The three steps of
Proposition~\ref{prop:row} need the two-output quantity $m_2(T)$ in place
of one-output quantities, and numerically two things then break for strong
outputs: ``no prior is the worst case'' fails for two strong outputs of
similar strength, and the bound of the linear estimate is far too weak
when several outputs are strong (Section~\ref{sec:tested}). So what is not
covered by any argument is: two or more strong outputs of similar
strength, together with arbitrarily many others.

%% file: sec09_computer.tex
\section{The Computer-Assisted Proofs}\label{sec:computer}

The following results of this paper rest on computations:
Theorem~\ref{thm:three} and Proposition~\ref{prop:EF} (single channels),
Theorems~\ref{thm:T3} and~\ref{thm:T4} (the matrix inequality),
Proposition~\ref{prop:row} of Section~\ref{sec:partial}, and three
constants. This section says what the programs do, what they assume, and
what was done to check them.

\subsection{Ground Rules}

Every inequality that enters a proof is evaluated in interval arithmetic
with outward rounding: each quantity is enclosed in an interval with
double-precision end points, and after each operation the end points are
moved outward. A floating-point solver supplies starting points and
competitor inputs; nothing it returns is trusted. The proofs assume:
\begin{enumerate}
\item[(R1)] IEEE~754 binary64 arithmetic with correctly rounded $+$, $-$,
$\times$, $\div$ and square root~\cite{ieee754};
\item[(R2)] the correctness of the Python interpreter and of the programs;
\item[(R3)] the accuracy of a few library functions, as stated below.
\end{enumerate}
None of the programs has been formally verified. All computations for the
results of this paper were run with CPython~3.13, NumPy~2.5 and mpmath~1.3
on an x86-64 machine; every run ended with the stated conclusion. The
numbers of boxes quoted below are those of these runs. They depend slightly
on the platform,
because library functions may differ in the last bit; the conclusions do
not.

\subsection{Single Channels: Theorem~\ref{thm:three} and
Proposition~\ref{prop:EF}}

\emph{Arithmetic.} Sums, products and quotients of intervals are IEEE
operations stepped one floating-point number outward. The functions
$\log$, $\Phi$ and $\varphi$ are computed by mpmath with 40 digits at the
exact floating-point end points and stepped two numbers outward; this is
(R3) for these programs. Gradients and Hessians are obtained by
second-order forward automatic differentiation carried out on intervals, so
no derivative formula is typed by hand. The entries of $H$ are enclosed in
intervals of width about $10^{-15}$, so the statements hold for the exact
channels.

\emph{Existence and uniqueness of critical points.} Let
$\Gamma(\theta;P)=\nabla\mathcal L$ be the gradient of the Lagrangian of
Section~\ref{sec:exceptional} in the unknowns $\theta=(x,w,\lambda)$. For a
box $\mathcal B$ with midpoint $\theta_0$, an interval $\mathcal P$ of
powers, and a fixed matrix $Y\approx(\partial_\theta\Gamma(\theta_0))^{-1}$,
the Krawczyk operator is
\[
  \mathcal K=\theta_0-Y\,\Gamma(\theta_0;\mathcal P)
  +\bigl(I-Y\,\partial_\theta\Gamma(\mathcal B;\mathcal P)\bigr)(\mathcal B-\theta_0).
\]
If $\mathcal K$ lies in the interior of $\mathcal B$, then for every
$P\in\mathcal P$ the equation $\Gamma=0$ has exactly one solution in
$\mathcal B$, and the Jacobian is non-singular
there~\cite{krawczyk1969,moore1977,rump2010}.

\emph{Step} (V1). After the Krawczyk test on $[P_0,P_0+d]$ the program has
enclosures of the mass points, of $Q$, $\lambda$ and the level $c$. The
plane is then covered as follows. Beyond a radius $R$ with
$\max_y\ln(1/Q(y))-\lambda R^2<c$ nothing has to be checked. On squares
$\mathcal N_j$ around the mass points the interval Hessian of $g$ is shown
to be negative definite. The rest of the disc is treated by branch and
bound: on a box, $g$ is bounded from above by its second-order Taylor
expansion at the midpoint with an interval Hessian, and the box is bisected
until the bound is below $c$. By symmetry only a half-plane (a quadrant for
the complex channel) is searched.

\emph{Step} (V2). The interval $[P_0,P_1]$ is traversed with an adaptive
step. At each step the Krawczyk test is applied on a box around a
floating-point predictor, for all $P$ in the step; after a failed test the
step is reduced and the test repeated. Consecutive boxes are tied by a small verified box at the common end
point that is contained in both. The program records the range of the
weights and the smallest singular value of the Jacobian along the path.

\emph{Step} (V3). The rate of $\theta(P_1)$ is enclosed from above, and the
rate and the power of the competitor are enclosed directly.

For Proposition~\ref{prop:EF} only step (V1) is run, at $P_0=3$ with
$d=10^{-5}$, followed by a check that the enclosures of $Hx_1$ and $Hx_2$
have the stated sign patterns. The sign patterns for channels (A) and (B)
used in Section~\ref{sec:exceptional} were certified in the same way, in a
separate short computation.

\emph{Runs.} Table~\ref{tab:three} gives the verified numbers. The runs
took $149$\,s, $188$\,s and $2068$\,s for (A), (B) and (C). For (E) and (F)
the branch and bound used $846$ and $777$ boxes.

\subsection{The Matrix Inequality: Theorems~\ref{thm:T3}
and~\ref{thm:T4}}\label{subsec:Tproof}

\emph{Symmetry reduction.} If $v'$ is obtained from $v$ by permuting
coordinates or changing their signs, $A(v')$ is obtained from $A(v)$ by
conjugation with a permutation matrix or a diagonal matrix of signs. So let
$v_1\ge\dots\ge v_m\ge0$, and write
\[
  v=\rho\,\alpha,\qquad\alpha=\frac{(1,x_1,\dots,x_{m-1})}{\sqrt{1+\sum_kx_k^2}},
\]
with $1\ge x_1\ge\dots\ge x_{m-1}\ge0$ and $0<\rho\le R$. The vectors
$p_k=e_{k+1}-x_ke_1$ span the complement of $v$. The claim is that the
$(m-1)\times(m-1)$ matrix $\bigl(p_k^{\T}A(v)p_l\bigr)$ is positive definite
on this set of parameters.

\emph{Formulas.} Let $t_i=2\Phi(v_i)-1$ and $\varphi_i=\varphi(v_i)$. The
function $2^m\Pi_v(y)=\tfrac12\bigl[\prod_i(1+y_it_i)+\prod_i(1-y_it_i)\bigr]$
is even, so $\ln\bigl(2^m\Pi_v(y)\bigr)=\sum_Sl_Sy_S$ over the sets $S$ of
even size. Since the mean of $y_S$ under $\mathsf W_u$ is
$\prod_{i\in S}t(u_i)$, the function $\psi$ of
Section~\ref{sec:line} is
$\psi(u)=\sum_if(u_i)-\sum_{S\neq\emptyset}l_S\prod_{i\in S}t(u_i)+\mathrm{const}$,
and differentiating at $u=v$ gives
\begin{align}\label{eq:Aformulas}
  G_i&=\artanh t_i-\sum_{S\ni i}l_St_{S\setminus\{i\}},\qquad a_i=2\varphi_iG_i,\notag\\
  B_{ii}&=J_i-v_ia_i,\notag\\
  B_{ij}&=-4\varphi_i\varphi_j\sum_{S\ni i,j}l_St_{S\setminus\{i,j\}}\quad(i\neq j).
\end{align}
For $m=3$ everything is explicit. With
$m_i=1+t_jt_k-t_it_j-t_it_k$ for $\{i,j,k\}=\{1,2,3\}$, the identity
$(1+\sum_{i<j}t_it_j)\,m_k-m_im_j=4t_it_j(1-t_k^2)$ gives
\[
  l_{ij}=\frac14\ln(1+x_{ij}),\qquad x_{ij}=\frac{4t_it_j(1-t_k^2)}{m_im_j}.
\]
For $v_i\ge0$ one has $G_i\ge0$, because
$a_i=\varphi_i\,\mathbb E[\mathsf s(y_i=-1)-\mathsf s(y_i=+1)]$ and
$\mathsf s$ decreases when $y_i$ changes from $-1$ to $+1$; and the sums
$\sum_{S\ni i,j}l_St_{S\setminus\{i,j\}}$ are non-negative
by~\eqref{eq:supermod}, applied to $Q=\Pi_v$. The programs use both signs
to tighten enclosures.

\emph{A form without cancellation near $v=0$.} As $\rho\to0$ the matrix
$A(v)$ tends to $0$ like $\rho^2$: for unit $b\perp v$ and $m=3$,
\begin{multline}\label{eq:bracket}
  \lim_{\rho\to0}\frac{b^{\T}A(\rho\alpha)b}{\rho^2}
  =\frac4{\pi^2}(1-S_4)+4c_4S_4\\-\Bigl(12c_4-\frac4{\pi^2}\Bigr)S_{22},
\end{multline}
with $S_4=\sum_i\alpha_i^4$ and $S_{22}=\sum_i\alpha_i^2b_i^2$. Since
$S_4+S_{22}\le1$ and $S_{22}\le1/2$, the right-hand side is at least
$4/\pi^2-4c_4=0.1159\ldots>0$. To evaluate $A(v)/\rho^2$ down to $\rho=0$
the programs use, for $u_i=\rho\alpha_i$, the even analytic functions
$\tau(u)=t(u)/u$, $E(u)=2F'(u^2)$,
$\widetilde J(u)=(2/\pi-J(u))/u^2$ and $\widetilde E(u)=(2/\pi-E(u))/u^2$,
each written in a form in which no difference of nearly equal numbers
occurs. For $m=3$, with $\hat l_{ij}=l_{ij}/\rho^2$,
$\kappa_i=\sum_{j\neq i}\hat l_{ij}\alpha_j\tau(u_j)$ and
$c_0=\sum_k\alpha_k^4\widetilde E(u_k)+2\sum_k\alpha_k\varphi_k\kappa_k$,
\begin{align*}
  \frac{A_{ii}}{\rho^2}&=c_0-\alpha_i^2\bigl(\widetilde J(u_i)+E(u_i)\bigr)+2\rho^2\alpha_i\varphi_i\kappa_i,\\
  \frac{A_{ij}}{\rho^2}&=-4\hat l_{ij}\varphi_i\varphi_j ;
\end{align*}
this follows from~\eqref{eq:Aformulas} and $\sum_k\alpha_k^2=1$. For general
$m$ the same is done with $\ln(1+\varepsilon)=\varepsilon-\varepsilon^2\omega(\varepsilon)$,
$\omega(\varepsilon)=\int_0^1(1-r)(1+r\varepsilon)^{-2}dr$, applied to
$\varepsilon(y)=2^m\Pi_v(y)-1$. This \emph{reduced form} is used for
$\rho\le1$ and the \emph{direct form}~\eqref{eq:Aformulas} for $\rho\ge1$.

\emph{Enclosures.} The set of parameters is cut into boxes. Functions of
one variable are enclosed on an interval from their values at its end
points, using monotonicity: for $u\ge0$, the functions $e^{-u^2/2}$,
$\tau(u)$, $(1-e^{-w})/w$ and $1-t(u)^2$ are decreasing, $t(u)$ and
$(\artanh t-t)/t^3$ are increasing, and $E(u)=2F'(u^2)$ is decreasing by
Lemma~\ref{lem:Fconcave}. The numbers $2^m\Pi_v(y)$ and their partial
derivatives are affine in each $t_k$, so their ranges over a box are
attained at vertices. The error function is not taken from a library:
$t(u)$ is computed from the alternating series
$\tau(u)/\tau(0)=\sum_k(-1)^k(u^2/2)^k/(k!\,(2k+1))$ with $70$ terms in
interval arithmetic plus the first omitted term as a bound for the tail
(the program checks $u\le4.6$). The functions $\exp$, $\log$,
$\log(1+x)$ and $e^x-1$ are those of NumPy with the result widened by a
relative $10^{-14}$, that is, about $45$ units in the last place. This is
assumption (R3) for these programs: we know of no proved bound for these
library functions. On the platform used, the largest error we observed in
$40\,000$ random arguments per function, against $34$-digit values, was
$0.68$ units in the last place.

\emph{Acceptance test.} From the interval matrix
$\bigl(p_k^{\T}Ap_l\bigr)$ the program forms a congruent interval matrix,
with a fixed invertible matrix chosen from the midpoint (a rotation for
$m=3$, an approximate eigenvector matrix in general). A box is accepted if
this matrix is positive definite for a reason that holds for every matrix
in the enclosure: for size $2$, positive lower bounds $c_{11},c_{22}$ of
the diagonal entries with $c_{11}c_{22}$ above the square of the upper
bound of the off-diagonal entry; in general, strict diagonal dominance
with positive diagonal. A box that is not accepted is bisected. The run
ends when no box is left.

\emph{Two programs.} The first program (\texttt{t3\_iv.py}) is written for
$m=3$ with the closed formulas. The second (\texttt{tm\_iv.py}) works for
any $m$ from~\eqref{eq:Aformulas}, tabulates the functions of one variable
once at the points $k\,2^{-13}$, and for $\rho\ge1$ uses the mean-value form
$\varpi(p)\in\varpi(c)+\sum_k\partial_k\varpi(\text{box})\,[-r_k,r_k]$, with
the partial derivatives enclosed on the whole box by forward automatic
differentiation in interval arithmetic. The two programs share the interval
arithmetic and the series for $\erf$, but not the formulas for $A(v)$.

\begin{IEEEproof}[Proof of Theorem~\ref{thm:T3}]
The first program accepts all boxes for
$0\le\rho\le\rho_{\max}$, where $\rho_{\max}$ is the double-precision number
nearest to $3.05$ (it exceeds $3.04$): $19\,864$ boxes in the reduced form
on $[0,1]$, and $108\,622$, $50\,714$, $42\,983$ and $77\,563$ boxes in the
direct form on $[1,1.5]$, $[1.5,2]$, $[2,2.5]$ and $[2.5,\rho_{\max}]$;
$299\,746$ boxes in all. The second program proves the same statement with
$78\,726$ boxes.
\end{IEEEproof}

\begin{IEEEproof}[Proof of Theorem~\ref{thm:T4}]
The second program accepts all boxes for $0\le\rho\le\rho_{\max}$, where
$\rho_{\max}$ is the double-precision number nearest to $4.31$ (it exceeds
$4.30$). Table~\ref{tab:T4} gives the numbers of boxes.
\end{IEEEproof}

\begin{table}[t]
\caption{Boxes in the proof of Theorem~\ref{thm:T4}}\label{tab:T4}
\centering
\begin{tabular}{@{}llr@{}}
\toprule
$\rho$ & form & boxes\\
\midrule
$0$ to $0.5$ & reduced, plain intervals & $1\,363\,222$\\
$0.5$ to $1$ & reduced, plain intervals & $13\,096\,958$\\
$1$ to $2$ & direct, mean-value form & $856\,262$\\
$2$ to $3$ & direct, mean-value form & $1\,265\,464$\\
$3$ to $4$ & direct, mean-value form & $2\,247\,973$\\
$4$ to $4.31$ & direct, mean-value form & $1\,637\,798$\\
\midrule
total & & $20\,467\,677$\\
\bottomrule
\end{tabular}
\end{table}

\emph{Checks that are not part of the proofs.} (i) The formulas for
$\mathbf a$ and $B$ in~\eqref{eq:Adef} were compared with finite
differences of $\psi$ in $50$-digit arithmetic at a test point. (ii) At $500$ random points
the $3000$ interval entries computed by the first program, and at random
points and small boxes the $2250$ ($m=3$) and $3900$ ($m=4$) interval
entries computed by the three evaluators of the second program, all contain
the values obtained from the definition~\eqref{eq:Adef} in high-precision
arithmetic. (iii) The two programs for $m=3$ agree in their conclusion.

\emph{Five outputs.} The same method would need the ball
$\norm v\le5.55$ in five variables. Extrapolating from $m=3$ and $m=4$ this
is of the order of $10^9$ to $10^{10}$ boxes. We have not attempted it.

%% file: sec09b_computer.tex
\subsection{The One-Variable Inequality of
Proposition~\ref{prop:row}}

Inequality~\eqref{eq:P} is equivalent to two inequalities, one with
$\Lambda_0$ and one with $\Lambda_{\mathrm m}$ in place of the maximum. Both
are proved for $0<v\le9$ and $\theta=0.85$ by a third program
(\texttt{probe\_row\_iv.py}), in the interval arithmetic of mpmath with 30
digits. On $[0.5,9]$ the functions are evaluated directly on $2157$
intervals. On $(0,0.5]$ both sides of~\eqref{eq:P} vanish at $v=0$, and
the quotient is evaluated through truncated polynomial models in $v^2$ with
rigorous remainder bounds, on $4000$ intervals. The largest value of
$\theta$ for which~\eqref{eq:P} is needed is about $0.81$, near $v=0.9$
(a floating-point observation), so the constant $0.85$ leaves a visible
margin. The range $v\ge9$ is covered by the estimate by hand in the proof
of Proposition~\ref{prop:row}.

\subsection{Certified Constants}\label{subsec:certconst}

Three small facts used in the proofs were certified by a separate script
(\texttt{certify\_constants.py}, supplied with this paper), which uses exact
rational arithmetic and the interval arithmetic of mpmath.
\begin{itemize}
\item \emph{Lemma~\ref{lem:Fj}.} The coefficients $F_1,\dots,F_8$ are
computed as exact polynomials in $1/\pi$ with rational coefficients, and
each is enclosed with a rational enclosure of $\pi$ obtained from Machin's
formula. None of the enclosures contains $0$, and the signs alternate. For
example
\[
  F_5=\frac{83}{37800\,\pi}-\frac{76}{2835\,\pi^2}+\frac{34}{225\,\pi^3}-\frac{8}{21\,\pi^4}+\frac{16}{45\,\pi^5}.
\]
\item \emph{Inequality~\eqref{eq:124}.} The difference $2F(1.24^2)-\ln2$
lies between $0.0106865624$ and $0.0106865625$.
\item \emph{Sign patterns.} For channels (A) and (B) the signs of $Hx$ are
constant on the squares $\mathcal N_j$ of step (V1), and equal to those
stated in Section~\ref{sec:exceptional}.
\end{itemize}
The same script confirms that
$1.24\sqrt6<3.04$ and $1.24\sqrt{12}<4.30$, and that the double-precision
numbers nearest to $3.05$ and $4.31$ exceed $3.04$ and $4.30$.

%% file: sec11_tested.tex
\section{Statements Supported by Computation Only}\label{sec:tested}

\noindent\fbox{\parbox{0.96\columnwidth}{\textbf{Nothing in this section is
proved, and no result of Sections~\ref{sec:model}--\ref{sec:computer} or
of Section~\ref{sec:positive} depends on it.} The numbers are
floating-point results of exploratory
programs: a solver for the capacity with a posteriori upper and lower
bounds, and random tests of inequalities. They are evidence, not
proofs.}}

\medskip
We collect these statements for two reasons: they are what the open
problems of Section~\ref{sec:open} are distilled from, and several of them
tell where a proof must \emph{not} be sought.

\subsection{The Low-Power Optimum in the Exceptional Set}

For the channels of Theorem~\ref{thm:three} the solver finds, at low power,
two groups of points with a free weight: for (A), two pairs with different
radii and point weights $0.23$ and $0.27$ for $P$ between $0.1$ and $1.5$;
for (C), two quadruples with point weights $0.114$ and $0.136$. For $12$
random planar channels with $H^{\T}H=I$ and $3$ to $6$ rows, the optimum at
$P=0.02$ and $P=0.1$ is two pairs with unequal weights, at angles $88^\circ$
to $95^\circ$ apart. A formal fourth-order expansion predicts the ratio of
the squared radii of the two pairs from the function
$k(\theta)=\sum_i(h_i\cdot\omega_\theta)^4$, and the computed ratios agree
with it to three digits.

\emph{Unproved statement.} For a planar channel with $H^{\T}H=s^2I$ such
that $k$ is not the square of a function
$a+b\cos2\theta+c\sin2\theta$, the capacity-achieving input at low power is
unique and consists of two pairs. A proof would turn
Theorem~\ref{thm:threerowsfinal} into an unconditional theorem for these
channels with three rows.

\subsection{Degenerations Never Occur}

Consider the statements
\begin{enumerate}
\item[(D)] no degeneration of the low-power shape of $H$ ever achieves
capacity;
\item[(L)] no input carried by a single line through the origin achieves
capacity at any $P>0$.
\end{enumerate}
By Corollary~\ref{cor:consequences}(i), if the low-power optimum of $H$ is
the only capacity-achieving input of its shape on an interval of powers and
has fewer than $e^{\sup C}$ mass points, then (D) implies that $H$ has no
exact expression. For two pairs at low power, (D) is (L). Theorems~\ref{thm:nopair3}
and~\ref{thm:nopair4} and Proposition~\ref{prop:zerosymbol} are the proved
parts of (L).

\emph{Evidence.} Table~\ref{tab:line} compares the capacity of channels (A)
and (B) with the best rate of any one-line input. The gap grows from about
$0.05P^2$ to $0.08P^2$ bits at low power to more than one bit. For $42$
random planar channels with $H^{\T}H=I$ and $3$, $4$ or $5$ rows, three
directions each and nine powers from $0.05$ to $40$ ($1134$ cases), the best
one-line input always violated the optimality condition somewhere in the
plane; the smallest violation was $0.065\min(P^2,1)$ nats.

\begin{table}[t]
\caption{Capacity and best one-line rate (bits; floating-point values, not
certified)}\label{tab:line}
\centering
\begin{tabular}{@{}rcccc@{}}
\toprule
 & \multicolumn{2}{c}{channel (A)} & \multicolumn{2}{c}{channel (B)}\\
$P$ & $C$ & best line & $C$ & best line\\
\midrule
$0.05$ & $0.028798$ & $0.028599$ & $0.022817$ & $0.022696$\\
$1$ & $0.487116$ & $0.431173$ & $0.406331$ & $0.367442$\\
$6$ & $1.531317$ & $0.996142$ & $1.458050$ & $0.940692$\\
$40$ & $2.533269$ & $1.247188$ & $2.252466$ & $1.247076$\\
\bottomrule
\end{tabular}
\end{table}

\emph{The number of mass points is not monotone.} In channel (B) the
optimal input has two pairs for $P\le11.5$, three for $12\le P\le18.5$,
four for $19\le P\le23$, and three again for $P\ge23.5$ (checked up to
$P=80$). So mass points do disappear as the power grows, and (D) has to be
a statement about the low-power shape, not about monotonicity.

\subsection{The Matrix Inequality}

\emph{$(\mathrm T_m)$ for all $m$ and all $v$.} On a grid of $421$
directions and $17$ radii from $0.02$ to $8$ for $m=3$, and for random
directions with $m=2,\dots,10$, the smallest eigenvalue of $A(v)$ on the
complement of $v$ was positive. For each radius the minimum over the
directions was attained at two equal outputs, $v=\rho(1,1,0,\dots,0)/\sqrt2$
with $b=(1,-1,0,\dots,0)/\sqrt2$. There the form has the closed expression
\begin{multline}\label{eq:erho}
  e(\rho)=J-\Bigl(a+\frac1a\Bigr)\varphi\,\bigl(L-2t\artanh t^2\bigr)\\
  +4\varphi^2\artanh t^2,\qquad a=\frac\rho{\sqrt2},
\end{multline}
with $t=2\Phi(a)-1$, $\varphi=\varphi(a)$, $L=L(a)$ and $J=J(a)$; it follows
from~\eqref{eq:Aformulas} for $m=2$. Table~\ref{tab:erho} gives some
values: $e$ is positive, behaves like $0.116\,\rho^2$ at low power, and
decays like a Gaussian tail.

\emph{Unproved statement.} For every $m$ and every $v\neq0$, the smallest
eigenvalue of $A(v)$ on the complement of $v$ is at least $e(\norm v)$. This
would prove $(\mathrm T_m)$ for all $m$, and hence extend
Theorems~\ref{thm:nopair3} and~\ref{thm:nopair4} to any number of rows.

\begin{table}[t]
\caption{The function $e(\rho)$ of~\eqref{eq:erho} (floating-point values)}\label{tab:erho}
\centering
\begin{tabular}{@{}cccccc@{}}
\toprule
$\rho$ & $0.1$ & $0.5$ & $1$ & $1.5$ & $2$\\
$e(\rho)$ & $1.15\!\times\!10^{-3}$ & $0.025$ & $0.067$ & $0.084$ & $0.073$\\
\midrule
$\rho$ & $3$ & $4$ & $6$ & $8$ & \\
$e(\rho)$ & $0.030$ & $6.8\!\times\!10^{-3}$ & $6.7\!\times\!10^{-5}$ & $8.0\!\times\!10^{-8}$ & \\
\bottomrule
\end{tabular}
\end{table}

\emph{All one-line inputs.} Let $\alpha$ be a unit vector of $\R^m$ and
$\mu=\sum_jw_j\delta_{r_j\alpha}$ a capacity-achieving input of the real
single-input channel with column $\alpha$, with output law $Q$ and
multiplier $\lambda$. Statement (T-line): the matrix
$\sum_jw_j\operatorname{Hess}_uD(\mathsf W_u\Vert Q)|_{u=r_j\alpha}-2\lambda I$
is positive definite on the complement of $\alpha$. For a single pair this
is $(\mathrm T_m)$. By the argument of
Proposition~\ref{prop:singlepairs}, (T-line) for $m$ implies (L) for every
real channel with $m$ rows and a repeated largest singular value. It held
in $1680$ cases with $m=2,\dots,6$ and powers from $0.02$ to $60$; the
smallest eigenvalue, divided by $\min(P,1)$, was at least $0.067$.

\emph{Weighted statements.} $(\mathrm T_m^w)$ held in $20\,500$ random
cases with $m=2,\dots,5$; (C2) and (C3) in $20\,000$ random cases for each
of $m=2,3,4$; (W) in $90\,000$ random cases with up to $6$ outputs. In
$67\,300$ further cases with up to $12$ outputs and $\norm v\le7$, the
smallest eigenvalue of $\mathcal M-cI$ was never below
$0.28\min_i(J_i-c)$ for $c=\max_i\epsilon_i$, and the rows of (R) held with
at least $0.187\,(J_i-c)x_i$ to spare. Equal weights were always the worst
case. Hypotheses (H1) and (H2) of Proposition~\ref{prop:conditional} hold
on grids with amplitudes up to $1$; the ratio of the two sides of (H2) is
at most $0.925$ there, and it reaches $1.12$ when amplitudes up to $1.2$
are allowed, so that route stops between these amplitudes.

\subsection{Where Proofs Must Not Be Sought}

\emph{The zero symbol for four or more rows.} The proof of
Proposition~\ref{prop:zerosymbol} would extend to multiplicity two if
$\widehat Q$ had only one positive eigenvalue. For a pair with the zero
symbol and $m=4$ to $8$ a search finds a second positive eigenvalue, up to
$0.7\%$ of the largest. So a different argument is needed.

\emph{``No prior is the worst case'' for two outputs.}
Inequality~\eqref{eq:noprior} has no analogue for the two-output quantity
$m_2(T)$: the ratio $|m_2(T)|/G_2(T)$ exceeds its value at $T=0$ by a factor
$1.2$ at amplitudes $(2,2)$, $2.0$ at $(3,3)$ and $4.7$ at $(5,5)$.

\emph{Pairs alone.} On the complement of $v$ the form $b^{\T}(B_w-cI)b$
has a unique representation as a combination of the squares
$(b_i/v_i-b_j/v_j)^2$. For $m\ge3$ some of its coefficients are negative in
a small fraction of random cases, so there is no proof of
$(\mathrm T_m)$ by pairs of outputs alone.

\subsection{Numerical Illustrations of the Proved Results}

The low-power propositions were compared with the solver, whose bounds were
at most $1.5\times10^{-7}$ bits apart. For ten random real matrices
($2\times2$ to $4\times2$) the optimum at small $P$ was a pair within
$10^{-6}$ of the top singular direction
(Proposition~\ref{prop:lowreal}). For ten random complex matrices it was one
quadruple at the angle predicted by~\eqref{eq:A4theta}
(Proposition~\ref{prop:lowcomplex}). For three rows at $60^\circ$ the
optimum at $P=0.3$ and $P=1$ was $6$-PSK on the row directions, and for the
complex channel $(1,e^{\jj\pi/4})^{\T}$ it was $8$-PSK at
$22.5^\circ+45^\circ k$, as the signs of $F_3Z_6$ and $F_4Z_8$ predict
(Proposition~\ref{prop:lowplanar}).

\subsection{A Breakpoint Seen Numerically}\label{subsec:breakpointnum}

Theorem~\ref{thm:local} describes the capacity near a breakpoint. Here is
what a computation shows for the real single-input channel with two receive
antennas of gain one, $H=(1,1)^{\T}$. For this channel a breakpoint exists
by Theorem~\ref{thm:real}, and $P_{\mathrm{sat}}=\infty$ by
Proposition~\ref{prop:strict}(ii). Let $\iota(P)$ be the rate of the pair
$\pm\sqrt P$ and $Q$ its output law. The following numbers were computed
in $40$-digit floating-point arithmetic with the script
\texttt{check\_positive\_section.py}, supplied with this paper. The
certificate of Lemma~\ref{lem:duality}(ii) was checked only on the grid
$x=k/200$, $0\le k\le2000$, and only up to $10^{-20}$, the accuracy of the
optimization.
\begin{itemize}
\item The equation $D(W_0\Vert Q)=\iota(P)-P\iota'(P)$, which says that the
optimality function of the pair reaches its level at $x=0$, has the root
$P_{\mathrm c}\approx2.05376$. For $P=0.5$, $1$, $2$ and $2.05$ the pair
satisfies the certificate on the grid.
\item For $P=P_{\mathrm c}+\delta$ with $\delta=0.0125$, $0.1$, $0.4$ and
$0.9$, the best input of the form $\{0,\pm a\}$ satisfies the certificate
on the grid. The weight of the zero symbol is about $0.25\,\delta$ for
small $\delta$.
\item For these inputs the rate exceeds $\iota(P)$ by about
$0.0117\,\delta^2$ nats for small $\delta$: the quotient by $\delta^2$ is
$0.01167$ at $\delta=0.0125$ and extrapolates to $0.01173$, and the
exponent estimated from $\delta=0.025$ and $\delta=0.0125$ is $1.992$.
\end{itemize}
So at $P_{\mathrm c}$ the capacity is continuously differentiable, as
Theorem~\ref{thm:local}(a) says, and its second derivative jumps from
about $-0.0777$ to about $-0.0543$ (in nats): in~\eqref{eq:puiseux},
$d=1$ and $a_2^{+}-a_2^{-}\approx0.0117$. Numerically this is a
breakpoint of order two. The multiplier computed
from~\eqref{eq:gradient} at the mass point
$a$ agreed with a difference quotient of the computed capacity to nine
digits.

\emph{A formula with two cases.} The same script tests the hypothesis of
Theorem~\ref{thm:cases} for this channel, at $120$ powers in
$[0.01,P_{\mathrm c})$ with $\ln P$ equally spaced, and $160$ powers in
$(P_{\mathrm c},60]$ with $\ln(P-P_{\mathrm c})$ equally spaced. Below
$P_{\mathrm c}$ it uses the pair; above, the input $\{0,\pm a\}$ obtained
by following the solutions of~\eqref{eq:kktsys} from $P_{\mathrm c}$ with
Newton's method.
\begin{itemize}
\item On the grid $x=k/500\le\max(8,2a+8)$, in double precision, the
maximum points of $g_P$ are the mass points, and $g_P\le c_P$ up to
$3\times10^{-16}$; at $P=20$, $30$, $40$ and $60$ the same check on the
grid $x=k/100$ in $40$-digit arithmetic gives $g_P\le c_P$ up to
$2\times10^{-33}$.
\item At every mass point $g_P''<0$. On the pair branch $g_P''(\pm a)$
lies between $-0.32$ and $-0.011$, the latter at $P=0.01$; it tends to $0$
with $P$. On the other branch $g_P''(0)$ lies between $-0.49$ and $-0.073$,
and $g_P''(\pm a)$ between $-0.22$ and $-9\times10^{-4}$ for $P\le20$. Just
below $P_{\mathrm c}$ the point $0$ is already a local maximum point of
$g_P$, with $g_P''(0)\approx-0.0725$.
\item The Jacobian of~\eqref{eq:kktsys}, by central differences, has
smallest singular value between $2.2\times10^{-4}$ (at $P=0.01$) and
$0.23$ on the pair branch, and above $9\times10^{-4}$ on the other branch
for $P\le20$. Beyond, it decays together with $g_P''(a)$ and $C'(P)$, to
about $4\times10^{-13}$ at $P=60$, where $C'(P)\approx3\times10^{-15}$.
\item At $P=0.5$, $2.05$, $2.0538$, $3$ and $10$ the derivative of the
branch given by the implicit function theorem agreed with central
difference quotients to a relative $2\times10^{-22}$; its multiplier
component gives $C''=-0.0780$ at $P=2.05$ and $C''=-0.0543$ at
$P=2.0538$, as above.
\end{itemize}
So, numerically, none of these powers lies in the set $\Sigma$ of
Theorem~\ref{thm:cases}, and on $[0.01,60]$ the capacity appears to have a
formula with two cases: the rate $\iota(P)$ of the pair for
$P\le P_{\mathrm c}$, and for $P>P_{\mathrm c}$ the rate of the branch of
solutions of~\eqref{eq:kktsys} with three mass points that starts at the
pair together with a zero symbol of weight $0$. At $P=60$ the computed
weight of the zero symbol is $2/17$ to eight digits, the value that
maximizes the limit rate in the proof of Lemma~\ref{lem:highpower}.

%% file: sec11b_positive.tex
\section{The Positive Counterpart: Analyticity Outside Finitely Many Powers}\label{sec:positive}

The main theorems say that $C(H,\cdot)$ is almost never real-analytic on all
of $(0,\infty)$. This section proves the counterpart: for every channel
matrix, analyticity fails at finitely many powers only, and at these powers
the capacity is still continuously differentiable. We call a power $P_1>0$
a \emph{breakpoint} of $H$ if $C(H,\cdot)$ is not real-analytic in any
neighbourhood of $P_1$. Section~\ref{subsec:cases} shows that the
capacity has a formula with finitely many cases, each given by one
implicit equation, unless the capacity-achieving inputs are degenerate on
a whole interval of powers. The proofs use Section~\ref{sec:prelim},
Propositions~\ref{prop:lowreal}--\ref{prop:lowplanar} (only for
Propositions~\ref{prop:lowpower2}(ii) and~\ref{prop:lowcases}), and two
theorems on definable sets that are quoted in
Section~\ref{subsec:definable}. Nothing in this section is
computer-assisted, and nothing depends on Section~\ref{sec:tested}. The
existence of a formula with finitely many cases depends on a hypothesis
that we can verify only at low power (Theorem~\ref{thm:cases}). What we
could not prove is listed in Section~\ref{subsec:notproved}.

\subsection{Statements}

Let $H\in\R^{m\times n}$; for a complex channel, $H$ is its real model. The
\emph{saturation power} of $H$ is
\begin{equation}\label{eq:Psat}
  P_{\mathrm{sat}}=\sup\bigl\{P>0:\ C(P)<\sup\nolimits_pC(p)\bigr\}\in(0,\infty].
\end{equation}
So $C(P)<\sup C$ for $P<P_{\mathrm{sat}}$, and if
$P_{\mathrm{sat}}<\infty$, then $C$ is constant on
$[P_{\mathrm{sat}},\infty)$.

\begin{theorem}[Finitely many breakpoints]\label{thm:finite}
For all $m$ and $n$ there is a number $\mathcal N(m,n)$ such that every
$H\in\R^{m\times n}$ has at most $\mathcal N(m,n)$ breakpoints. In
particular, $C(H,\cdot)$ is real-analytic on $(0,P_0)$ and on
$(P_\infty,\infty)$ for some $0<P_0\le P_\infty<\infty$.
\end{theorem}

For a complex channel with $m$ receive and $n$ transmit antennas the bound
is $\mathcal N(2m,2n)$. The proof is not constructive: it gives no value
for $\mathcal N(m,n)$. Together with
Theorems~\ref{thm:real}--\ref{thm:planar}: every channel covered by these
theorems, other than those with $HH^{\T}=gI_m$, has at least one
breakpoint, and only finitely many.

\begin{theorem}[Local form]\label{thm:local}
Let $H$ be any channel matrix.
\begin{enumerate}
\item[\textup{(a)}] $C$ is continuously differentiable on $(0,\infty)$.
Moreover $C'>0$ on $(0,P_{\mathrm{sat}})$, $C'=0$ on
$[P_{\mathrm{sat}},\infty)$, and $C'(P)\to s_1^2/\pi$ as $P\to0$.
\item[\textup{(b)}] For every $b\in(0,P_{\mathrm{sat}})$ the restriction of
$C$ to $(0,b]$ is finitely subanalytic
$($Section~\textup{\ref{subsec:definable})}.
\item[\textup{(c)}] For every $P_1\in(0,P_{\mathrm{sat}})$ there are an
integer $d\ge1$, a number $\epsilon>0$ and real numbers $a_k^{+},a_k^{-}$
such that, for $0\le t<\epsilon$,
\begin{equation}\label{eq:puiseux}
  C(P_1\pm t)=C(P_1)\pm C'(P_1)\,t+\sum_{k=d+1}^{\infty}a_k^{\pm}\,t^{k/d},
\end{equation}
and both series converge. For $P_1=0$ the same holds with the upper sign,
with $C(0)=0$, and with $s_1^2/\pi$ in place of $C'(P_1)$.
\item[\textup{(d)}] $C$ is real-analytic at a point
$P_1\in(0,P_{\mathrm{sat}})$ if and only if it is infinitely differentiable
in a neighbourhood of $P_1$.
\end{enumerate}
\end{theorem}

By (a) the graph of the capacity has no corner. By (c) and (d), a
breakpoint $P_1<P_{\mathrm{sat}}$ has an \emph{order}: the least integer
$\kappa\ge2$ such that $C$ is not $\kappa$ times continuously
differentiable near $P_1$. On each side of $P_1$ the capacity is given by
a convergent series in powers of $t^{1/d}$, and at a breakpoint the two
series do not fit together to one power series in $P-P_1$. A capacity
that is continuously differentiable while its second derivative jumps is
known for the scalar Gaussian channel with a peak-amplitude
constraint~\cite{fan2026,ugolini2026}; a numerical example of this kind
for the channel studied here is in Section~\ref{sec:tested}. Parts (b) and
(c) also show,
by subanalytic geometry alone, that the breakpoints are isolated in
$(0,P_{\mathrm{sat}})$ and do not accumulate at $0$.
Theorem~\ref{thm:finite} is needed to exclude accumulation at
$P_{\mathrm{sat}}$ or at infinity, and for the bound that does not depend
on $H$.

If $P_{\mathrm{sat}}<\infty$, then $P_{\mathrm{sat}}$ is the largest
breakpoint, $C'(P_{\mathrm{sat}})=0$, and (b) to (d) say nothing about $C$
to the left of $P_{\mathrm{sat}}$. We do not know whether this case occurs.
It does not in the following cases.

\begin{proposition}[No saturation]\label{prop:strict}
$P_{\mathrm{sat}}=\infty$, that is, $C(P)<\sup C$ for every $P$, in each of
the following cases:
\begin{enumerate}
\item[\textup{(i)}] some row of $H$ is not a linear combination of the
other rows; for instance, the rows of $H$ are linearly independent;
\item[\textup{(ii)}] $H$ has rank one;
\item[\textup{(iii)}] $H$ has a block partition in which every block
satisfies \textup{(i)} or \textup{(ii)}.
\end{enumerate}
\end{proposition}

Case (i) contains every complex channel whose rows are linearly independent
over $\CC$; case (iii) contains the row-aligned channels of
Section~\ref{sec:model}. Not covered is, for example, a typical complex
single-input channel with two or more receive antennas: its real model has
rank $2$ and at least four rows, and rows that belong to different antennas
are neither parallel nor orthogonal.

\subsection{Two Theorems on Definable Sets}\label{subsec:definable}

A \emph{structure} on the real field is a sequence
$\mathcal S=(\mathcal S_k)_{k\ge1}$ in which $\mathcal S_k$ is a Boolean
algebra of subsets of $\R^k$ that contains the semialgebraic sets, and which
is closed under Cartesian products and under projections
$\R^{k+1}\to\R^k$. It is \emph{o-minimal} if every set in $\mathcal S_1$ is
a finite union of points and intervals. A set is \emph{definable} in
$\mathcal S$ if it belongs to some $\mathcal S_k$, and a function if its
graph does. A set or function described by a first-order formula, built
from definable sets and functions with ``and'', ``or'', ``not'' and
quantifiers over real variables, is definable; in particular suprema over
definable families, compositions and inverses of definable functions are
definable~\cite{vandendries1996}.

\emph{Cells} are defined by induction, relative to the order of the
coordinates. The cells in $\R$ are the points and the open intervals. A
cell in $\R^{k+1}$ is either the graph of a definable real-analytic
function on a cell $\mathcal D$ in $\R^k$, or a set
$\{(z,t):z\in\mathcal D,\ \alpha(z)<t<\beta(z)\}$, where each of
$\alpha<\beta$ is a definable real-analytic function on $\mathcal D$ or one
of the constants $\pm\infty$. Cells are real-analytic submanifolds.
$\mathcal S$ \emph{has analytic cell decomposition} if for every definable
function $\Lambda\colon\mathcal A\to\R$, $\mathcal A\subseteq\R^{k+1}$,
there is a partition of $\R^{k+1}$ into finitely many cells such that
$\mathcal A$ is a union of cells and $\Lambda$ is real-analytic on each
cell contained in $\mathcal A$~\cite[4.2]{vandendries1996}. For $k=0$ this
says that a definable function on an interval is real-analytic outside a
finite set.

A subset $X$ of $\R^k$ is \emph{finitely subanalytic} if its image under
the map $(x_i)\mapsto\bigl(x_i/\sqrt{1+x_i^2}\bigr)$ is a subanalytic
subset of $\R^k$.

\begin{theorem}[van den Dries~\cite{vandendries1986}]\label{thm:vdd}
\begin{enumerate}
\item[\textup{(i)}] The finitely subanalytic sets form an o-minimal
structure on the real field.
\item[\textup{(ii)}] If $\varpi$ is a real-analytic function on an open
subset of $\R^k$ and $X$ is a compact semialgebraic subset of its domain,
then the restriction of $\varpi$ to $X$ is finitely subanalytic.
\item[\textup{(iii)}] If $g\colon(0,\epsilon)\to\R$ is finitely
subanalytic and $g(t)\to0$ as $t\to0$, then there are an integer $k\ge1$
and real numbers $c_1,c_2,\dots$ such that
$g(t)=\sum_{j\ge1}c_jt^{j/k}$ for all sufficiently small $t>0$, the series
being convergent.
\end{enumerate}
\end{theorem}

Part (i) rests on Gabrielov's theorem that the complement of a subanalytic
set is subanalytic~\cite{gabrielov1968}. Part (iii) is the Puiseux
expansion in the proof of the polynomial growth property
in~\cite{vandendries1986}.

\begin{theorem}[Speissegger~\cite{speissegger1999}; Lion and
Speissegger~\cite{lion2000}]\label{thm:pfaff}
There is an o-minimal structure $\mathcal S_{\mathrm{Pf}}$ on the real
field with the following properties.
\begin{enumerate}
\item[\textup{(i)}] The functions $\exp\colon\R\to\R$ and
$\Phi\colon\R\to\R$ are definable in $\mathcal S_{\mathrm{Pf}}$.
\item[\textup{(ii)}] $\mathcal S_{\mathrm{Pf}}$ has analytic cell
decomposition.
\end{enumerate}
\end{theorem}

\emph{Sources.} Let $\R_{\mathrm{an},\exp}$ be the structure generated by
the restricted analytic functions and $\exp$. It is o-minimal and has
analytic cell
decomposition~\cite{vandendries1994},~\cite[2.5, 4.2]{vandendries1996}.
Take for $\mathcal S_{\mathrm{Pf}}$ its Pfaffian closure. The Pfaffian
closure of an o-minimal structure on the real field is an o-minimal
structure that contains the given one, and in which the antiderivatives of
continuous definable functions on open intervals are
definable~\cite{speissegger1999}; this gives (i), because $\Phi$ is an
antiderivative of $\varphi$, which is definable from $\exp$. The Pfaffian
closure has analytic cell decomposition if the given structure
has~\cite{lion2000}; this gives (ii). We also use two facts that hold
in every o-minimal structure on the real field: a definable function on an
interval is monotone near each end of the
interval~\cite[4.1]{vandendries1996}, and a definable set
$\mathcal A\subseteq\R^{k+l}$ contains the graph of a definable map from
its projection on $\R^k$ to $\R^l$ (definable
choice~\cite[4.5]{vandendries1996}).

\begin{remark}[Why this structure]\label{rem:whypfaff}
The function $\Phi$ is a Pfaffian function: $\Phi'=\varphi$ and
$\varphi'(u)=-u\varphi(u)$. Wilkie proved that the real field with all
Pfaffian functions that are defined on the whole space is
o-minimal~\cite{wilkie1999}, and the capacity is already definable there,
by~\eqref{eq:finitedim} below. O-minimality alone gives, for every $k$,
that $C$ is $k$ times continuously differentiable outside a finite
set~\cite[4.1]{vandendries1996}. It does not give analyticity: there are
o-minimal structures without analytic cell
decomposition~\cite{rolin2003}. This is why we need
Theorem~\ref{thm:pfaff}(ii). The better-known structure
$\R_{\mathrm{an},\exp}$ cannot be used directly, because the error function
is not definable in it~\cite{vandendries1997}.
\end{remark}

\subsection{The Derivative of the Capacity}

\begin{lemma}[Derivative and multiplier]\label{lem:deriv}
$C$ is continuously differentiable on $(0,\infty)$, and for $P>0$ the only
number $\lambda$ as in Lemma~\ref{lem:duality}\textup{(iii)} is
$\lambda=C'(P)$. If $\mu$ achieves capacity at power $P$ and $x_0$ lies in
the support of $\mu$, then
\begin{equation}\label{eq:gradient}
  \nabla_xD(W_x\Vert Q_P)\big|_{x=x_0}=2\,C'(P)\,x_0 .
\end{equation}
Moreover $C'>0$ on $(0,P_{\mathrm{sat}})$, $C'=0$ on
$[P_{\mathrm{sat}},\infty)$, and $C'(P)\to s_1^2/\pi$ as $P\to0$.
\end{lemma}

\begin{IEEEproof}
Fix $P>0$. The numbers $\lambda$ of Lemma~\ref{lem:duality}(iii) are those
between the right and the left derivative of the concave function $C$ at
$P$. Let $\lambda_1,\lambda_2$ be two of them, and let $\mu$ achieve
capacity at power $P$. Since $C(P)>0$, $\mu$ is not carried by
$\{x:Hx=0\}$, so its support contains a point $x_0\neq0$. By
Lemma~\ref{lem:duality}(iii), for $j=1,2$ the differentiable function
$x\mapsto D(W_x\Vert Q_P)-\lambda_j\norm x^2$ on $\R^n$ is maximal at every
point of the support of $\mu$. At $x_0$ this gives
$\nabla_xD(W_x\Vert Q_P)|_{x=x_0}=2\lambda_jx_0$ for $j=1,2$, hence
$\lambda_1=\lambda_2$. So the one-sided derivatives of $C$ at $P$ agree,
and~\eqref{eq:gradient} holds. A concave function that is differentiable on
an open interval is continuously differentiable there.

$C'$ is non-negative and non-increasing. If $C'(P)=0$, then $C$ is constant
on $[P,\infty)$, so $C(P)=\sup C$ and $P\ge P_{\mathrm{sat}}$. Conversely
$C'=0$ on $(P_{\mathrm{sat}},\infty)$, and at $P_{\mathrm{sat}}$ by
continuity. Finally $C(P)\le s_1^2P/\pi$ by Lemma~\ref{lem:basic}(ii), and
$C(P)\ge s_1^2P/\pi-MP^2$ for $P\le1$ by Lemma~\ref{lem:orbit}~(O1),
applied to the pair $\pm\sqrt P\,v$ with $v$ a unit right singular vector
for $s_1$, as in the proof of Lemma~\ref{lem:lowpower}~(S1). By concavity
\[
  \frac{C(2P)-C(P)}{P}\le C'(P)\le\frac{C(P)}{P},
\]
and both bounds tend to $s_1^2/\pi$ as $P\to0$.
\end{IEEEproof}

\subsection{Bounded Supports and Finitely Many Mass Points}

For the scalar channel with a quantizer, the two statements of the next
lemma are in~\cite{singh2009}; bounds on the number of mass points of this
kind go back to~\cite{witsenhausen1980}. We give a proof, because we need
the mass points inside an explicit ball.

\begin{lemma}\label{lem:support}
For $P>0$ put
$\underline q(P)=\tfrac12\prod_{i=1}^{m}\Phibar\bigl(\norm{h_i}\sqrt{2P}\bigr)$.
\begin{enumerate}
\item[\textup{(i)}] $Q_P(y)\ge\underline q(P)$ for every $y$ and every
$P>0$.
\item[\textup{(ii)}] Let $0<P<P_{\mathrm{sat}}$. Every capacity-achieving
input at power $P$ has power exactly $P$, and its support is contained in
\[
  \bigl\{x\in E:\ C'(P)\,\norm x^2\le\ln\bigl(1/\underline q(P)\bigr)\bigr\}.
\]
\item[\textup{(iii)}] Let $0<P<P_{\mathrm{sat}}$. There is a
capacity-achieving input at power $P$ with at most $2^m+1$ mass points.
\end{enumerate}
\end{lemma}

\begin{IEEEproof}
(i) Let $\mu$ achieve capacity at power $P$. By Markov's inequality
$\mu(\norm x^2\le2P)\ge\tfrac12$, and for $\norm x^2\le2P$,
\[
  W_x(y)=\prod_i\Phi(y_ih_i\cdot x)\ge\prod_i\Phibar\bigl(\norm{h_i}\sqrt{2P}\bigr).
\]
Integrating over this set gives $Q_P(y)\ge\underline q(P)$.

(ii) Let $\lambda=C'(P)>0$, $c=C(P)-\lambda P$ and
$g(x)=D(W_x\Vert Q_P)-\lambda\norm x^2$. By
Lemmas~\ref{lem:duality}(iii) and~\ref{lem:deriv}, $g\le c$ on $\R^n$ with
equality on the support of $\mu$. Integrating $c-g\ge0$ against $\mu$ and
using~\eqref{eq:golden},
\[
  0=\int(c-g)\,d\mu=\lambda\Bigl(\int\norm x^2d\mu-P\Bigr),
\]
so the power of $\mu$ is $P$. If a point $x$ of the support were not in
$E$, its projection $x'$ on $E$ would satisfy $W_{x'}=W_x$ and
$\norm{x'}<\norm x$, hence $g(x')>g(x)=c$. Finally $c\ge0$ by concavity
and $C(0)=0$, so on the support
\[
  \lambda\norm x^2=D(W_x\Vert Q_P)-c\le\max_y\ln\frac1{Q_P(y)}\le\ln\frac1{\underline q(P)} .
\]

(iii) Let $S$ be the support of a capacity-achieving input $\mu$; it is
compact by (ii). Fix an output $y_0$ and let
$\Gamma\colon S\to\R^{2^m}$ have the coordinates $W_x(y)$, $y\neq y_0$, and
$\norm x^2$. The point $\int\Gamma\,d\mu$ lies in the convex hull of the
compact set $\Gamma(S)$, because a linear functional that separated it from
this compact convex set would contradict itself after integration against
$\mu$. By Carath\'eodory's theorem there are $x_1,\dots,x_{2^m+1}\in S$
and weights $w_k\ge0$ with sum $1$ such that
$\sum_kw_k\Gamma(x_k)=\int\Gamma\,d\mu$. The input
$\nu=\sum_kw_k\delta_{x_k}$ has output law $Q_P$ and power $P$. Since
$g=c$ on $S$, \eqref{eq:golden} gives
$I(\nu)=\int D(W_x\Vert Q_P)\,d\nu=c+\lambda P=C(P)$.
\end{IEEEproof}

\begin{lemma}[A finite-dimensional formula]\label{lem:finitedim}
Let $n_*=2^m+1$ and $\mathcal W=\{w\in[0,1]^{n_*}:\sum_kw_k=1\}$. For
$x=(x_1,\dots,x_{n_*})\in(\R^n)^{n_*}$ and $w\in\mathcal W$ let $I(x,w)$
and $\pw(x,w)=\sum_kw_k\norm{x_k}^2$ be the rate and the power of the
input $\sum_kw_k\delta_{x_k}$; with $t_i$ as in~\eqref{eq:ti},
\begin{align}\label{eq:Ixw}
  Q_{x,w}(y)&=\sum_kw_k\prod_{i=1}^{m}\frac{1+y_it_i(x_k)}2,\notag\\
  I(x,w)&=-\sum_yQ_{x,w}(y)\ln Q_{x,w}(y)\notag\\
        &\quad-\sum_kw_k\sum_{i=1}^{m}\eb\bigl(t_i(x_k)\bigr).
\end{align}
\begin{enumerate}
\item[\textup{(i)}] For every $P>0$,
\begin{equation}\label{eq:finitedim}
  C(P)=\sup\bigl\{I(x,w):\ \pw(x,w)\le P\bigr\}.
\end{equation}
\item[\textup{(ii)}] Let $0<b<P_{\mathrm{sat}}$ and
$\rho_b^2=\ln\bigl(1/\underline q(b)\bigr)/C'(b)$. For $0<P\le b$ the
supremum in~\eqref{eq:finitedim} is attained at a point with
$\norm{x_k}\le\rho_b$ for all $k$.
\end{enumerate}
\end{lemma}

\begin{IEEEproof}
Every $(x,w)$ with $\pw(x,w)\le P$ is an input of power at most $P$, so the
right-hand side of~\eqref{eq:finitedim} is at most $C(P)$. (ii) For
$P\le b$ we have $C'(P)\ge C'(b)>0$ and
$\underline q(P)\ge\underline q(b)$. So the input of
Lemma~\ref{lem:support}(iii) has its mass points in the ball of radius
$\rho_b$; give the weight zero to the indices that are not needed. (i)
For $P<P_{\mathrm{sat}}$ this is (ii) with $b=P$. For
$P\ge P_{\mathrm{sat}}$, by continuity and monotonicity of $C$,
$C(P)=C(P_{\mathrm{sat}})=\sup_{p<P_{\mathrm{sat}}}C(p)$, and for
$p<P_{\mathrm{sat}}$ the value $C(p)$ is attained under the constraint
$\pw\le p\le P$.
\end{IEEEproof}

\subsection{Proofs of Theorems~\ref{thm:finite} and~\ref{thm:local}}

\begin{IEEEproof}[Proof of Theorem~\ref{thm:finite}]
In this proof $H$ ranges over all of $\R^{m\times n}$; zero rows are
allowed. A zero row changes neither the capacity nor the function $I$
of~\eqref{eq:Ixw}, and fewer rows need fewer mass points,
so~\eqref{eq:finitedim} holds for every $H\in\R^{m\times n}$ with
$n_*=2^m+1$; for $H=0$ both sides vanish.

Write $I_H(x,w)$ for the function~\eqref{eq:Ixw}. The map
$(H,x,w)\mapsto I_H(x,w)$ is definable in $\mathcal S_{\mathrm{Pf}}$:
by Theorem~\ref{thm:pfaff}(i), $\Phi$ and hence the functions
$t_i=2\Phi(h_i\cdot x)-1$ of $(H,x)$ are definable; the logarithm is the
inverse of $\exp$; and $Q_{x,w}>0$, $|t_i|<1$.
By~\eqref{eq:finitedim} the graph of $\Lambda\colon(H,P)\mapsto C(H,P)$ on
$\mathcal A=\R^{m\times n}\times(0,\infty)$ is described by a first-order
formula: $c=C(H,P)$ if and only if $I_H(x,w)\le c$ for all $(x,w)$ with
$\pw(x,w)\le P$, and for every $\delta>0$ some such $(x,w)$ has
$I_H(x,w)>c-\delta$. So $\Lambda$ is definable in
$\mathcal S_{\mathrm{Pf}}$.

Regard $\mathcal A$ as a subset of $\R^{mn+1}$ with $P$ as the last
coordinate. By Theorem~\ref{thm:pfaff}(ii) there is a partition of
$\R^{mn+1}$ into finitely many cells such that $\mathcal A$ is a union of
cells and $\Lambda$ is real-analytic on each cell in $\mathcal A$. Let
$\mathcal N(m,n)$ be the number of cells. Fix $H$. A cell meets the line
$\{H\}\times\R$ in at most one point if it is a graph, and in an open
interval or not at all otherwise. So $\{H\}\times(0,\infty)$ is the union
of at most $\mathcal N(m,n)$ points and of open intervals
$\{H\}\times(\alpha(H),\beta(H))$, each contained in a cell
$\{(z,t):z\in\mathcal D,\ \alpha(z)<t<\beta(z)\}$ on which $\Lambda$ is
real-analytic. The curve $t\mapsto(H,t)$ in this real-analytic manifold is
real-analytic, so $C(H,\cdot)$ is real-analytic on
$(\alpha(H),\beta(H))$. Hence the breakpoints of $H$ are among the points.
\end{IEEEproof}

\begin{remark}
The same decomposition shows that $(H,P)\mapsto C(H,P)$ is real-analytic
in both variables on the union of the cells of dimension $mn+1$. This set
is open, and its complement in $\R^{m\times n}\times(0,\infty)$ is a finite
union of real-analytic submanifolds of smaller dimension, so it has
Lebesgue measure zero.
\end{remark}

\begin{IEEEproof}[Proof of Theorem~\ref{thm:local}]
(a) is part of Lemma~\ref{lem:deriv}.

(b) Let $0<b<P_{\mathrm{sat}}$ and
$\mathcal K=\{(x,w):\norm{x_k}\le\rho_b\ \text{for all }k,\
w\in\mathcal W\}$, a compact semialgebraic set. Formula~\eqref{eq:Ixw}
defines a real-analytic function on the open set of all
$(x,w)\in(\R^n)^{n_*}\times\R^{n_*}$ with $Q_{x,w}(y)>0$ for all $y$, which
contains $\mathcal K$. By Theorem~\ref{thm:vdd}(ii) the restriction of $I$
to $\mathcal K$ is finitely subanalytic. By
Lemma~\ref{lem:finitedim}, for $0<P\le b$,
\[
  C(P)=\max\bigl\{I(x,w):\ (x,w)\in\mathcal K,\ \pw(x,w)\le P\bigr\},
\]
a first-order description in the structure of
Theorem~\ref{thm:vdd}(i).

(c) Let $P_1\in[0,P_{\mathrm{sat}})$ and choose
$b\in(P_1,P_{\mathrm{sat}})$. By (b) the functions
$g_{\pm}(t)=C(P_1\pm t)-C(P_1)$ are finitely subanalytic on an interval
$(0,\epsilon)$ (only $g_+$ if $P_1=0$), and they tend to $0$ with $t$. By
Theorem~\ref{thm:vdd}(iii), $g_+(t)=\sum_{j\ge1}c_jt^{j/k}$ for small
$t>0$. By (a), $g_+(t)/t$ tends to $\gamma=C'(P_1)$, respectively to
$\gamma=s_1^2/\pi$ if $P_1=0$, and $\gamma\neq0$. So the first non-zero
term of the series is $\gamma t$: $c_j=0$ for $j<k$ and $c_k=\gamma$. In
the same way $g_-(t)=-\gamma t+\cdots$. Taking for $d$ a common multiple
of the two integers $k$ gives~\eqref{eq:puiseux}.

(d) Let $C$ be infinitely differentiable near
$P_1\in(0,P_{\mathrm{sat}})$. Suppose that some exponent $k/d$ with
$a_k^{+}\neq0$ is not an integer, take the least one, and let $r$ be the
integer with $r-1<k/d<r$. Differentiating the convergent series $r$ times
for $t>0$, the terms with integer exponents below $k/d$ give a polynomial,
the term $a_k^{+}t^{k/d}$ gives a non-zero multiple of $t^{k/d-r}$, which is
unbounded as $t\to0$, and the remaining terms give $O(t^{(k+1)/d-r})$.
This contradicts the continuity of the $r$th derivative of $C$ at $P_1$.
So $C(P_1+t)$ is a convergent power series in $t$ for $0\le t<\epsilon$,
and likewise $C(P_1-t)$. Since $C$ is infinitely differentiable at $P_1$,
the coefficients of $t^j$ in the two series are $C^{(j)}(P_1)/j!$ and
$(-1)^jC^{(j)}(P_1)/j!$. So one convergent power series in $P-P_1$
represents $C$ on both sides of $P_1$, and $C$ is real-analytic at $P_1$.
The converse is trivial.
\end{IEEEproof}

\subsection{Proof of Proposition~\ref{prop:strict}}

We use the notation of Section~\ref{sec:line}: $\mathsf W_u$ is the law of
$m$ independent bits with $\Pr(y_i=1)=\Phi(u_i)$,
$L(u)=\ln(\Phi(u)/\Phibar(u))$, and
$J(u)=\varphi(u)^2/(\Phi(u)\Phibar(u))$.

\begin{lemma}\label{lem:ou}
Let $Q>0$ be a law on $\{\pm1\}^m$ and $\psi(u)=D(\mathsf W_u\Vert Q)$ for
$u\in\R^m$. For $y\in\{\pm1\}^m$ let $y^{i+}$ and $y^{i-}$ be $y$ with the
$i$th coordinate replaced by $+1$ and $-1$, and
$\ell_i(u)=\mathbb E_u\bigl[\ln\bigl(Q(Y^{i+})/Q(Y^{i-})\bigr)\bigr]$, the
expectation being over $Y\sim\mathsf W_u$. Then, for every $i$,
\begin{align}
  \frac{\partial\psi}{\partial u_i}&=\varphi(u_i)\bigl[L(u_i)-\ell_i(u)\bigr],\label{eq:gradpsi}\\
  \frac{\partial^2\psi}{\partial u_i^2}+u_i\frac{\partial\psi}{\partial u_i}&=J(u_i)>0 .\label{eq:ou}
\end{align}
\end{lemma}

\begin{IEEEproof}
As in the proof of Lemma~\ref{lem:hessorigin},
$\psi(u)=\sum_j[f(u_j)-\ln2]-\mathbb E_u[\ln Q]$. By the rules stated
after~\eqref{eq:Adef}, with $\xi_i(y)=y_i\varphi(u_i)/\Phi(y_iu_i)$,
\begin{align*}
  \frac{\partial}{\partial u_i}\mathbb E_u[\ln Q]&=\mathbb E_u[\xi_i\ln Q],\\
  \frac{\partial^2}{\partial u_i^2}\mathbb E_u[\ln Q]&=-u_i\,\mathbb E_u[\xi_i\ln Q],
\end{align*}
and $\mathbb E_u[\xi_i\ln Q]=\varphi(u_i)\ell_i(u)$, because
$\Phi(y_iu_i)\xi_i(y)=y_i\varphi(u_i)$. With $t=2\Phi(u)-1$ we have
$f=\ln2-\eb(t)$, $t'=2\varphi$, $t''=-ut'$, $\eb'=-\artanh$ and
$2\artanh t=L$, so $f'=\varphi L$ and
$f''+uf'=t'^2/(1-t^2)=J$.
\end{IEEEproof}

\begin{IEEEproof}[Proof of Proposition~\ref{prop:strict}]
Suppose that $C(P_1)=\sup C$ for some $P_1$, let $P>P_1$, and let $\mu$
achieve capacity at power $P_1$, with support in $E$
(Lemma~\ref{lem:basic}(i)). Then $\mu$ achieves capacity at power $P$, and
$C'(P)=0$. By Lemmas~\ref{lem:duality}(iii) and~\ref{lem:deriv}, with
$Q=Q_P$,
\begin{equation}\label{eq:kktzero}
  D(W_x\Vert Q)\le C(P)\quad\text{for all }x\in\R^n,
\end{equation}
with equality on the support of $\mu$. Let $\psi$ be the function of
Lemma~\ref{lem:ou} for this $Q$, so that $D(W_x\Vert Q)=\psi(Hx)$.

(i) Let $h_i$ be a row that is not a linear combination of the other
rows. Then there is $\omega\in\R^n$ with $h_i\cdot\omega=1$ and
$h_j\cdot\omega=0$ for all $j\neq i$, so that $H(x+s\omega)$ differs from
$Hx$ in the $i$th coordinate only, by $s$. Let $x_0$ be in the support of
$\mu$ and $u_0=Hx_0$. By~\eqref{eq:kktzero} the function
$s\mapsto D(W_{x_0+s\omega}\Vert Q)$ is maximal at $s=0$. So
$\partial\psi/\partial u_i=0$ and $\partial^2\psi/\partial u_i^2\le0$ at
$u_0$, which contradicts~\eqref{eq:ou}.

(ii) Let $E=\R e$ with $\norm e=1$, and $a_i=h_i\cdot e$; every $a_i$ is
non-zero, because every row is a non-zero multiple of $e$. Regard $\mu$
as a measure on the line, write
$a=(a_1,\dots,a_m)$, and put
$\psi_1(\xi)=D(W_{\xi e}\Vert Q)=\psi(\xi a)$. By~\eqref{eq:gradpsi},
\begin{equation}\label{eq:phiprime}
  \psi_1'(\xi)=\sum_ia_i\varphi(a_i\xi)\bigl[L(a_i\xi)-\ell_i(\xi a)\bigr].
\end{equation}
The numbers $\ell_i(u)$ are bounded, because $Q>0$, while
$a_iL(a_i\xi)\to+\infty$ as $\xi\to\infty$. So every term
of~\eqref{eq:phiprime} is positive for all large $\xi$. Since $\psi_1$ is
maximal at every point of the support of $\mu$, by~\eqref{eq:kktzero}, the
support is bounded above. Let $\xi^+$ be its largest point; then
$\psi_1'(\xi^+)=0$. Now
\[
  \frac{Q(y^{i+})}{Q(y^{i-})}
  =\frac{\int\Phi(a_i\xi)\,d\nu(\xi)}{\int\Phibar(a_i\xi)\,d\nu(\xi)},
\]
where $d\nu(\xi)=\prod_{j\neq i}\Phi(y_ja_j\xi)\,d\mu(\xi)$. The measure
$\mu$ is not a point mass, because its rate is positive. If $a_i>0$, then
$\Phi(a_i\xi)\le\Phi(a_i\xi^+)$ on the support, with strict inequality on
a set of positive measure, so the quotient is smaller than
$\Phi(a_i\xi^+)/\Phibar(a_i\xi^+)$ for every $y$, and
$\ell_i(u)<L(a_i\xi^+)$ for every $u$. If $a_i<0$, the inequalities are
reversed. In both cases the $i$th term of~\eqref{eq:phiprime} is positive
at $\xi=\xi^+$. So $\psi_1'(\xi^+)>0$, a contradiction.

(iii) By Lemma~\ref{lem:blocks}, $C(P)=\max\sum_kC_k(p_k)$. By (i) and
(ii) no $C_k$ attains its supremum; being concave and non-decreasing,
every $C_k$ is then strictly increasing. Adding power to one block of a
maximizer increases the sum, so $C$ is strictly increasing.
\end{IEEEproof}

\subsection{Analytic Families of Optimal Constellations}

\begin{proposition}\label{prop:families}
There are finitely many powers
$0=T_0<T_1<\dots<T_\ell<T_{\ell+1}=P_{\mathrm{sat}}$ and, for every
$0\le i\le\ell$, an integer $2\le n_i\le2^m+1$ and real-analytic maps
$x_1,\dots,x_{n_i}\colon(T_i,T_{i+1})\to E$ and
$w_1,\dots,w_{n_i}\colon(T_i,T_{i+1})\to(0,1)$ such that, for every
$P\in(T_i,T_{i+1})$, the points $x_k(P)$ are distinct, $\sum_kw_k(P)=1$,
and the input $\sum_kw_k(P)\delta_{x_k(P)}$ has power $P$ and achieves
capacity at power $P$. Every breakpoint in $(0,P_{\mathrm{sat}})$ is one
of the $T_i$. Each $w_k$ and each coordinate of each $x_k$ is monotone
near $T_i$ and near $T_{i+1}$, so it has a limit in $[-\infty,\infty]$ at
both ends.
\end{proposition}

So between two consecutive powers $T_i$ capacity is achieved by a family
of the kind considered in Theorem~\ref{thm:criterion}. If
$P_{\mathrm{sat}}=\infty$, the last statement describes high power: the
capacity-achieving constellation can be chosen so that, as $P\to\infty$,
every weight converges and every mass point either converges or leaves
every bounded set.

\begin{IEEEproof}
By the proof of Theorem~\ref{thm:finite}, $C$ is definable in
$\mathcal S_{\mathrm{Pf}}$. So is the set $\mathcal A$ of all $(P,x,w)$
with $0<P<P_{\mathrm{sat}}$, $\pw(x,w)\le P$ and $I(x,w)=C(P)$. By
Lemma~\ref{lem:finitedim} its projection on the first coordinate is
$(0,P_{\mathrm{sat}})$. By definable choice there is a definable map
$P\mapsto(x(P),w(P))$ whose graph lies in $\mathcal A$. Its coordinate
functions are real-analytic outside a finite set
(Theorem~\ref{thm:pfaff}(ii)), and the sets $\{P:w_k(P)=0\}$ and
$\{P:x_j(P)=x_k(P)\}$ are finite unions of points and intervals. Let
$T_1<\dots<T_\ell$ be the points of that finite set together with the
boundary points of these sets. On each interval $(T_i,T_{i+1})$ every
$w_k$ is
either identically zero or positive, and two maps $x_j,x_k$ either
coincide or have no common value. Drop the indices with $w_k=0$ and merge
the indices with the same $x_k$, adding their weights. The input is not
changed by this. It has power $P$ and support in $E$ by
Lemma~\ref{lem:support}(ii), and at least two mass points because its rate
is positive. On $(T_i,T_{i+1})$, $C(P)=I(x(P),w(P))$ is a composition of
real-analytic maps. The last statement is the monotonicity theorem.
\end{IEEEproof}

\subsection{Low Power}

\begin{proposition}\label{prop:lowpower2}
\begin{enumerate}
\item[\textup{(i)}] For every channel matrix there are $P_0>0$, an integer
$d\ge1$ and real numbers $a_k$ such that
\[
  C(P)=\frac{s_1^2}{\pi}\,P+\sum_{k=d+1}^{\infty}a_kP^{k/d}\qquad(0\le P<P_0),
\]
the series being convergent. In particular $C$ is real-analytic on
$(0,P_0)$.
\item[\textup{(ii)}] If $H$ is real with a simple largest singular value,
then $C$ is given on some $[0,P_0)$ by a convergent power series in $P$,
and
\[
  C(P)=\frac{s_1^2}{\pi}\,P-\Bigl[c_4A_4+\frac{s_1^4-A_4}{\pi^2}\Bigr]P^2+O(P^3),
\]
where $A_4=\sum_i(h_i\cdot v)^4$, $v$ is the unit right singular vector
for $s_1$, and $c_4$ is the constant of Lemma~\ref{lem:Fj}.
\end{enumerate}
\end{proposition}

\begin{IEEEproof}
(i) is Theorem~\ref{thm:local}(c) with $P_1=0$.

(ii) By Proposition~\ref{prop:lowreal}, for $0<P\le a_1^2$ capacity is
achieved by a pair $\pm x$ that maximizes the rate $\iota$ of
Lemma~\ref{lem:orbit} on the sphere $\norm x^2=P$ of $E$. So
$C(P)=\max\{\iota(x):x\in E,\ \norm x^2=P\}$. The function $\iota$ is
real-analytic and even with $\iota(0)=0$. Let
$\iota=\iota_2+\iota_4+\cdots$ be its expansion at $0$ into homogeneous
polynomials. Then $\iota(\sqrt P\,e)=P\,j(P,e)$ with
$j(P,e)=\sum_{k\ge1}P^{k-1}\iota_{2k}(e)$ real-analytic for $|P|$ small and
$e$ near the unit sphere. By Lemma~\ref{lem:orbit}~(O1), the expansion of
$f$, and $D(Q_x\Vert U)=\tfrac12\sum_{i<j}t_i(x)^2t_j(x)^2+O(\norm x^6)$,
\begin{align*}
  \iota_2(e)&=\frac{\norm{He}^2}{\pi},\\
  \iota_4(e)&=-c_4\sum_i(h_i\cdot e)^4-\frac{2}{\pi^2}\sum_{i<j}(h_i\cdot e)^2(h_j\cdot e)^2 .
\end{align*}
On the unit sphere of $E$, $\iota_2$ is maximal exactly at $\pm v$, and
these critical points are non-degenerate because $s_1$ is simple. By the
implicit function theorem for real-analytic maps, the critical point of
$j(P,\cdot)$ on the sphere near $v$ is a real-analytic function $e(P)$ of
$P$ near $0$, with $e(0)=v$, and it is a strict local maximum. For small
$P>0$ the maximum of $j(P,\cdot)$ on the sphere is attained near $\pm v$,
hence at $\pm e(P)$. So $C(P)=P\,j(P,e(P))$, a convergent power series. Its
first coefficients are $\iota_2(v)=s_1^2/\pi$ and $\iota_4(v)$, because
the derivative of $\iota_2$ along the sphere vanishes at $v$; and
$2\sum_{i<j}(h_i\cdot v)^2(h_j\cdot v)^2=s_1^4-A_4$.
\end{IEEEproof}

\subsection{Formulas With Finitely Many Cases}\label{subsec:cases}

The remark after Definition~\ref{def:exact} goes in one direction: a
formula built from the usual functions is real-analytic. Analyticity
between the breakpoints does not by itself give a formula. By
Proposition~\ref{prop:families}, on each interval $(T_i,T_{i+1})$ the
capacity is $I(x(P),w(P))$ with $I$ explicit, but the constellation
$(x(P),w(P))$ comes from definable choice. We now show that it can be
taken to be a branch of solutions of the optimality equations, with
finitely many exceptions, unless the capacity-achieving inputs are
degenerate on a whole interval of powers.

\begin{definition}\label{def:cases}
Let $\mathcal J\subseteq(0,\infty)$ be an open interval. A function
$f\colon\mathcal J\to\R$ is given by an \emph{implicit formula} on
$\mathcal J$ if there are an integer $N\ge0$, an open set
$\mathcal U\subseteq\R\times\R^N$, a function $G_0\colon\mathcal U\to\R$, a
map $G\colon\mathcal U\to\R^N$ and a real-analytic map
$\chi\colon\mathcal J\to\R^N$ with the following properties. $G_0$ and
each coordinate of $G$ are obtained by finitely many compositions from the
coordinate functions, real constants, the arithmetic operations, $\exp$,
$\ln$ and $\Phi$, where on $\mathcal U$ the logarithm is applied only to
positive numbers and division only by non-zero numbers. For every
$P\in\mathcal J$, $(P,\chi(P))\in\mathcal U$, $G(P,\chi(P))=0$, the
derivative of $G$ with respect to its last $N$ variables is invertible at
$(P,\chi(P))$, and $f(P)=G_0(P,\chi(P))$. A continuous function
$f\colon(0,\infty)\to\R$ has a \emph{formula with finitely many cases} if
there are $0=S_0<S_1<\dots<S_\ell<S_{\ell+1}=\infty$ such that $f$ is
given by an implicit formula on every interval $(S_i,S_{i+1})$.
\end{definition}

If two maps $\chi$ as in the definition agree at one point of
$\mathcal J$, the implicit function theorem shows that the set where they
agree is open; it is also closed, so it is all of $\mathcal J$. An
implicit formula is therefore determined by $G$, $G_0$ and one point
$(P_0,\chi(P_0))$: it is a formula of the kind described after
Definition~\ref{def:exact}, built with one implicit equation that is
followed along one branch. For $N=0$ it is explicit. A function that has a
formula with finitely many cases is real-analytic outside the points
$S_i$.

\emph{The optimality equations.} Fix $k\ge1$. For
$z=(z_1,\dots,z_k)\in E^k$, $w\in(0,\infty)^k$ and $\lambda,c\in\R$ put
$Q(y)=\sum_lw_lW_{z_l}(y)$, a positive function of $y$, and
\[
  g(x)=\sum_yW_x(y)\ln\frac{W_x(y)}{Q(y)}-\lambda\norm x^2,\qquad x\in E .
\]
The \emph{optimality equations} for $k$ mass points are
\begin{equation}\label{eq:kktsys}
\begin{gathered}
  \nabla g(z_j)=0,\quad g(z_j)=c\qquad(1\le j\le k),\\
  \textstyle\sum_jw_j=1,\qquad\sum_jw_j\norm{z_j}^2=P,
\end{gathered}
\end{equation}
where $\nabla$ is the gradient on $E$; they are the equations in the proof
of Lemma~\ref{lem:regular}. With $\chi=(z,w,\lambda,c)$ we write them as
$\Gamma_k(P,\chi)=0$. In coordinates on $E$ there are as many equations as
unknowns, namely $k\dim E+k+2$. On the open set where all $w_j>0$, the map
$\Gamma_k$ is of the kind allowed in Definition~\ref{def:cases}: with
$W_x(y)=\prod_i\Phi(y_ih_i\cdot x)$ and
$\varphi(u)=\exp(-u^2/2)/\sqrt{2\pi}$,
\begin{align*}
  \nabla W_x(y)&=W_x(y)\sum_i\frac{y_i\varphi(h_i\cdot x)}{\Phi(y_ih_i\cdot x)}\,h_i\in E,\\
  \nabla g(x)&=\sum_y\ln\frac{W_x(y)}{Q(y)}\,\nabla W_x(y)-2\lambda x,
\end{align*}
the second because $\sum_y\nabla W_x(y)=0$.

For $0<P<P_{\mathrm{sat}}$ let $g_P(x)=D(W_x\Vert Q_P)-C'(P)\norm x^2$, the
optimality function of every capacity-achieving input at power $P$
(Lemmas~\ref{lem:duality} and~\ref{lem:deriv}), and let
$c_P=C(P)-PC'(P)$, its maximum. If $\mu=\sum_{j=1}^kw_j\delta_{z_j}$
achieves capacity at power $P$, with distinct $z_j$ and positive $w_j$,
put $\chi_\mu=(z,w,C'(P),c_P)$; then $\Gamma_k(P,\chi_\mu)=0$, by
Lemma~\ref{lem:kkt}(i) below. We call $\mu$ \emph{non-singular} if the
derivative of $\Gamma_k$ with respect to $\chi$ is invertible at
$(P,\chi_\mu)$, and we let $\Sigma$ be the set of powers
$P\in(0,P_{\mathrm{sat}})$ at which no capacity-achieving input is
non-singular.

\begin{theorem}[Formulas with finitely many cases]\label{thm:cases}
Let $H$ be any channel matrix.
\begin{enumerate}
\item[\textup{(i)}] $\Sigma$ is a finite union of points and intervals. A
power $P<P_{\mathrm{sat}}$ does not belong to $\Sigma$ if the Hessian of
$g_P$ on $E$ is negative definite at every maximum point of $g_P$, or if
some capacity-achieving input at power $P$ is non-degenerate in the sense
of Section~\ref{sec:exceptional}.
\item[\textup{(ii)}] Suppose that $\Sigma$ is finite. Then $C$ has a
formula with finitely many cases. More precisely, there are
$0=S_0<S_1<\dots<S_\ell<S_{\ell+1}=P_{\mathrm{sat}}$ such that on each
interval $(S_i,S_{i+1})$, for some $2\le k\le2^m+1$ and some real-analytic
maps $z$ and $w$,
\[
  C(P)=I\bigl(z(P),w(P)\bigr),\qquad\Gamma_k\bigl(P,\chi(P)\bigr)=0,
\]
where $\chi(P)=(z(P),w(P),C'(P),c_P)$, $I$ is given by~\eqref{eq:Ixw}
with $k$ mass points, and the derivative of $\Gamma_k$ with respect to
$\chi$ is invertible at $(P,\chi(P))$. If $P_{\mathrm{sat}}<\infty$, then
$C$ is constant on $[P_{\mathrm{sat}},\infty)$.
\item[\textup{(iii)}] Conversely, let $0<P<P_{\mathrm{sat}}$, and suppose
that $\Gamma_k(P,\chi)=0$ for some $k$ and some $\chi=(z,w,\lambda,c)$
with all $w_j>0$, that the derivative of $\Gamma_k$ with respect to $\chi$
is invertible at $(P,\chi)$, and that $I(z,w)=C(P)$. Then
$P\notin\Sigma$.
\item[\textup{(iv)}] Let $0<b<P_{\mathrm{sat}}$. The first statement of
\textup{(i)} for $\Sigma\cap(0,b]$, and \textup{(ii)} for $(0,b)$ in place
of $(0,P_{\mathrm{sat}})$ when $\Sigma\cap(0,b]$ is finite, hold with
Theorem~\ref{thm:vdd} in place of Theorem~\ref{thm:pfaff}.
\end{enumerate}
\end{theorem}

By (ii) and (iii), $\Sigma$ is finite if and only if, outside finitely
many powers below $P_{\mathrm{sat}}$, the capacity is locally the rate of
a branch of solutions of~\eqref{eq:kktsys} with invertible Jacobian. Along
such a branch the constellation can be followed by Newton's method, as
step (V2) of Section~\ref{sec:exceptional} does with interval arithmetic.
The powers $S_i$ include the breakpoints below $P_{\mathrm{sat}}$. The
theorem allows finitely many powers in $\Sigma$; a power at which a mass
point splits in two, as in channel (A) of Theorem~\ref{thm:three}, is a
candidate, because the splitting point is a maximum point of $g_P$ with a
singular Hessian. We do not know whether $\Sigma$ can contain an interval
(Section~\ref{subsec:notproved}). It contains no interval $(0,\epsilon)$
in the situations of Propositions~\ref{prop:lowreal}--\ref{prop:lowplanar},
by the next proposition, and Section~\ref{subsec:breakpointnum} reports
numerical evidence that for $H=(1,1)^{\T}$ the capacity has a formula with
two cases on $[0.01,60]$.

\begin{proposition}[Low power]\label{prop:lowcases}
Let $H$ satisfy the hypotheses of Proposition~\ref{prop:lowreal},
\ref{prop:lowcomplex} or~\ref{prop:lowplanar}, with its group $G$. There
is $a_2>0$ such that for $0<a\le a_2$ the maximum points of $g_{a^2}$ on
$E$ are the points of the orbit $Gx_a$, and the Hessian of $g_{a^2}$ on
$E$ is negative definite at each of them. In particular
$\Sigma\cap(0,a_2^2]=\emptyset$.
\end{proposition}

\begin{lemma}[The linearized optimality equations]\label{lem:kkt}
Let $0<P<P_{\mathrm{sat}}$, and let $\mu=\sum_{j=1}^kw_j\delta_{z_j}$
achieve capacity at power $P$, with distinct $z_j$ and positive $w_j$. Then
every $z_j$ lies in $E$, the function $g$ of~\eqref{eq:kktsys} at
$\chi_\mu$ is $g_P$, and the following hold.
\begin{enumerate}
\item[\textup{(i)}] $\Gamma_k(P,\chi_\mu)=0$, and the Hessian $A_j$ of
$g_P$ on $E$ at $z_j$ is negative semidefinite.
\item[\textup{(ii)}] The kernel of the derivative of $\Gamma_k$ with
respect to $\chi$ at $(P,\chi_\mu)$ consists of the vectors
$(\dot z,\dot w,0,0)$ with $A_j\dot z_j=0$ for all $j$ and
\begin{equation}\label{eq:kernel}
\begin{gathered}
  \textstyle\sum_j\bigl[\dot w_jW_{z_j}+w_j\nabla W_{z_j}\cdot\dot z_j\bigr]=0,\\
  \textstyle\sum_j\bigl[\dot w_j\norm{z_j}^2+2w_jz_j\cdot\dot z_j\bigr]=0,
\end{gathered}
\end{equation}
the first being an identity between functions of $y$.
\item[\textup{(iii)}] If all $A_j$ are negative definite and the vectors
$(W_{z_j},\norm{z_j}^2)\in\R^{2^m}\times\R$ are linearly independent, then
$\mu$ is non-singular. This is the case if $\mu$ is non-degenerate.
\item[\textup{(iv)}] If $\mu$ is non-singular, then $k\le2^m+1$.
\end{enumerate}
\end{lemma}

\begin{IEEEproof}
By Lemma~\ref{lem:support}(ii) the mass points lie in $E$ and the power
of $\mu$ is $P$; by Lemma~\ref{lem:basic}(iii) the output law of $\mu$ is
$Q_P$. So $g=g_P$ at $\chi_\mu$.

(i) By Lemmas~\ref{lem:duality}(iii) and~\ref{lem:deriv}, $g_P\le c_P$
with equality at every $z_j$. So every $z_j$ is a maximum point of $g_P$
on $E$: $\nabla g_P(z_j)=0$, $g_P(z_j)=c_P$, and $A_j$ is negative
semidefinite. The weights sum to $1$ and the power is $P$.

(ii) Let $\dot\chi=(\dot z,\dot w,\dot\lambda,\dot c)$, and let $\dot Q$
be the left side of the first identity in~\eqref{eq:kernel}. Since
$\nabla g_P(z_j)=0$, the derivative maps $\dot\chi$ to the vectors
$r_j\in E$ and the numbers $s_j$, $\sigma_1$, $\sigma_2$ given by
\begin{align*}
  r_j&=A_j\dot z_j-\sum_y\frac{\dot Q(y)}{Q_P(y)}\,\nabla W_{z_j}(y)-2\dot\lambda z_j,\\
  s_j&=-\sum_y\frac{\dot Q(y)}{Q_P(y)}\,W_{z_j}(y)-\dot\lambda\norm{z_j}^2-\dot c,
\end{align*}
$\sigma_1=\sum_j\dot w_j$ and
$\sigma_2=\sum_j[\dot w_j\norm{z_j}^2+2w_jz_j\cdot\dot z_j]$. Hence, for
every $\dot\chi$,
\begin{multline}\label{eq:kktid}
  \sum_jw_j\,\dot z_j\cdot r_j+\sum_j\dot w_js_j+\dot c\,\sigma_1+\dot\lambda\,\sigma_2\\
  =\sum_jw_j\,\dot z_j^{\T}A_j\dot z_j-\sum_y\frac{\dot Q(y)^2}{Q_P(y)} .
\end{multline}
If $\dot\chi$ lies in the kernel, the left side vanishes. Both terms on
the right are non-positive, so $\dot Q=0$ and
$\dot z_j^{\T}A_j\dot z_j=0$, hence $A_j\dot z_j=0$, because $A_j$ is
negative semidefinite. Then $r_j=-2\dot\lambda z_j=0$ for all $j$; some
$z_j$ is non-zero because $P>0$, so $\dot\lambda=0$, and then
$s_j=-\dot c=0$. Conversely, a vector $(\dot z,\dot w,0,0)$ as in (ii)
gives $r_j=0$, $s_j=0$, $\sigma_2=0$, and $\sigma_1=\sum_y\dot Q(y)=0$,
because $\sum_yW_x(y)=1$ for every $x$.

(iii) Now $A_j\dot z_j=0$ forces $\dot z=0$, and~\eqref{eq:kernel} says
$\sum_j\dot w_j(W_{z_j},\norm{z_j}^2)=0$, so $\dot w=0$. A non-degenerate
input satisfies (r2), and by (r3) the vectors $W_{z_j}$ are linearly
independent: a relation $\sum_ja_jW_{z_j}=0$ gives $\sum_ja_j=0$ after
summation over $y$, so it is an affine relation.

(iv) For every $a\in\R^k$ with $\sum_ja_j(W_{z_j},\norm{z_j}^2)=0$ the
vector $(0,a,0,0)$ lies in the kernel, by (ii). These $a$ form a subspace
of dimension at least $k-2^m-1$.
\end{IEEEproof}

\begin{lemma}[Vertices]\label{lem:vertex}
Let $0<P<P_{\mathrm{sat}}$, and let $S$ be a finite set of maximum points
of $g_P$ on $E$ at each of which the Hessian of $g_P$ on $E$ is negative
definite. If some capacity-achieving input at power $P$ is supported in
$S$, then so is some non-singular one.
\end{lemma}

\begin{IEEEproof}
Let $\Pi_S$ be the set of $w\in[0,\infty)^S$ with
$\sum_{x\in S}w_xW_x=Q_P$ and $\sum_{x\in S}w_x\norm x^2=P$. Summing the
first identity over $y$ gives $\sum_xw_x=1$, so $\Pi_S$ is a compact
polytope; it is non-empty by hypothesis and by
Lemmas~\ref{lem:basic}(iii) and~\ref{lem:support}(ii). For $w\in\Pi_S$ the
input $\mu_w=\sum_xw_x\delta_x$ has power $P$ and output law $Q_P$, and
$g_P=c_P$ on $S$, so by~\eqref{eq:golden}
\[
  I(\mu_w)=\sum_xw_x\bigl(c_P+C'(P)\norm x^2\bigr)=c_P+PC'(P)=C(P).
\]
Let $w$ be a vertex of $\Pi_S$ and $S'=\{x:w_x>0\}$. If
$\sum_{x\in S'}a_x(W_x,\norm x^2)=0$ with $a\neq0$, then $w\pm\epsilon a$
lies in $\Pi_S$ for small $\epsilon>0$, and $w$ is not a vertex. So these
vectors are linearly independent, and $\mu_w$ is non-singular by
Lemma~\ref{lem:kkt}(iii).
\end{IEEEproof}

\begin{IEEEproof}[Proof of Theorem~\ref{thm:cases}]
(i) For $1\le k\le2^m+1$ let $\mathcal Y_k$ be the set of $(P,z,w)$ with
$0<P<P_{\mathrm{sat}}$, $z\in E^k$ with distinct coordinates,
$w\in(0,\infty)^k$, $\sum_jw_j=1$, $\sum_jw_j\norm{z_j}^2\le P$,
$I(z,w)=C(P)$ and
\[
  \det\partial_\chi\Gamma_k\bigl(P;z,w,C'(P),C(P)-PC'(P)\bigr)\neq0 .
\]
Its elements are the non-singular capacity-achieving inputs with $k$ mass
points. By the proof of Theorem~\ref{thm:finite}, $C$ and $I$, hence
$P_{\mathrm{sat}}$ and $C'$, are definable in $\mathcal S_{\mathrm{Pf}}$;
the entries of $\partial_\chi\Gamma_k$ are compositions of $\Phi$,
$\exp$, $\ln$ and arithmetic operations, definable by
Theorem~\ref{thm:pfaff}(i). So $\mathcal Y_k$ and its image
$\mathcal I_k$ under $(P,z,w)\mapsto P$ are definable. By
Lemma~\ref{lem:kkt}(iv),
$(0,P_{\mathrm{sat}})\setminus\Sigma=\mathcal I_1\cup\dots\cup\mathcal I_{2^m+1}$,
a finite union of points and intervals; hence so is $\Sigma$.

Suppose that the Hessian of $g_P$ on $E$ is negative definite at every
maximum point of $g_P$. These points are isolated, and they form a compact
set, because $g_P(x)\le\max_y\ln(1/Q_P(y))-C'(P)\norm x^2$ and $C'(P)>0$.
So there are finitely many of them. Every capacity-achieving input at
power $P$ is supported on them, by Lemmas~\ref{lem:duality}(iii)
and~\ref{lem:support}(ii), and Lemma~\ref{lem:vertex} gives a non-singular
one. A non-degenerate input is non-singular by Lemma~\ref{lem:kkt}(iii).

(ii) Let $T$ be the finite set of the points of $\Sigma$ and of the end
points in $(0,P_{\mathrm{sat}})$ of the points and intervals that make up
the sets $\mathcal I_k$. Let $\mathcal J$ be a component of
$(0,P_{\mathrm{sat}})\setminus T$. Every $\mathcal I_k\cap\mathcal J$ is
open and closed in $\mathcal J$, and $\mathcal J\cap\Sigma=\emptyset$, so
$\mathcal J\subseteq\mathcal I_k$ for some $k$. By definable choice there
is a definable map $P\mapsto(z(P),w(P))$ on $\mathcal J$ with
$(P,z(P),w(P))\in\mathcal Y_k$. By Theorem~\ref{thm:pfaff}(ii), applied to
each coordinate, it is real-analytic outside a finite subset of
$\mathcal J$. On each interval $\mathcal J'$ of $\mathcal J$ minus this
set, $C(P)=I(z(P),w(P))$ is real-analytic, hence so is
$\chi(P)=(z(P),w(P),C'(P),c_P)$; $\Gamma_k(P,\chi(P))=0$ by
Lemma~\ref{lem:kkt}(i), and the derivative is invertible by the
definition of $\mathcal Y_k$. With $G=\Gamma_k$ and $G_0=I$, in
coordinates on $E$ and on the open set where all $w_j>0$, this is an
implicit formula on $\mathcal J'$: in~\eqref{eq:Ixw} the logarithm is
applied to $Q_{x,w}(y)>0$ and, through $\eb$, to $(1\pm t_i)/2>0$. Finitely
many intervals $\mathcal J'$ and finitely many points make up
$(0,P_{\mathrm{sat}})$. A single mass point has rate zero, so $k\ge2$. On
$[P_{\mathrm{sat}},\infty)$ the capacity is constant, an implicit formula
with $N=0$.

(iii) The input $\mu=\sum_jw_j\delta_{z_j}$ has total weight $1$, power
$P$ and rate $C(P)$, so it achieves capacity, and its output law is
$Q_P$. Its mass points are distinct: if $z_j=z_l$ with
$j\neq l$, one checks directly that $(0,e_j-e_l,0,0)$ lies in the kernel
of the derivative. At a mass point $z_j\neq0$, the equation
$\nabla g(z_j)=0$ and~\eqref{eq:gradient} give $\lambda=C'(P)$; then
$g(z_j)=c$ and Lemma~\ref{lem:duality}(iii) give $c=c_P$. So
$\chi=\chi_\mu$, and $\mu$ is non-singular.

(iv) Let $\rho_b$ be as in Lemma~\ref{lem:finitedim}(ii). For $P\le b$
every capacity-achieving input has its mass points in the ball
$\mathcal B$ of radius $\rho_b$ about $0$ in $E$, as in the proof of that
lemma. So in the definition of $\mathcal Y_k$, restricted to $P\le b$, we
may require $z\in\mathcal B^k$; and $w$ lies in a compact simplex. The
function $I$ and the entries of $\partial_\chi\Gamma_k$, which depend
neither on $P$ nor on $c$, are real-analytic on a neighbourhood of the
compact semialgebraic set of all $(z,w,\lambda)$ with $z\in\mathcal B^k$,
$w_j\ge0$, $\sum_jw_j=1$ and $0\le\lambda\le s_1^2/\pi$. By
Theorem~\ref{thm:vdd}(ii) their restrictions are finitely subanalytic, and
so are $C$ and $C'$ on $(0,b]$, by Theorem~\ref{thm:local}(b). The proof of
(i) then shows that $\Sigma\cap(0,b]$ is finitely subanalytic. In the
proof of (ii), definable choice holds in every o-minimal structure on the
real field, and a bounded finitely subanalytic function $f$ on an interval
is real-analytic outside a finite set: at each point $P_1$ of the closure
of the interval, $f$ has one-sided limits, being monotone near $P_1$ on
each side, and by Theorem~\ref{thm:vdd}(iii) $f(P_1\pm t)$ minus such a
limit is a convergent series in powers of $t^{1/k}$ for small $t>0$, hence
real-analytic in $t$ there. So the points where $f$ is not analytic are
isolated and do not accumulate in the closure of the interval.
\end{IEEEproof}

\begin{IEEEproof}[Proof of Proposition~\ref{prop:lowcases}]
Let $a$ be small, $P=a^2$, and $\Theta$ the function~\eqref{eq:Theta} of
Lemma~\ref{lem:orbit}~(O4). The orbit input $\mu_{x_a}$ achieves capacity,
so $Q_{x_a}=Q_P$, and $\nabla\Theta(x_a)=0$ together
with~\eqref{eq:gradient} gives $\lambda_a=C'(P)$. Hence
$g_P=\Theta-l_\emptyset$, by the proof of (O4), and the proofs of
Propositions~\ref{prop:lowreal}--\ref{prop:lowplanar} show that $\Theta$
is maximal on $E$ exactly on $Gx_a$. The maps in $G$ are orthogonal and
leave $\Theta$ invariant, so it suffices to show that the Hessian of
$\Theta$ at $x_a$ is negative definite. We use the following fact. Let
$\Theta(p,q)$ be of class $C^2$ near a critical point $(p_0,q_0)$, with
$\partial_q^2\Theta$ negative definite there; let $q(p)$ be the critical
point of $\Theta(p,\cdot)$ near $q_0$, and $\vartheta(p)=\Theta(p,q(p))$.
Then the Hessian of $\vartheta$ at $p_0$ is the Schur complement
$\partial_p^2\Theta-\partial_p\partial_q\Theta\,(\partial_q^2\Theta)^{-1}\partial_q\partial_p\Theta$,
so the Hessian of $\Theta$ at $(p_0,q_0)$ is negative definite if that of
$\vartheta$ at $p_0$ is. At a critical point, negative definiteness of the
Hessian does not depend on the choice of local coordinates.

\emph{Real case.} With $x=\xi v+z$ as in Proposition~\ref{prop:lowreal},
Step 2 gives $\partial_z^2\Theta\le-2\kappa_a<0$, and the reduced
function is $\vartheta(\xi)=\Upsilon(\xi^2)$ for $\xi\neq0$, by (5d),
where $\Upsilon''<0$ on $[0,\rho_0^2]$ and $\Upsilon'(\xi_a^2)=0$. So
$\vartheta''(\xi_a)=4\xi_a^2\Upsilon''(\xi_a^2)<0$.

\emph{Complex case.} With $x=\xi+z$ as in
Proposition~\ref{prop:lowcomplex}, $\partial_z^2\Theta$ is negative
definite as before. Near $\xi_a\neq0$ use the coordinates $(w,\theta)$,
$\xi=\sqrt w\,\omega_\theta$. Then $\vartheta(\xi)=\Upsilon(w,\omega_\theta)$
with $\partial_w^2\Upsilon<0$ by Step $5'$(iii), and the maximum over $w$
is $\alpha_a^2m_a(\theta)$, with $m_a''<0$ at $\theta_a$ by Steps $6'$
and $7'$. Two applications of the fact give the claim.

\emph{Planar case.} There is no $z$. In the coordinates $(w,\theta)$ of
$x=\sqrt w\,\omega_\theta$ we have $\partial_w^2\Upsilon\le-c_4A_4<0$, and
$m_a''(\theta_a)<0$, because $\cos\psi\ge1/2$ at $\theta_a$.

Finally $\Sigma\cap(0,a_2^2]=\emptyset$ by Theorem~\ref{thm:cases}(i).
\end{IEEEproof}

\subsection{What Is Not Proved}\label{subsec:notproved}

\begin{enumerate}
\item \emph{Saturation.} We do not know whether
$P_{\mathrm{sat}}=\infty$ for every channel matrix.
By~\eqref{eq:kktzero} and Lemma~\ref{lem:duality}(i) with $\lambda=0$,
$P_{\mathrm{sat}}<\infty$ holds if and only if some input $\mu$ of finite
power satisfies $D(W_x\Vert Q_\mu)\le I(\mu)$ for all $x$.
Proposition~\ref{prop:strict} excludes this in three cases, which do not
contain a typical channel with more rows than its rank, unless the rank is
one. If $P_{\mathrm{sat}}$ were finite, it would be a breakpoint at which
Theorem~\ref{thm:local}(b)--(d) do not describe $C$ from the left; our
arguments do not even exclude that $C$ is infinitely differentiable there.
\item \emph{The number of breakpoints.} Theorem~\ref{thm:finite} is a
finiteness statement. We have no bound for $\mathcal N(m,n)$.
\item \emph{The local form.} We do not know whether~\eqref{eq:puiseux}
ever needs $d>1$, or whether a breakpoint can have an order other than
two.
\item \emph{Breakpoints and transitions.} Every breakpoint below
$P_{\mathrm{sat}}$ is one of the powers $T_i$ of
Proposition~\ref{prop:families}. The converse is not claimed: the family
of Proposition~\ref{prop:families} is not unique, and at an exact exchange
(Proposition~\ref{prop:exchange}) the constellation would change while the
capacity stays analytic. Conjecture~\ref{conj:main} says that at least one
breakpoint exists unless $HH^{\T}=gI_m$.
\item \emph{Formulas.} Theorem~\ref{thm:cases} gives a formula with
finitely many cases when the set $\Sigma$ is finite. We do not know
whether $\Sigma$ can contain an interval, that is, whether on some
interval of powers every capacity-achieving input makes the Jacobian
of~\eqref{eq:kktsys} singular. By Theorem~\ref{thm:cases}(i) this would
require, at each such power, a maximum point of $g_P$ with a singular
Hessian. We can exclude it only near $P=0$
(Proposition~\ref{prop:lowcases}). We do not ask whether a case can be
written without an implicit equation.
\end{enumerate}

%% file: sec12_open.tex
\section{Open Problems}\label{sec:open}

\subsection{Why the Exceptional Set Resists the General Method}

Theorems~\ref{thm:real}--\ref{thm:planar} work because the low-power optimum
is a single orbit of a group acting without fixed points, or a product of
such orbits. Such a family has no boundary, and the continuation theorem
shows that it must go on forever. When the low-power optimum has a free
weight, the weight can reach zero, and Proposition~\ref{prop:exchange} says
what can happen there if the capacity is analytic: an exact exchange.

Exact exchanges cannot be excluded by convexity, duality and the
analyticity of the pieces alone. Near a transition the Legendre transform
of the capacity, $\mathcal V(\lambda)=\max_\mu[I(\mu)-\lambda\cdot\text{power}]$,
has the form $\mathcal V(\lambda)=\max_w\Psi(w,\lambda)$, where $w$ ranges
over the weights of the candidate mass points and $\Psi$ is analytic,
concave in $w$ and convex in $\lambda$. Consider the model
\[
  \Psi(w_a,w_b;\lambda)=-\tfrac12(w_a^2+w_b^2)+\lambda(w_a-w_b)+\tfrac12\kappa\lambda^2-p_0\lambda
\]
on $\{w_a,w_b\ge0,\ w_a+w_b\le1\}$. For $|\lambda|<1$ the maximizer is
$w_a=\max(\lambda,0)$, $w_b=\max(-\lambda,0)$, and
$\mathcal V(\lambda)=\tfrac12(1+\kappa)\lambda^2-p_0\lambda$. So
$\mathcal V$ is analytic, although candidate $a$ loses its weight and
candidate $b$ gains weight at $\lambda=0$. We do not claim that a one-bit
channel realizes this model. The point is that every general argument of
Sections~\ref{sec:parity} and~\ref{sec:exceptional} is compatible with
it. To exclude an exchange one needs an inequality about the channel
itself. Proposition~\ref{prop:zerosymbol} and
Theorems~\ref{thm:T3},~\ref{thm:T4} are such inequalities. Note also that
in the model both candidates have weight zero at $\lambda=0$: at the
exchange the constellation is \emph{smaller} than on either side.
Theorem~\ref{thm:shrink} shows that this is forced.

\subsection{Problems}

\begin{enumerate}
\item \emph{Three rows.} Let $H$ be real with three pairwise non-parallel
rows and a repeated largest singular value. Show that on some interval of
powers exactly one two-pair input achieves capacity, or describe the
channels for which this fails. By Theorem~\ref{thm:threerowsfinal} this
would settle Conjecture~\ref{conj:main} for these channels. The natural
route is a fourth-order expansion at low power with error bounds, as in
Section~\ref{sec:lowpower}, but with a two-dimensional top singular space
and no symmetry.

\item \emph{The zero symbol.} For real channels with four or more rows and
a largest singular value of multiplicity two, exclude that a pair together
with the zero symbol achieves capacity.

\item \emph{The matrix inequality.} Prove $(\mathrm T_m)$ for every $m$, for
instance through the row inequalities~\eqref{eq:R}. The base case, the
reduction to~\eqref{eq:R} and one row are proved
(Section~\ref{sec:partial}). What is missing is an estimate for systems
with two or more strong outputs of similar strength together with
arbitrarily many others. Alternatively, prove that the smallest eigenvalue
of $A(v)$ on the complement of $v$ is minimized by two equal outputs, where
it equals $e(\norm v)$ of~\eqref{eq:erho}.

\item \emph{Degenerations.} Prove statement (D) of
Section~\ref{sec:tested} for a class of channels: the optimal constellation
never degenerates below its low-power shape.

\item \emph{Complex channels with $\sum_ku_k^4=0$.} Here the computed
low-power optimum is two quadruples. Nearby channels with
$\sum_ku_k^4\neq0$ have a single quadruple at low power, so any proof of (D)
must use the condition $\sum_ku_k^4=0$ at all powers. We have no candidate
argument.

\item \emph{Exact exchanges.} Find a quantity that is monotone along the
path of optimal inputs and that an exact exchange would violate; or prove
that analyticity of $C$ forces analyticity of the optimal output law
$Q_P$.

\item \emph{Taylor coefficients.} Show that $F_j\neq0$ for all $j$. This
would remove the restriction $N\le16$ after
Theorem~\ref{thm:planar}.

\item \emph{Verification.} Reproduce Theorems~\ref{thm:three},~\ref{thm:T3}
and~\ref{thm:T4} with an independent implementation in a certified interval
library, which would remove assumptions (R2) and (R3) of
Section~\ref{sec:computer} as far as the arithmetic is concerned; and
organize a verified computation so that it covers a family of channels
instead of one.

\item \emph{Breakpoints.} By Theorem~\ref{thm:finite} the capacity is
real-analytic outside at most $\mathcal N(m,n)$ powers, and by
Theorem~\ref{thm:local} it is continuously differentiable. Bound
$\mathcal N(m,n)$. Is every breakpoint of order two, with a jump of the
second derivative as in Section~\ref{subsec:breakpointnum}? Is every
change of the support of the optimal input a breakpoint? For the scalar
Gaussian channel with a peak-amplitude constraint the capacity is
real-analytic between infinitely many transitions, and at each of them it
is continuously differentiable while its second derivative
jumps~\cite{fan2026,ugolini2026}.

\item \emph{Saturation.} Show that $C(H,P)<\sup_pC(H,p)$ for every $P$ and
every channel matrix. Proposition~\ref{prop:strict} proves this when the
rank of $H$ is $1$, and when some row of $H$ is not a linear combination
of the others. Equivalently: no input of finite power
satisfies $D(W_x\Vert Q_\mu)\le I(\mu)$ for all $x$
(Section~\ref{subsec:notproved}).

\item \emph{Formulas with finitely many cases.} Show that the set
$\Sigma$ of Theorem~\ref{thm:cases} contains no interval, for instance by
showing that, at all but finitely many powers, the optimality function
$g_P$ has only maximum points with a negative definite Hessian. By
Theorem~\ref{thm:cases} the capacity would then have a formula with
finitely many cases, each given by one implicit equation.
\end{enumerate}

\section{Conclusion}

For almost every channel matrix with at least two receive antennas, real or
complex, the capacity of the one-bit MIMO channel with channel knowledge at
the transmitter is not a real-analytic function of the power. So it has no
exact expression in the sense of Definition~\ref{def:exact}: no formula
that composes analytic functions inside their domains of analyticity,
without case distinctions, equals it for all powers. Formulas with case
distinctions are not excluded: one with finitely many cases, each given by
one implicit equation, exists as soon as, at all but finitely many powers,
some capacity-achieving input solves the optimality equations with an
invertible Jacobian (Theorem~\ref{thm:cases}). Within the classes covered by
Theorems~\ref{thm:real} and~\ref{thm:complex} an exact expression exists
exactly for orthogonal rows of equal norm, where the capacity is
$mF(gP/m)$. The proof combines a low-power analysis that identifies the
optimal constellation, a topological continuation argument resting on
Sullivan's theorem, and an elementary high-power bound. The failure of
analyticity is mild: for every channel matrix the capacity is continuously
differentiable, and real-analytic outside a number of powers that is
bounded in terms of the numbers of antennas, with convergent Puiseux
expansions on both sides of each such power below saturation.

On the remaining set of measure zero the conjecture is open. We proved
that an analytic capacity would force the optimal constellation to shrink
at some power, we excluded this for three-row channels whose optimum is a
unique two-pair input, with the help of a computer-assisted matrix
inequality, and we settled five individual channels by validated numerics.
The paper separates what is proved by hand, what is proved with a computer,
what is proved under stated hypotheses, and what has only been tested;
Table~\ref{tab:status} is the map.